\documentclass[final,reqno]{amsart}

\usepackage{amsmath,amssymb,bm}
\usepackage{bbold}
\usepackage{tikz}
\usepackage[square,numbers,sort]{natbib}
\usepackage[colorlinks=true,allcolors=blue]{hyperref}
\usepackage{amsaddr}
\makeatletter
\AtBeginDocument{%
  \advance\skip\footins by \dimexpr 11\p@-\footnotesep\relax
  \def\footnoterule{\kern-\dimexpr 11\p@-\footnotesep+.4\p@\relax
    \hrule\@width 5pc \kern\dimexpr 11\p@-\footnotesep\relax}}
\makeatother

\newtheorem{theorem}{Theorem}[section]
\newtheorem{proposition}[theorem]{Proposition}
\newtheorem{lemma}[theorem]{Lemma}
\theoremstyle{remark}
\newtheorem{remark}[theorem]{Remark}

\newcommand{\RR}{\mathbb{R}}
\newcommand{\ZZ}{\mathbb{Z}}
\newcommand{\NN}{\mathbb{N}}
\newcommand{\TT}{\mathbb{T}}
\newcommand{\dd}{\mathrm{d}}
\newcommand{\1}{\mathbb{1}}
\newcommand{\TF}{\mathrm{TF}}
\newcommand{\Ts}{T_{\mathrm{S}}}
\newcommand{\TW}{T_{\mathrm{W}}}
\newcommand{\cU}{\mathcal{U}}
\newcommand{\cP}{\mathcal{P}}
\newcommand{\fp}{\mathfrak{p}}
\newcommand{\pint}{\mathop{\textstyle\int}\nolimits}
\newcommand{\piint}{\mathop{\textstyle\iint}\nolimits}
\DeclareMathOperator{\Tr}{Tr}
\DeclareMathOperator{\supp}{supp}
\DeclareMathOperator{\dist}{dist}
\DeclareMathOperator{\Op}{Op}
\DeclareMathOperator{\spec}{spec}
\let\plainnabla\nabla
\renewcommand{\nabla}{\bm{\plainnabla}}
\let\plainDelta\Delta
\renewcommand{\Delta}{\bm{\plainDelta}}
\newcommand{\D}{\mathbf{D}}
\renewcommand{\Re}{\operatorname{Re}}
\renewcommand{\Im}{\operatorname{Im}}

\title[Gradient expansion of the kinetic energy]{Gradient expansion of the kinetic energy\\ functional on the torus}

\author[M.\,A. Csirik]{Mih\'aly~A.~Csirik}
\hypersetup{
  pdftitle={Gradient expansion of the kinetic energy functional on the torus},
  pdfauthor={Mih\'aly A. Csirik}
}
\address{Department of Mathematical Sciences, Chalmers University of
Technology and the University of Gothenburg, G\"oteborg, Sweden}
\thanks{Email: \href{mailto:csirik@gmail.com}{\texttt{csirik@gmail.com}}}

\begin{document}

\begin{abstract}
The gradient expansion of the mixed-state kinetic energy of noninteracting
fermions is well known in density functional theory. Through fourth order it
consists of the Thomas--Fermi term, one ninth of the von Weizs\"acker
term and the gradient term of Hodges. We prove this expansion
rigorously, with an error bound, for slowly varying periodic
perturbations of a constant density, where the perturbation is of
Sobolev class.
\end{abstract}

\maketitle
\enlargethispage{\baselineskip}

\section{Introduction and main result}

The noninteracting kinetic energy $\Ts(\rho)$ is the least kinetic
energy of a Slater determinant with density $\rho$.
Kohn and Sham~\cite{kohn1965self} decomposed the universal density
functional of interacting electrons into $\Ts(\rho)$, the
classical electrostatic energy and an exchange--correlation term.
In the Kohn--Sham method $\Ts(\rho)$ is evaluated exactly through the
orbitals.
Orbital-free models replace $\Ts(\rho)$ by an explicit functional of
$\rho$. The Thomas--Fermi--von Weizs\"acker
model~\cite{benguria1981thomas} uses the Thomas--Fermi kinetic energy
plus a multiple of the von Weizs\"acker gradient term.

For slowly varying densities $\rho$ one has the approximation
\[
 \Ts(\rho)\approx T_\TF(\rho)+\TW(\rho)+T_4(\rho) .
\]
The leading term $T_\TF(\rho)$ is the Thomas--Fermi
functional~\cite{thomas1927,fermi1927}, the
integral of the kinetic energy density $c_\TF\,\rho(x)^{5/3}$ of the
free Fermi gas at the local density $\rho(x)$, with the constant
$c_\TF$ given below~\eqref{eq:functionals}. The second-order term $\TW(\rho)$ is one ninth
of the von Weizs\"acker functional~\cite{weizsacker1935}, where the
factor $\frac19$ is due to Kirzhnits~\cite{kirzhnits1957}. The
fourth-order term $T_4(\rho)$ is due to
Hodges~\cite{hodges1973quantum}; see~\cite[Sec.~6.7]{parr1989density}.
The expansion is usually truncated here, because the integral of the
sixth-order term diverges for atomic densities, both near the nucleus
and at large distances~\cite{murphy1981sixth}.

Instead of $\Ts(\rho)$ we use the mixed-state variant $T(\rho)$ defined
in~\eqref{eq:T}, which minimizes over one-particle density matrices
$0\le\gamma\le\1$, see~\cite{lieb1983density}. For densities on
$\RR^3$ with an integer number of particles, $\int\rho=N\in\NN$, the
corresponding functional $T(\rho)$ is the convex hull of $\Ts(\rho)$, and
in particular it is at most
$\Ts(\rho)$~\cite[Sec.~4.1]{lewin2023universal}.

Throughout we use units with $\hbar=1$ and $m=\frac12$, so that the
one-particle kinetic energy operator is $-\Delta$. A function on
$\TT^3=\RR^3/\ZZ^3$ is regarded as a $\ZZ^3$-periodic function on $\RR^3$.

Let $Q=[0,1)^3$ be the unit cell of the lattice $\ZZ^3$. A bounded
operator $A$ on
$L^2(\RR^3)$ is periodic if it commutes with all translations by
vectors of $\ZZ^3$. For a periodic $A\ge0$ we define the trace per unit
cell $\Tr_Q A=\Tr(\1_Q A\1_Q)\in[0,\infty]$. We extend $\Tr_Q$ by linearity to periodic $A$ with $\Tr_Q|A|<\infty$. For
periodic $B,\gamma\ge0$, with $B$ possibly unbounded, we write
$\Tr_Q(B\gamma)=\Tr_Q(B^{1/2}\gamma B^{1/2})\in[0,\infty]$, defined
through the Bloch--Floquet formula~\eqref{eq:bloch-trace} in
Section~\ref{sec:notation}.

A one-particle density matrix is a periodic, locally trace class
operator $\gamma$ on $L^2(\RR^3)$ with $0\le\gamma\le\1$ and
$\Tr_Q(-\Delta\gamma)<\infty$.
The density $\rho_\gamma\in L^1(\TT^3)$, $\rho_\gamma\ge0$, of a
one-particle density matrix $\gamma$ is defined by duality,
$\int_Q\varphi\rho_\gamma\,\dd x=\Tr_Q(\varphi\gamma)$ for
all real periodic $\varphi\in L^\infty(\RR^3)$. If $\gamma$ has a continuous
kernel, then $\rho_\gamma(x)=\gamma(x,x)$.
For $\rho\ge0$ with $\sqrt\rho\in H^1(\TT^3)$ let
\begin{equation}\label{eq:T}
 \boxed{T(\rho)=\inf_{\substack{0\le\gamma\le\1\\ \rho_\gamma=\rho}}
 \Tr_Q(-\Delta\gamma)}
\end{equation}
where $\gamma$ ranges over one-particle density matrices and the trace
gives the kinetic energy per unit volume. Lieb proved attainment for the
analogous $N$-particle problem on $\RR^3$~\cite{lieb1983density}
(see also~\cite[Sec.~4.1]{lewin2023universal}).

The Thomas--Fermi functional, one ninth of the von Weizs\"acker
functional and Hodges' fourth-order gradient
functional~\cite[Eqs.~(6.7.21) and~(6.7.23)]{parr1989density}, converted
to the present setting and integrated over one cell, are
\begin{equation}\label{eq:functionals}
 \left.
 \begin{aligned}
 T_\TF(\rho)&=c_\TF\int_Q \rho^{5/3},\\
 \TW(\rho)&=\frac19\int_Q|\nabla\sqrt\rho|^2,\\
 T_4(\rho)&=\frac{1}{450\,c_\TF}\int_Q \rho^{1/3}
 \Big[\Big(\frac{\Delta \rho}{\rho}\Big)^2
 -\frac98\,\frac{\Delta \rho\,|\nabla \rho|^2}{\rho^3}
 +\frac13\,\frac{|\nabla \rho|^4}{\rho^4}\Big] .
 \end{aligned}
 \;\right\}
\end{equation}
where $c_\TF=\frac35(6\pi^2)^{2/3}$ is the Thomas--Fermi constant.
It is well known that for a constant density $\rho_0>0$ we have
$T(\rho_0)=T_\TF(\rho_0)$; see Section~\ref{sec:notation} for a proof.

\begin{theorem}[Gradient expansion of the kinetic energy]\label{thm:main}
Let $\rho_0>0$, $R>0$, $0<\theta<\frac12$ and $s\ge12/\theta$.
For every real
$\sigma\in H^s(\TT^3)$ with $\|\sigma\|_{H^s}\le R$, set
\[
 \rho(x)=\rho_0+h^\theta\sigma(x) .
\]
Then there are $C<\infty$ and $h_0>0$,
depending only on $\rho_0,\theta,s,R$, such that $\rho>0$ and
\begin{equation}\label{eq:rigorous-GE}
 \Big|h^5T(h^{-3}\rho)-T_\TF(\rho)-h^2\TW(\rho)
          -h^4T_4(\rho)\Big|\le Ch^6,\qquad 0<h\le h_0 .
\end{equation}
The derivatives in \eqref{eq:functionals} are understood in the weak sense.
\end{theorem}

The theorem concerns slowly varying densities in the following sense.
The density $h^{-3}\rho$ is $\ZZ^3$-periodic, while the Fermi wavelength,
the natural length scale of a Fermi gas of this density, is of order
$h$. Thus the density varies over about $h^{-1}$ Fermi wavelengths.
Equivalently, the dilation $x\mapsto hx$ turns $h^{-3}\rho$ into the
density $\rho(h\,\cdot)=\rho_0+h^\theta\sigma(h\,\cdot)$, which is of
order one and $h^{-1}\ZZ^3$-periodic, and $h^5T(h^{-3}\rho)$ is its least
kinetic energy per unit volume. In these variables each gradient
carries a factor $h$: the Thomas--Fermi, von Weizs\"acker and
fourth-order terms of $\rho(h\,\cdot)$, taken per unit volume, are
$T_\TF(\rho)$, $h^2\TW(\rho)$ and $h^4T_4(\rho)$.
Hence~\eqref{eq:rigorous-GE} is the gradient expansion of the slowly
varying density $\rho(h\,\cdot)$, with $h$ as the small parameter.

For fixed nonconstant $\sigma$, $\TW(\rho)$ is of order
$h^{2\theta}$. The three integrals in $T_4(\rho)$ are respectively
$O(h^{2\theta})$, $O(h^{3\theta})$ and $O(h^{4\theta})$. The first and
last have nonzero leading coefficients. The restriction $\theta<\frac12$
ensures that the quartic gradient term, including its factor $h^4$, is
larger than the $O(h^6)$ remainder.

The next proposition, proved in Section~\ref{sec:sobolev-lower}, shows
that the Sobolev exponent $s$ in Theorem~\ref{thm:main} cannot be
smaller than $3-\theta$.

\begin{proposition}[Necessary Sobolev exponent]\label{prop:sobolev-lower}
Fix $\rho_0>0$ and $0<\theta<\frac12$. If \eqref{eq:rigorous-GE} holds
uniformly for smooth $\sigma$ in bounded subsets of $H^s(\TT^3)$, then
$s\ge3-\theta$. At $s=3-\theta$ the error cannot be $o(h^6)$ uniformly.
\end{proposition}

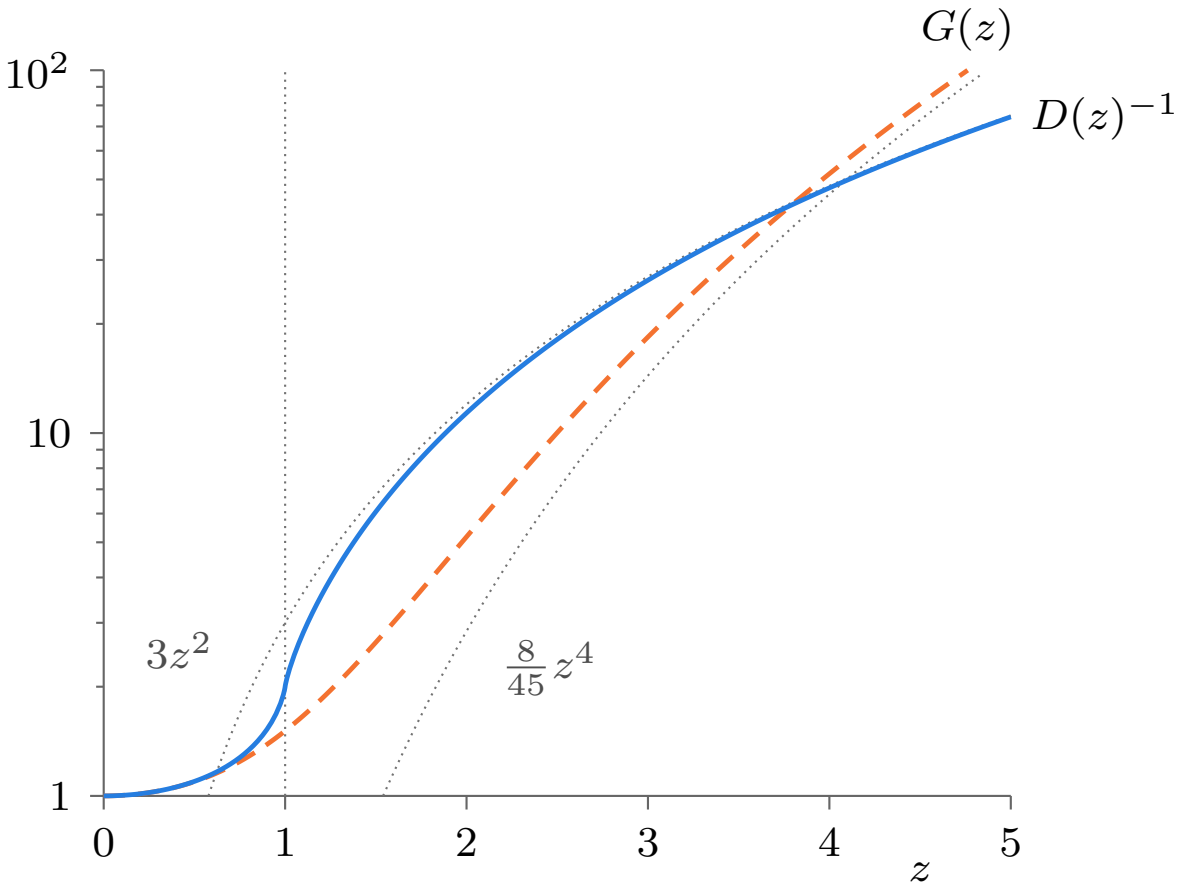
\begin{figure}[!ht]
\centering
\definecolor{lindblue}{HTML}{257DE0}
\definecolor{lindorange}{HTML}{F47230}
\begin{tikzpicture}[
  exact/.style={line width=0.9pt,lindblue},
  approx/.style={line width=0.9pt,lindorange,dash pattern=on 4pt off 2.5pt},
  guide/.style={line width=0.4pt,black!55,densely dotted},
  axis/.style={line width=0.4pt,black!60}]
\draw[axis] (0,4.8)--(0,0)--(6,0);
\foreach \z in {0,1,...,5}
  \draw[axis] ({1.2*\z},0)--({1.2*\z},-0.09) node[below,black,font=\footnotesize]{$\z$};
\foreach \y/\l in {0/1,2.4/10,4.8/10^2}
  \draw[axis] (0,\y)--(-0.09,\y) node[left,black,font=\footnotesize]{$\l$};
\foreach \m in {2,...,9}{
  \pgfmathsetmacro\t{log10(\m)}
  \foreach \k in {0,1} \draw[axis] (0,{2.4*(\t+\k)})--(-0.05,{2.4*(\t+\k)});}
\node[below,font=\footnotesize] at (5.4,-0.32) {$z$};
\draw[guide] (1.2,0)--(1.2,4.8);
\draw[guide] plot coordinates {
  (0.6928,0.0000) (0.7200,0.0802) (0.7500,0.1653) (0.7800,0.2471) (0.8100,0.3257) (0.8400,0.4016)
  (0.8700,0.4747) (0.9000,0.5454) (0.9300,0.6137) (0.9600,0.6799) (0.9900,0.7441) (1.0200,0.8063)
  (1.0500,0.8667) (1.0800,0.9255) (1.1100,0.9826) (1.1399,1.0379) (1.1400,1.0382) (1.1699,1.0921)
  (1.1700,1.0923) (1.1880,1.1241) (1.1962,1.1385) (1.1988,1.1430) (1.1999,1.1449) (1.2000,1.1451)
  (1.2000,1.1451) (1.2000,1.1451) (1.2001,1.1453) (1.2012,1.1472) (1.2038,1.1517) (1.2120,1.1658)
  (1.2300,1.1966) (1.2301,1.1968) (1.2600,1.2468) (1.2601,1.2470) (1.2900,1.2959) (1.3200,1.3438)
  (1.3500,1.3906) (1.3800,1.4364) (1.4100,1.4813) (1.4400,1.5252) (1.4700,1.5681) (1.5000,1.6103)
  (1.5300,1.6515) (1.5600,1.6920) (1.5900,1.7317) (1.6200,1.7707) (1.6500,1.8089) (1.6800,1.8465)
  (1.7100,1.8834) (1.7400,1.9197) (1.7700,1.9553) (1.8000,1.9903) (1.8300,2.0248) (1.8600,2.0587)
  (1.8900,2.0920) (1.9200,2.1249) (1.9500,2.1572) (1.9800,2.1890) (2.0100,2.2204) (2.0400,2.2512)
  (2.0700,2.2817) (2.1000,2.3117) (2.1300,2.3412) (2.1600,2.3704) (2.1900,2.3992) (2.2200,2.4275)
  (2.2500,2.4555) (2.2800,2.4831) (2.3100,2.5104) (2.3400,2.5373) (2.3700,2.5638) (2.4000,2.5900)
  (2.4300,2.6159) (2.4600,2.6415) (2.4900,2.6668) (2.5200,2.6917) (2.5500,2.7164) (2.5800,2.7408)
  (2.6100,2.7649) (2.6400,2.7887) (2.6700,2.8123) (2.7000,2.8356) (2.7300,2.8586) (2.7600,2.8814)
  (2.7900,2.9039) (2.8200,2.9262) (2.8500,2.9483) (2.8800,2.9701) (2.9100,2.9917) (2.9400,3.0131)
  (2.9700,3.0343) (3.0000,3.0552) (3.0300,3.0759) (3.0600,3.0965) (3.0900,3.1168) (3.1200,3.1370)
  (3.1500,3.1569) (3.1800,3.1767) (3.2100,3.1962) (3.2400,3.2156) (3.2700,3.2349) (3.3000,3.2539)
  (3.3300,3.2728) (3.3600,3.2914) (3.3900,3.3100) (3.4200,3.3283) (3.4500,3.3466) (3.4800,3.3646)
  (3.5100,3.3825) (3.5400,3.4002) (3.5700,3.4178) (3.6000,3.4353) (3.6300,3.4526) (3.6600,3.4697)
  (3.6900,3.4867) (3.7200,3.5036) (3.7500,3.5204) (3.7800,3.5370) (3.8100,3.5535) (3.8400,3.5698)
  (3.8700,3.5860) (3.9000,3.6021) (3.9300,3.6181) (3.9600,3.6340) (3.9900,3.6497) (4.0200,3.6653)
  (4.0500,3.6808) (4.0800,3.6962) (4.1100,3.7115) (4.1400,3.7266) (4.1700,3.7417) (4.2000,3.7566)
  (4.2300,3.7715) (4.2600,3.7862) (4.2900,3.8008) (4.3200,3.8153) (4.3500,3.8298) (4.3800,3.8441)
  (4.4100,3.8583) (4.4400,3.8725) (4.4700,3.8865) (4.5000,3.9004) (4.5300,3.9143) (4.5600,3.9281)
  (4.5900,3.9417) (4.6200,3.9553) (4.6500,3.9688) (4.6800,3.9822) (4.7100,3.9955) (4.7400,4.0088)
  (4.7700,4.0219) (4.8000,4.0350) (4.8300,4.0480) (4.8600,4.0609) (4.8900,4.0737) (4.9200,4.0865)
  (4.9500,4.0991) (4.9800,4.1117) (5.0100,4.1242) (5.0400,4.1367) (5.0700,4.1491) (5.1000,4.1614)
  (5.1300,4.1736) (5.1600,4.1857) (5.1900,4.1978) (5.2200,4.2098) (5.2500,4.2218) (5.2800,4.2337)
  (5.3100,4.2455) (5.3400,4.2572) (5.3700,4.2689) (5.4000,4.2805) (5.4300,4.2921) (5.4600,4.3035)
  (5.4900,4.3150) (5.5200,4.3263) (5.5500,4.3376) (5.5800,4.3489) (5.6100,4.3600) (5.6400,4.3712)
  (5.6700,4.3822) (5.7000,4.3932) (5.7300,4.4042) (5.7600,4.4150) (5.7900,4.4259) (5.8200,4.4367)
  (5.8500,4.4474) (5.8800,4.4580) (5.9100,4.4686) (5.9400,4.4792) (5.9700,4.4897) (6.0000,4.5001)};
\draw[guide] plot coordinates {
  (1.8480,0.0000) (1.8600,0.0269) (1.8900,0.0936) (1.9200,0.1593) (1.9500,0.2239) (1.9800,0.2876)
  (2.0100,0.3502) (2.0400,0.4120) (2.0700,0.4729) (2.1000,0.5329) (2.1300,0.5920) (2.1600,0.6503)
  (2.1900,0.7078) (2.2200,0.7646) (2.2500,0.8205) (2.2800,0.8757) (2.3100,0.9302) (2.3400,0.9840)
  (2.3700,1.0372) (2.4000,1.0896) (2.4300,1.1414) (2.4600,1.1925) (2.4900,1.2431) (2.5200,1.2930)
  (2.5500,1.3424) (2.5800,1.3911) (2.6100,1.4393) (2.6400,1.4870) (2.6700,1.5341) (2.7000,1.5807)
  (2.7300,1.6267) (2.7600,1.6723) (2.7900,1.7174) (2.8200,1.7620) (2.8500,1.8061) (2.8800,1.8497)
  (2.9100,1.8929) (2.9400,1.9357) (2.9700,1.9780) (3.0000,2.0199) (3.0300,2.0614) (3.0600,2.1025)
  (3.0900,2.1432) (3.1200,2.1835) (3.1500,2.2233) (3.1800,2.2629) (3.2100,2.3020) (3.2400,2.3408)
  (3.2700,2.3792) (3.3000,2.4173) (3.3300,2.4550) (3.3600,2.4924) (3.3900,2.5295) (3.4200,2.5662)
  (3.4500,2.6026) (3.4800,2.6387) (3.5100,2.6745) (3.5400,2.7100) (3.5700,2.7452) (3.6000,2.7801)
  (3.6300,2.8147) (3.6600,2.8490) (3.6900,2.8830) (3.7200,2.9168) (3.7500,2.9503) (3.7800,2.9835)
  (3.8100,3.0164) (3.8400,3.0491) (3.8700,3.0816) (3.9000,3.1138) (3.9300,3.1457) (3.9600,3.1774)
  (3.9900,3.2089) (4.0200,3.2401) (4.0500,3.2711) (4.0800,3.3019) (4.1100,3.3324) (4.1400,3.3628)
  (4.1700,3.3929) (4.2000,3.4228) (4.2300,3.4524) (4.2600,3.4819) (4.2900,3.5112) (4.3200,3.5402)
  (4.3500,3.5691) (4.3800,3.5977) (4.4100,3.6262) (4.4400,3.6544) (4.4700,3.6825) (4.5000,3.7104)
  (4.5300,3.7381) (4.5600,3.7656) (4.5900,3.7930) (4.6200,3.8201) (4.6500,3.8471) (4.6800,3.8739)
  (4.7100,3.9006) (4.7400,3.9270) (4.7700,3.9533) (4.8000,3.9795) (4.8300,4.0055) (4.8600,4.0313)
  (4.8900,4.0569) (4.9200,4.0824) (4.9500,4.1078) (4.9800,4.1330) (5.0100,4.1580) (5.0400,4.1829)
  (5.0700,4.2076) (5.1000,4.2322) (5.1300,4.2567) (5.1600,4.2810) (5.1900,4.3052) (5.2200,4.3292)
  (5.2500,4.3531) (5.2800,4.3769) (5.3100,4.4005) (5.3400,4.4240) (5.3700,4.4473) (5.4000,4.4705)
  (5.4300,4.4936) (5.4600,4.5166) (5.4900,4.5395) (5.5200,4.5622) (5.5500,4.5848) (5.5800,4.6073)
  (5.6100,4.6296) (5.6400,4.6518) (5.6700,4.6740) (5.7000,4.6960) (5.7300,4.7179) (5.7600,4.7396)
  (5.7900,4.7613) (5.8200,4.7828)};
\node[anchor=south east,black!70,font=\footnotesize] at (0.85,0.72) {$3z^2$};
\node[anchor=west,black!70,font=\footnotesize] at (2.5,0.85) {$\frac{8}{45}z^4$};
\draw[approx] plot coordinates {
  (0.0000,0.0000) (0.0300,0.0002) (0.0600,0.0009) (0.0900,0.0020) (0.1200,0.0035) (0.1500,0.0055)
  (0.1800,0.0079) (0.2100,0.0108) (0.2400,0.0141) (0.2700,0.0179) (0.3000,0.0222) (0.3300,0.0270)
  (0.3600,0.0323) (0.3900,0.0381) (0.4200,0.0444) (0.4500,0.0512) (0.4800,0.0587) (0.5100,0.0666)
  (0.5400,0.0752) (0.5700,0.0843) (0.6000,0.0941) (0.6300,0.1044) (0.6600,0.1154) (0.6900,0.1271)
  (0.7200,0.1393) (0.7500,0.1523) (0.7800,0.1659) (0.8100,0.1802) (0.8400,0.1952) (0.8700,0.2110)
  (0.9000,0.2274) (0.9300,0.2445) (0.9600,0.2623) (0.9900,0.2808) (1.0200,0.3001) (1.0500,0.3200)
  (1.0800,0.3407) (1.1100,0.3621) (1.1399,0.3840) (1.1400,0.3841) (1.1699,0.4068) (1.1700,0.4069)
  (1.1880,0.4209) (1.1962,0.4273) (1.1988,0.4294) (1.1999,0.4302) (1.2000,0.4303) (1.2000,0.4303)
  (1.2000,0.4303) (1.2001,0.4304) (1.2012,0.4313) (1.2038,0.4333) (1.2120,0.4399) (1.2300,0.4544)
  (1.2301,0.4545) (1.2600,0.4791) (1.2601,0.4793) (1.2900,0.5045) (1.3200,0.5305) (1.3500,0.5571)
  (1.3800,0.5843) (1.4100,0.6121) (1.4400,0.6404) (1.4700,0.6693) (1.5000,0.6987) (1.5300,0.7285)
  (1.5600,0.7589) (1.5900,0.7897) (1.6200,0.8209) (1.6500,0.8525) (1.6800,0.8845) (1.7100,0.9168)
  (1.7400,0.9495) (1.7700,0.9825) (1.8000,1.0158) (1.8300,1.0494) (1.8600,1.0832) (1.8900,1.1172)
  (1.9200,1.1515) (1.9500,1.1859) (1.9800,1.2205) (2.0100,1.2553) (2.0400,1.2902) (2.0700,1.3252)
  (2.1000,1.3604) (2.1300,1.3956) (2.1600,1.4308) (2.1900,1.4662) (2.2200,1.5015) (2.2500,1.5370)
  (2.2800,1.5724) (2.3100,1.6078) (2.3400,1.6432) (2.3700,1.6786) (2.4000,1.7139) (2.4300,1.7493)
  (2.4600,1.7845) (2.4900,1.8197) (2.5200,1.8549) (2.5500,1.8899) (2.5800,1.9249) (2.6100,1.9598)
  (2.6400,1.9946) (2.6700,2.0293) (2.7000,2.0639) (2.7300,2.0984) (2.7600,2.1327) (2.7900,2.1670)
  (2.8200,2.2011) (2.8500,2.2351) (2.8800,2.2689) (2.9100,2.3026) (2.9400,2.3362) (2.9700,2.3696)
  (3.0000,2.4029) (3.0300,2.4360) (3.0600,2.4690) (3.0900,2.5018) (3.1200,2.5345) (3.1500,2.5670)
  (3.1800,2.5994) (3.2100,2.6316) (3.2400,2.6636) (3.2700,2.6955) (3.3000,2.7272) (3.3300,2.7588)
  (3.3600,2.7902) (3.3900,2.8214) (3.4200,2.8525) (3.4500,2.8834) (3.4800,2.9142) (3.5100,2.9448)
  (3.5400,2.9752) (3.5700,3.0055) (3.6000,3.0356) (3.6300,3.0655) (3.6600,3.0953) (3.6900,3.1249)
  (3.7200,3.1544) (3.7500,3.1837) (3.7800,3.2128) (3.8100,3.2418) (3.8400,3.2706) (3.8700,3.2993)
  (3.9000,3.3278) (3.9300,3.3562) (3.9600,3.3844) (3.9900,3.4124) (4.0200,3.4403) (4.0500,3.4681)
  (4.0800,3.4957) (4.1100,3.5231) (4.1400,3.5504) (4.1700,3.5775) (4.2000,3.6045) (4.2300,3.6314)
  (4.2600,3.6581) (4.2900,3.6847) (4.3200,3.7111) (4.3500,3.7374) (4.3800,3.7635) (4.4100,3.7895)
  (4.4400,3.8154) (4.4700,3.8411) (4.5000,3.8667) (4.5300,3.8922) (4.5600,3.9175) (4.5900,3.9427)
  (4.6200,3.9677) (4.6500,3.9926) (4.6800,4.0174) (4.7100,4.0421) (4.7400,4.0666) (4.7700,4.0910)
  (4.8000,4.1153) (4.8300,4.1394) (4.8600,4.1635) (4.8900,4.1874) (4.9200,4.2112) (4.9500,4.2348)
  (4.9800,4.2584) (5.0100,4.2818) (5.0400,4.3051) (5.0700,4.3283) (5.1000,4.3513) (5.1300,4.3743)
  (5.1600,4.3971) (5.1900,4.4199) (5.2200,4.4425) (5.2500,4.4650) (5.2800,4.4874) (5.3100,4.5097)
  (5.3400,4.5318) (5.3700,4.5539) (5.4000,4.5759) (5.4300,4.5977) (5.4600,4.6195) (5.4900,4.6411)
  (5.5200,4.6626) (5.5500,4.6841) (5.5800,4.7054) (5.6100,4.7266) (5.6400,4.7478) (5.6700,4.7688)
  (5.7000,4.7898) (5.7147,4.8000)} node[above,black,font=\footnotesize]{$G(z)$};
\draw[exact] plot coordinates {
  (0.0000,0.0000) (0.0300,0.0002) (0.0600,0.0009) (0.0900,0.0020) (0.1200,0.0035) (0.1500,0.0055)
  (0.1800,0.0079) (0.2100,0.0108) (0.2400,0.0141) (0.2700,0.0179) (0.3000,0.0222) (0.3300,0.0270)
  (0.3600,0.0324) (0.3900,0.0382) (0.4200,0.0446) (0.4500,0.0516) (0.4800,0.0591) (0.5100,0.0673)
  (0.5400,0.0762) (0.5700,0.0858) (0.6000,0.0960) (0.6300,0.1071) (0.6600,0.1190) (0.6900,0.1318)
  (0.7200,0.1455) (0.7500,0.1603) (0.7800,0.1763) (0.8100,0.1935) (0.8400,0.2120) (0.8700,0.2321)
  (0.9000,0.2539) (0.9300,0.2777) (0.9600,0.3038) (0.9900,0.3325) (1.0200,0.3643) (1.0500,0.3999)
  (1.0800,0.4404) (1.1100,0.4872) (1.1399,0.5426) (1.1400,0.5429) (1.1699,0.6127) (1.1700,0.6131)
  (1.1880,0.6684) (1.1962,0.7014) (1.1988,0.7146) (1.1999,0.7214) (1.2000,0.7223) (1.2000,0.7225)
  (1.2000,0.7226) (1.2001,0.7235) (1.2012,0.7304) (1.2038,0.7439) (1.2120,0.7790) (1.2300,0.8422)
  (1.2301,0.8427) (1.2600,0.9309) (1.2601,0.9313) (1.2900,1.0090) (1.3200,1.0804) (1.3500,1.1469)
  (1.3800,1.2096) (1.4100,1.2692) (1.4400,1.3261) (1.4700,1.3807) (1.5000,1.4333) (1.5300,1.4840)
  (1.5600,1.5331) (1.5900,1.5807) (1.6200,1.6269) (1.6500,1.6718) (1.6800,1.7155) (1.7100,1.7581)
  (1.7400,1.7997) (1.7700,1.8403) (1.8000,1.8799) (1.8300,1.9187) (1.8600,1.9567) (1.8900,1.9938)
  (1.9200,2.0303) (1.9500,2.0660) (1.9800,2.1010) (2.0100,2.1353) (2.0400,2.1691) (2.0700,2.2022)
  (2.1000,2.2348) (2.1300,2.2668) (2.1600,2.2983) (2.1900,2.3292) (2.2200,2.3597) (2.2500,2.3897)
  (2.2800,2.4192) (2.3100,2.4483) (2.3400,2.4769) (2.3700,2.5052) (2.4000,2.5330) (2.4300,2.5604)
  (2.4600,2.5875) (2.4900,2.6142) (2.5200,2.6405) (2.5500,2.6665) (2.5800,2.6921) (2.6100,2.7174)
  (2.6400,2.7424) (2.6700,2.7670) (2.7000,2.7914) (2.7300,2.8155) (2.7600,2.8393) (2.7900,2.8628)
  (2.8200,2.8860) (2.8500,2.9090) (2.8800,2.9316) (2.9100,2.9541) (2.9400,2.9763) (2.9700,2.9982)
  (3.0000,3.0199) (3.0300,3.0414) (3.0600,3.0627) (3.0900,3.0837) (3.1200,3.1045) (3.1500,3.1251)
  (3.1800,3.1455) (3.2100,3.1657) (3.2400,3.1857) (3.2700,3.2054) (3.3000,3.2250) (3.3300,3.2444)
  (3.3600,3.2637) (3.3900,3.2827) (3.4200,3.3016) (3.4500,3.3203) (3.4800,3.3388) (3.5100,3.3571)
  (3.5400,3.3753) (3.5700,3.3933) (3.6000,3.4112) (3.6300,3.4289) (3.6600,3.4465) (3.6900,3.4639)
  (3.7200,3.4812) (3.7500,3.4983) (3.7800,3.5152) (3.8100,3.5321) (3.8400,3.5488) (3.8700,3.5653)
  (3.9000,3.5818) (3.9300,3.5980) (3.9600,3.6142) (3.9900,3.6302) (4.0200,3.6462) (4.0500,3.6620)
  (4.0800,3.6776) (4.1100,3.6932) (4.1400,3.7086) (4.1700,3.7239) (4.2000,3.7391) (4.2300,3.7542)
  (4.2600,3.7692) (4.2900,3.7841) (4.3200,3.7988) (4.3500,3.8135) (4.3800,3.8280) (4.4100,3.8425)
  (4.4400,3.8569) (4.4700,3.8711) (4.5000,3.8853) (4.5300,3.8993) (4.5600,3.9133) (4.5900,3.9271)
  (4.6200,3.9409) (4.6500,3.9546) (4.6800,3.9682) (4.7100,3.9817) (4.7400,3.9951) (4.7700,4.0084)
  (4.8000,4.0217) (4.8300,4.0348) (4.8600,4.0479) (4.8900,4.0609) (4.9200,4.0738) (4.9500,4.0866)
  (4.9800,4.0994) (5.0100,4.1121) (5.0400,4.1246) (5.0700,4.1372) (5.1000,4.1496) (5.1300,4.1620)
  (5.1600,4.1743) (5.1900,4.1865) (5.2200,4.1986) (5.2500,4.2107) (5.2800,4.2227) (5.3100,4.2346)
  (5.3400,4.2465) (5.3700,4.2583) (5.4000,4.2700) (5.4300,4.2817) (5.4600,4.2933) (5.4900,4.3048)
  (5.5200,4.3163) (5.5500,4.3277) (5.5800,4.3391) (5.6100,4.3504) (5.6400,4.3616) (5.6700,4.3727)
  (5.7000,4.3838) (5.7300,4.3949) (5.7600,4.4059) (5.7900,4.4168) (5.8200,4.4277) (5.8500,4.4385)
  (5.8800,4.4492) (5.9100,4.4599) (5.9400,4.4706) (5.9700,4.4812) (6.0000,4.4917)} node[right,black,font=\footnotesize]{$D(z)^{-1}$};
\end{tikzpicture}
\caption{The multiplier $D(z)^{-1}$ of the exact quadratic energy
(solid) and the polynomial $G(z)$ that the gradient
expansion puts in its place (dashed), with a logarithmic vertical
axis (Remark~\ref{rem:sobolev-response}). Their Taylor expansions agree
through fourth order at $z=0$, with
$D(z)^{-1}-G(z)=\frac{104}{945}z^6+O(z^8)$. At $z=1$, where the
wavenumber is twice the Fermi wavenumber, $D(z)^{-1}$ has infinite slope. The dotted curves are
the asymptotes $3z^2$ and $\frac{8}{45}z^4$.}
\label{fig:lindhard}
\end{figure}

The exponent $3-\theta$ of Proposition~\ref{prop:sobolev-lower} is far
below the exponent $12/\theta$ of Theorem~\ref{thm:main}.
Remark~\ref{rem:sobolev-response} shows that $3-\theta$ is the correct
exponent for the part of the energy that is quadratic in the
perturbation. There the exact energy is a Fourier multiplier, the
inverse of the Lindhard function, and the gradient expansion replaces
it by its Taylor polynomial of degree four
(Figure~\ref{fig:lindhard}). The two agree for long waves but differ at
wavelengths comparable to the Fermi wavelength, so the perturbation
must carry little weight there.

\begin{remark}[The exponent in linear response]\label{rem:sobolev-response}
The exponent $3-\theta$ is optimal for the quadratic energy of the free
gas in linear response about $\rho_0$. Put $k_F=(6\pi^2\rho_0)^{1/3}$.
For the perturbation $h^\theta\sigma$,
the Legendre transform of the quadratic pressure response is the form
\[
 \frac{2\pi^2 h^{2\theta}}{k_F}\sum_{k\in\ZZ^3}
       D(\pi h|k|/k_F)^{-1}|\widehat\sigma(k)|^2,\qquad
 D(z)=\frac12+\frac{1-z^2}{4z}\log\left|\frac{1+z}{1-z}\right|,
\]
where $D(0)=1$ and $D(1)=1/2$. Indeed the static density response to a
potential is the Lindhard multiplier
$(k_F/4\pi^2)D(\pi h|k|/k_F)$~\cite{lindhard1954}.
The factor at $k=0$ is $k_F/4\pi^2$, the derivative of the density of
the free gas with respect to its Fermi energy.
The terms of second order in $h^\theta\sigma$ of
$T_\TF(\rho)+h^2\TW(\rho)+h^4T_4(\rho)$ are
\[
 \frac{2\pi^2 h^{2\theta}}{k_F}\sum_{k\in\ZZ^3}
       G(\pi h|k|/k_F)\,|\widehat\sigma(k)|^2,\qquad
 G(z)=1+\frac{z^2}3+\frac{8z^4}{45},
\]
where the three terms of $G$ come from $T_\TF$, $\TW$ and $T_4$. This is
the preceding form with $D(z)^{-1}$ replaced by $G(z)$. At zero, $D(z)^{-1}-G(z)=O(z^6)$ by Taylor
expansion. At infinity, $D(z)=1/(3z^2)+O(z^{-4})$. Positivity and
continuity of $D$ give\looseness=-1
\[
 |D(z)^{-1}-G(z)|\le C\min(z^6,z^4)\le Cz^{6-2\theta},\qquad z\ge0 .
\]
\looseness=0
By this bound at each $z=\pi h|k|/k_F$, the two quadratic forms differ
by at most
\[
 Ch^{2\theta}\sum_{k\in\ZZ^3}(h|k|)^{6-2\theta}|\widehat\sigma(k)|^2
 =Ch^6\sum_{k\in\ZZ^3}|k|^{6-2\theta}|\widehat\sigma(k)|^2
 \le Ch^6\|\sigma\|_{H^{3-\theta}}^2
\]
in absolute value. To see necessity,
take $\sigma(x)=n^{-s}\cos(2\pi nx_1)$ and $h=\lambda/(2\pi n)$ with
$n\in\NN$. They are bounded in $H^s(\TT^3)$ uniformly in $n$, with
Fourier coefficients $\widehat\sigma(\pm n,0,0)=n^{-s}/2$ at
$z=\lambda/(2k_F)$. Hence the two quadratic forms differ by
\[
 \frac{\pi^2}{k_F}\big(D(z)^{-1}-G(z)\big)h^{2\theta}n^{-2s}
 =\frac{\pi^2}{k_F}\Big(\frac{2\pi}{\lambda}\Big)^{2s}
 \big(D(z)^{-1}-G(z)\big)h^{2s+2\theta} .
\]
For sufficiently large fixed $\lambda$ the factor $D(z)^{-1}-G(z)$ is
nonzero. A bound $Ch^6$ on the difference therefore requires
$s\ge3-\theta$.
\end{remark}

\medskip

\noindent\textbf{Acknowledgments.} The author acknowledges funding from
the European Research Council through ERC-2021-STG Grant Agreement
No.~101041487 \mbox{(REGAL)}.

\medskip

\noindent\textbf{AI disclosure.} The large language models Claude
Fable~5.2 and Claude Opus~5.5 (Anthropic), and GPT-6.2 Astra (OpenAI),
were used throughout the development of this paper. The author has
reviewed all content and takes full responsibility for the contents of
this paper.

\medskip

\noindent\textbf{Lean formalization.} The Lean~4 project in
\texttt{lean/}\footnote{Available at
\url{https://github.com/xyzw/kin_grad}.}
formalizes the main theorem and its proof relative to well-known results
from analysis and explicit semiclassical estimates.

\section{Proofs}

\subsection{Notation}\label{sec:notation}

For a periodic $f$ we use the Fourier coefficients
\[
 \widehat f(k)=\int_Q f(x)e^{-2\pi i k\cdot x}\,\dd x,\qquad k\in\ZZ^3.
\]
Below, $C$ and $c$ denote positive constants whose values may change from
line to line. They never depend on $h$, $x$, $E$ or on the choice of a
potential within the class defined in Section~\ref{sec:sharp}. We write
$\|f\|_{C^k}=\max_{|\alpha|\le k}\sup_x|\partial^\alpha f(x)|$.

\subsubsection{Bloch--Floquet decomposition}
Let $Q^*=[-\pi,\pi)^3$. By the
Bloch--Floquet decomposition~\cite[Sec.~XIII.16]{reed1978methods},
\cite[Ch.~7]{lewin2024spectral}, a periodic $A$ is unitarily equivalent to a direct integral
$\int^\oplus_{Q^*}A_q\,\dd q/(2\pi)^3$ of operators $A_q$ on $L^2(\TT^3)$,
and
\begin{equation}\label{eq:bloch-trace}
 \Tr_Q A=\frac{1}{(2\pi)^3}\int_{Q^*}\Tr_{L^2(\TT^3)}A_q\,\dd q .
\end{equation}
Similarly, for $B,\gamma\ge0$ on $L^2(\TT^3)$, with $B$ possibly unbounded,
we write
\[
 \Tr_{L^2(\TT^3)}(B\gamma)=\Tr_{L^2(\TT^3)}(B^{1/2}\gamma B^{1/2}).
\]
The fibers of $-\Delta$ are the operators $(-i\nabla+q)^2$ on
$L^2(\TT^3)$, and multiplication by a periodic function acts in each
fiber as multiplication by the same function. Thus $\Tr_Q$ averages the traces of all Bloch fibers
with the normalized quasimomentum measure. In particular it retains the
continuum of occupied momenta even for a constant potential.

\subsubsection{The free Fermi gas}
For $w>0$ the free Fermi gas on $\RR^3$ with
Fermi energy $w$ is the Fermi sea
\[
 \gamma_w=\1_{(-\infty,w)}(-\Delta),\qquad
 \gamma_w(x,y)=\frac{1}{(2\pi)^3}\int_{|k|^2<w}e^{ik\cdot(x-y)}\,\dd k,
\]
in which every plane wave $e^{ik\cdot x}$ with $|k|^2<w$ is occupied. Its
density and its kinetic energy per unit volume are the constants
\[
 \rho_{\gamma_w}=\frac{1}{(2\pi)^3}\int_{|k|^2<w}\dd k=\frac{w^{3/2}}{6\pi^2},
 \qquad
 \Tr_Q(-\Delta\gamma_w)=\frac{1}{(2\pi)^3}\int_{|k|^2<w}|k|^2\,\dd k
 =\frac{w^{5/2}}{10\pi^2}.
\]
Eliminating $w$ gives $\Tr_Q(-\Delta\gamma_w)=t(\rho_{\gamma_w})$,
where
\[
 t(\rho)=c_\TF\,\rho^{5/3}
\]
is the integrand of $T_\TF$. The pressure of the Fermi sea is
\[
 p(w)=\Tr_Q(-\Delta-w)_-
 =\frac{1}{(2\pi)^3}\int_{\RR^3}\big(|k|^2-w\big)_-\,\dd k
 =\frac{w_+^{5/2}}{15\pi^2},\qquad w\in\RR,
\]
where $x_\pm=\max\{\pm x,0\}$, also for self-adjoint operators via the
spectral theorem. We work with the pressure rather than with the
kinetic energy because it is a function of the potential, not of the
density. Indeed, Proposition~\ref{prop:lower} below with $h=1$ and $u\equiv w$
shows that
$-p(w)$ is the least value of $\Tr_Q\big((-\Delta-w)\gamma\big)$ over all
one-particle density matrices $\gamma$, attained at $\gamma_w$. This
minimization carries no density constraint, and the density and the
kinetic energy are recovered from $p$ by differentiation. The first
derivative $p'(w)=w_+^{3/2}/(6\pi^2)$ is the density of $\gamma_w$. The
second derivative $p''(w)=w_+^{1/2}/(4\pi^2)$ is the derivative of the
density with respect to the Fermi energy, which equals the squared
density times the compressibility. For $u>0$ and $\rho=p'(u)$,
\begin{equation}\label{eq:legendre-TF}
 u\rho-p(u)=\frac{u^{5/2}}{10\pi^2}=t(\rho).
\end{equation}
Since $p$ is convex,
\[
 t(\rho)=\sup_{u\in\RR}\big(u\rho-p(u)\big)
\]
is the Legendre transform of $p$.

For a constant density $\rho_0>0$ we have $T(\rho_0)=t(\rho_0)$.
For the lower bound let $\gamma$ be a one-particle density matrix with
$\rho_\gamma=\rho_0$ and let $u\in\RR$. Then
$\Tr_Q\gamma=\int_Q\rho_\gamma\,\dd x=\rho_0$, so the minimization
property of $p$ stated above gives
\[
 \Tr_Q(-\Delta\gamma)-u\rho_0=\Tr_Q\big((-\Delta-u)\gamma\big)\ge-p(u).
\]
Taking the infimum over $\gamma$ and then the supremum over $u$, we
obtain
\[
 T(\rho_0)\ge\sup_{u\in\RR}\big(u\rho_0-p(u)\big)=t(\rho_0).
\]
For the upper bound take $u=(6\pi^2\rho_0)^{2/3}$, so that
$p'(u)=\rho_0$. The Fermi sea $\gamma_u$ is translation invariant, in
particular periodic, so it is a one-particle density matrix. Its
density is the constant $\rho_0$, hence it is admissible
in~\eqref{eq:T}. Therefore
\[
 T(\rho_0)\le\Tr_Q(-\Delta\gamma_u)=\frac{u^{5/2}}{10\pi^2}=t(\rho_0)
\]
by~\eqref{eq:legendre-TF}, as we wanted.

\subsection{Fermi gas in an external potential}\label{sec:potential}

For $h>0$ and real $u\in C^\infty(\TT^3)$, we consider the Fermi gas in
the external potential $-u$ with Fermi level zero, so that $u$ plays
the role of a local Fermi energy. Set
\[
 \gamma^h_u=\1_{(-\infty,0)}(-h^2\Delta-u).
\]
Since $u$ is $\ZZ^3$-periodic, $\gamma^h_u$ is periodic, but for
nonconstant $u$ it is in general no longer translation invariant.
Its normalized density is $\rho^h(x;u)=h^3\,\gamma^h_u(x,x)$, and for
$E\in\RR$ we have
\[
 \rho^h(x;u+E)=h^3\,\1_{(-\infty,E)}(-h^2\Delta-u)(x,x).
\]
The local pressure is
\[
 p^h(x;u)=h^3\,(-h^2\Delta-u)_-(x,x),
\]
and the pressure is
\begin{equation}\label{eq:bulk-pressure}
 P^h(u)=\int_Q p^h(x;u)\,\dd x=h^3\Tr_Q(-h^2\Delta-u)_- .
\end{equation}
The kernels are smooth by Lemma~\ref{lem:kernels}. Finally, let
\begin{equation}\label{eq:J}
 \boxed{e^h(\rho,u)=\int_Q u\rho\,\dd x-P^h(u).}
\end{equation}
We call $e^h$ the dual functional.

The proof of Theorem~\ref{thm:main} follows the same route as for the
free Fermi gas, with a nonconstant potential $u$. We do not analyze
the constrained search $T(\rho)$ directly. Instead we expand the pressure
$P^h(u)$, which reduces to $p(w)$ for a constant $u\equiv w$, and use
the dual functional $e^h(\rho,u)$.
The next proposition shows that $e^h(\rho,u)$ bounds
$h^5T(h^{-3}\rho)$ from below for every $u$, and that it equals the
kinetic energy $h^3\Tr_Q(-h^2\Delta\gamma^h_u)$ of $\gamma^h_u$ when
$\rho^h(\cdot;u)=\rho$. Theorem~\ref{thm:trial} shows that the bound is sharp
up to $O(h^6)$ for a suitable $u$.

\begin{proposition}[Lower bound]\label{prop:lower}
Let $u\in C^\infty(\TT^3)$ be real. For every one-particle density matrix $\gamma$,
\begin{equation}\label{eq:dual}
 h^3\Tr_Q(-h^2\Delta\gamma)-h^3\int_Q u\rho_\gamma\,\dd x
 \ \ge\ -P^h(u),
\end{equation}
with equality for $\gamma=\gamma^h_u$. Consequently, for every $\rho\ge0$
with $\sqrt\rho\in H^1(\TT^3)$,
\begin{equation}\label{eq:dual-lower}
 h^5T(h^{-3}\rho)\ \ge\ e^h(\rho,u).
\end{equation}
\end{proposition}

In other words, the Fermi density $\rho^h(\cdot;u)$
is a subgradient of $P^h$ at $u$. Indeed, applying~\eqref{eq:dual} at a
real smooth periodic potential $v$ to $\gamma^h_u$ and using equality at $u$ gives
\[
 P^h(v)\ge P^h(u)+\int_Q\big(v(x)-u(x)\big)\rho^h(x;u)\,\dd x .
\]

\begin{proof}
\textbf{Step 1. One fiber.} Decompose $\gamma=\int^\oplus\gamma_q$. The
fibers of $-h^2\Delta-u$ are the operators $h^2(-i\nabla+q)^2-u$ on $L^2(\TT^3)$. By
\eqref{eq:bloch-trace}, for almost every $q$ we have $0\le\gamma_q\le\1$,
$\Tr_{L^2(\TT^3)}\gamma_q<\infty$ and
$\Tr_{L^2(\TT^3)}\big((-i\nabla+q)^2\gamma_q\big)<\infty$. The operator $h^2(-i\nabla+q)^2-u$
is self-adjoint, bounded below and has compact resolvent. Let
$\varphi_1,\varphi_2,\dots$ be an orthonormal basis of eigenfunctions,
\[
 \big(h^2(-i\nabla+q)^2-u\big)\varphi_j=\lambda_j\varphi_j .
\]
Write
\[
 \gamma_q=\sum_i\mu_i|\psi_i\rangle\langle\psi_i|
\]
with $\psi_i$ in $H^1(\TT^3)$, the form domain of $h^2(-i\nabla+q)^2-u$. Its
quadratic form is $\psi\mapsto\sum_j\lambda_j|\langle\varphi_j,\psi\rangle|^2$
on $H^1(\TT^3)$. Evaluating it at each $\psi_i$ and summing with the weights
$\mu_i$ gives
\begin{align*}
 h^2\Tr_{L^2(\TT^3)}\big((-i\nabla+q)^2\gamma_q\big)
 -\Tr_{L^2(\TT^3)}(u\gamma_q)
 &=\sum_i\mu_i\sum_j\lambda_j|\langle\varphi_j,\psi_i\rangle|^2\\
 &=\sum_j\lambda_j\langle\varphi_j,\gamma_q\varphi_j\rangle .
\end{align*}
The sums may be exchanged by Tonelli's theorem, applied with
$\lambda_j+\|u\|_\infty\ge0$ in place of $\lambda_j$, since
$\sum_i\mu_i\sum_j|\langle\varphi_j,\psi_i\rangle|^2=\Tr_{L^2(\TT^3)}\gamma_q<\infty$.
As $0\le\langle\varphi_j,\gamma_q\varphi_j\rangle\le1$, the right side is at
least
\[
 \sum_{\lambda_j<0}\lambda_j=-\Tr_{L^2(\TT^3)}\big(h^2(-i\nabla+q)^2-u\big)_- .
\]
We have shown that for almost every $q\in Q^*$,
\begin{multline}\label{eq:fiber-bound}
 h^2\Tr_{L^2(\TT^3)}\big((-i\nabla+q)^2\gamma_q\big)
 -\Tr_{L^2(\TT^3)}(u\gamma_q)\\
 \ge-\Tr_{L^2(\TT^3)}\big(h^2(-i\nabla+q)^2-u\big)_- ,
\end{multline}
with equality for $\gamma_q=\1_{(-\infty,0)}\big(h^2(-i\nabla+q)^2-u\big)$.

\smallskip\noindent\textbf{Step 2. Averaging.} We integrate~\eqref{eq:fiber-bound} over $q\in Q^*$
with respect to $(2\pi)^{-3}\dd q$. By~\eqref{eq:bloch-trace} this gives
\[
 \Tr_Q(-h^2\Delta\gamma)-\Tr_Q(u\gamma)\ge-\Tr_Q(-h^2\Delta-u)_- .
\]
Here $\Tr_Q(u\gamma)=\int_Qu\rho_\gamma\,\dd x$ by the definition of
$\rho_\gamma$ with $\varphi=u$, and $h^3\Tr_Q(-h^2\Delta-u)_-=P^h(u)$
by~\eqref{eq:bulk-pressure}. Multiplying by $h^3$ we obtain~\eqref{eq:dual}.
If $h^3\rho_\gamma=\rho$, the second term on the left
of~\eqref{eq:dual} equals $\int_Qu\rho$, and the first equals
$h^5\Tr_Q(-\Delta\gamma)$. Taking the infimum over such $\gamma$ and using the
definition~\eqref{eq:T} of $T$ at the density $h^{-3}\rho$ gives
\eqref{eq:dual-lower}.

\smallskip\noindent\textbf{Step 3. Equality.} The fibers of $\gamma^h_u$ are the
projections $\1_{(-\infty,0)}\big(h^2(-i\nabla+q)^2-u\big)$. By the min-max
principle and $u\le\|u\|_\infty$, the rank of such a projection is at most
the number of points of $2\pi\ZZ^3+q$ in the ball of radius
$h^{-1}\|u\|_\infty^{1/2}$, hence at most $N=C(1+h^{-3}\|u\|_\infty^{3/2})$,
uniformly in $q$. For $\lambda_j<0$ we have $h^2\|(-i\nabla+q)\varphi_j\|^2
=\lambda_j+\langle\varphi_j,u\varphi_j\rangle\le\|u\|_\infty$. Therefore
\begin{gather*}
 \Tr_{L^2(\TT^3)}\1_{(-\infty,0)}\big(h^2(-i\nabla+q)^2-u\big)\le N,\\
 \Tr_{L^2(\TT^3)}\Big((-i\nabla+q)^2\,
 \1_{(-\infty,0)}\big(h^2(-i\nabla+q)^2-u\big)\Big)
 \le Nh^{-2}\|u\|_\infty,
\end{gather*}
and by~\eqref{eq:bloch-trace}, $\Tr_Q\gamma^h_u<\infty$ and
$\Tr_Q(-\Delta\gamma^h_u)<\infty$.
Thus $\gamma^h_u$ is a one-particle density matrix, and by the equality case
of~\eqref{eq:fiber-bound}, equality holds in~\eqref{eq:dual} for
$\gamma=\gamma^h_u$.
\end{proof}

By Proposition~\ref{prop:lower}, the dual functional $e^h(\rho,u)$ bounds
$h^5T(h^{-3}\rho)$ from below for every $u$. For the matching upper bound
we need a trial
state whose density is exactly $\rho$. The states whose energy we can
compute, such as $\gamma^h_u$ and the mixtures of two Fermi projections
used in Section~\ref{sec:proof}, have densities that agree with $\rho$ only up
to small errors. To measure how far such a state is from equality in the
lower bound~\eqref{eq:dual}, we define the excess of a one-particle density
matrix $\gamma$ at a real $u\in C^\infty(\TT^3)$ as the difference of the
two sides of~\eqref{eq:dual},
\[
 \mathcal E_u(\gamma)=h^3\Tr_Q(-h^2\Delta\gamma)-h^3\int_Qu\rho_\gamma\,\dd x+P^h(u) .
\]
It is the excess grand potential of $\gamma$ over the Fermi sea $\gamma^h_u$.
By Proposition~\ref{prop:lower} it is nonnegative and vanishes for
$\gamma=\gamma^h_u$. The next theorem corrects the density by transporting a
state of density $m$ along a diffeomorphism\footnote{Similar ideas, in
which a state is deformed by a diffeomorphism in order to prescribe its
density, were used in the works of Bokanowski and
Gr\'ebert~\cite{bokanowski1996decomposition,bokanowski1996deformations,bokanowski1998utilization}.}
that pushes $m$ to $\rho$. The
cost is $2\mathcal E_u(\gamma)$ plus a term quadratic in $m-\rho$. In
particular, an error of order $h^3$ in the density costs only $O(h^6)$ in
energy.

The theorem involves the kinetic energy density $\tau_\gamma$ of the
state, a nonnegative function with
$\int_Q\tau_\gamma\,\dd x=\Tr_Q(-\Delta\gamma)$. It is defined in
Appendix~\ref{app:transport}, and for a smooth kernel it equals
$\tau_\gamma(x)=\nabla_x\cdot\nabla_y\gamma(x,y)|_{y=x}$.

\begin{theorem}[Upper bound via transport]\label{thm:trial}
Let $m,\rho\in C^2(\TT^3)$ be real functions such that $m(x)\ge c$ and
$\rho(x)\ge c$ for all $x\in\TT^3$, with some constant $c>0$, and
\[
 \int_Qm=\int_Q\rho .
\]
Let $\gamma$ be a one-particle density matrix such
that $h^3\rho_\gamma=m$ and $\tau_\gamma$ is bounded. Let $u\in C^\infty(\TT^3)$ be real. If
$\|m-\rho\|_2$ is sufficiently small, then for $0<h\le1$,
\begin{equation}\label{eq:upper}
 h^5T(h^{-3}\rho)
 \le e^h(\rho,u)+2\mathcal E_u(\gamma)+C\big(\|m-\rho\|_2^2+h^2\|\nabla(m-\rho)\|_2^2\big).
\end{equation}
The constant $C$ and the smallness threshold for $\|m-\rho\|_2$ depend only
on $c$ and on upper bounds for $\|m\|_{C^2}$, $\|\rho\|_{C^2}$,
$\|u\|_{C^2}$ and $\|h^5\tau_\gamma\|_\infty$. In particular, they do not
depend on $h$ as long as these four norms stay bounded.
\end{theorem}

The rather lengthy proof of the theorem is given in
Appendix~\ref{app:transport}.

\subsection{Local and integrated coefficients}\label{sec:local}

Proposition~\ref{prop:lower} and Theorem~\ref{thm:trial} show that
$h^5T(h^{-3}\rho)$ equals $e^h(\rho,u)$ up to $O(h^6)$ whenever there
is a state $\gamma$ as in Theorem~\ref{thm:trial} with
\[
 \mathcal E_u(\gamma)=O(h^6),\qquad
 \|m-\rho\|_2+h\|\nabla(m-\rho)\|_2=O(h^3).
\]
Below we construct such $u$ and $\gamma$ and expand
$e^h(\rho,u)=\int_Qu\rho-P^h(u)$ up to $O(h^6)$. Both tasks use expansions
of the local density $\rho^h(\cdot;u)$ and the local pressure $p^h(\cdot;u)$ in powers of
$h^2$ whose coefficients are local functions of $u$ and its derivatives. In
this subsection we compute these coefficients from the diagonal of the
kernel of the Schr\"odinger semigroup, and transfer them to general
functions of $-h^2\Delta-u$.

Let $\omega$ be a standard Brownian bridge in $\RR^3$ on $[0,1]$, that is,
$\omega(s)=B(s)-sB(1)$ for a standard Brownian motion $B$ in $\RR^3$ with
$B(0)=0$, and let $\mathbb E$ denote the expectation with respect to the law
of $B$. The bridge $\omega$ is a Brownian motion conditioned to return to the origin at
time one. Thus $\omega(0)=\omega(1)=0$, and $\omega$ is a centered Gaussian
process with covariance
\[
 \mathbb E\big(\omega^i(s)\omega^j(t)\big)=\delta_{ij}\,G(s,t),\qquad
 G(s,t)=\min(s,t)-st .
\]
In terms of $\omega$, the Feynman--Kac formula~\cite{simon2005functional}
on the diagonal reads
\begin{equation}\label{eq:feynman-kac}
 e^{-t(-\frac12\Delta+V)}(x,x)
 =(2\pi t)^{-3/2}\,\mathbb E\exp\Big(-t\int_0^1V\big(x+\sqrt t\,\omega(s)\big)\,\dd s\Big)
\end{equation}
for $t>0$, $x\in\RR^3$ and real, bounded, continuous $V$ on $\RR^3$. The free
heat kernel is $e^{t\Delta/2}(x,y)=(2\pi t)^{-3/2}e^{-|x-y|^2/(2t)}$, so the
prefactor is its value on the diagonal, and~\eqref{eq:feynman-kac} reduces to
it for $V=0$. The path $r\mapsto x+\sqrt t\,\omega(r/t)$, $r\in[0,t]$, is a
Brownian path of duration $t$ that starts and ends at $x$.

\begin{proposition}[Diagonal of the semigroup kernel]\label{prop:heat}
Let $u\in C^\infty(\RR^3)$ be real and bounded together with all its derivatives,
let $\beta>0$ and $K\in\NN_0$. Then, uniformly in $x\in\RR^3$,
\begin{equation}\label{eq:heat-expansion}
 h^3e^{\beta(h^2\Delta+u)}(x,x)
 =(4\pi\beta)^{-3/2}e^{\beta u(x)}
 \Big(\sum_{k=0}^Kh^{2k}c_{2k}(x,\beta;u)+O(h^{2K+2})\Big),
\end{equation}
where $c_0(x,\beta;u)=1$ and, for $k\ge1$, $c_{2k}(x,\beta;u)=\sum_{j=k+1}^{3k}
c_{2k,j}(x;u)\beta^j$. Each $c_{2k,j}(x;u)$ is a universal polynomial without
constant term in the derivatives $\partial^\alpha u(x)$ with
$1\le|\alpha|\le2k$. The $O$-constant depends on $\beta$, $K$ and
$\|u\|_{C^{2K+2}}$. Explicitly,
\begin{align}
 c_2(x,\beta;u)&=\frac{\beta^2}{6}\Delta u+\frac{\beta^3}{12}|\nabla u|^2,
 \label{eq:c2}\\
 c_4(x,\beta;u)&=\frac{\beta^3}{60}\Delta^2u
 +\beta^4\Big(\frac{(\Delta u)^2}{72}+\frac{|\D^2u|^2}{90}
 +\frac{\nabla u\cdot\nabla\Delta u}{30}\Big)\notag\\
 &\quad+\beta^5\Big(\frac{|\nabla u|^2\Delta u}{72}
 +\frac{\nabla u\cdot(\D^2u)\nabla u}{60}\Big)
 +\frac{\beta^6}{288}|\nabla u|^4 ,
 \label{eq:c4}
\end{align}
where $\D^2u$ is the Hessian and $|\D^2u|$ its Hilbert--Schmidt norm.
\end{proposition}

In particular, no odd powers of $h$ occur in~\eqref{eq:heat-expansion}. The
next coefficient $c_6$ is considerably longer and is not needed here.

\begin{proof}
\textbf{Step 1. Feynman--Kac formula.} We have
$\beta(h^2\Delta+u)=-t(-\frac12\Delta+V)$ with $t=2\beta h^2$ and
$V=-u/(2h^2)$. Since $tV=-\beta u$ and $\sqrt t=h(2\beta)^{1/2}$,
formula~\eqref{eq:feynman-kac} gives
\[
 \begin{gathered}
 h^3e^{\beta(h^2\Delta+u)}(x,x)=(4\pi\beta)^{-3/2}e^{\beta u(x)}F_x(h),\\
 F_x(h)=\mathbb E\exp\bigg(\beta\int_0^1\Big[u\big(x+h(2\beta)^{1/2}\omega(s)\big)
 -u(x)\Big]\dd s\bigg).
 \end{gathered}
\]
Here we used $(4\pi\beta)^{-3/2}=h^3(2\pi t)^{-3/2}$.

\smallskip\noindent\textbf{Step 2. Taylor expansion.} The function $h\mapsto F_x(h)$ is smooth.
Its $m$-th derivative is the expectation of a polynomial in
$(2\beta)^{1/2}\omega(s)$ and in derivatives of $u$ of order at most $m$, times
the exponential. The exponential is bounded by $e^{2\beta\|u\|_\infty}$, and
$\mathbb E(1+\sup_s|\omega(s)|)^m<\infty$. Hence $|\partial_h^mF_x|\le C_m$
uniformly in $x$ and $h$. Taylor's formula at $h=0$ with remainder of order
$2K+2$ gives~\eqref{eq:heat-expansion} with
$c_{2k}=\partial_h^{2k}F_x(0)/(2k)!$. The odd Taylor coefficients vanish
because $\omega$ and $-\omega$ have the same law.

\smallskip\noindent\textbf{Step 3. Wick's rule.} Put $\varkappa=h(2\beta)^{1/2}$ and let
\begin{align*}
 X_m&=\int_0^1(\D^mu)(x)[\omega(s),\dots,\omega(s)]\,\dd s\\
 &=\partial_{i_1}\cdots\partial_{i_m}u(x)
   \int_0^1\omega^{i_1}(s)\cdots\omega^{i_m}(s)\,\dd s
\end{align*}
be the integrated $m$-th differential, written in the second line in
coordinates with summation over repeated indices. The exponent
$\beta\int_0^1[u(x+\varkappa\omega(s))-u(x)]\,\dd s$ in $F_x$ has the Taylor
series $\beta\sum_{m\ge1}\varkappa^mX_m/m!$ in $\varkappa$, obtained by expanding
$u$ about $x$. Since $c_{2k}=\partial_h^{2k}F_x(0)/(2k)!$ and the
derivatives may be taken inside the expectation by Step~2, $c_{2k}$ is
$(2\beta)^k$ times the coefficient of $\varkappa^{2k}$ in the formal power
series $\mathbb E\exp(\beta\sum_m\varkappa^mX_m/m!)$. This coefficient is a
finite sum of moments $\mathbb E(X_{m_1}\cdots X_{m_r})$ with
$m_1+\dots+m_r=2k$. This shows the stated
structure of $c_{2k}$. A term with $r\ge1$ factors $X_m$ carries the power
$\beta^{k+r}$, and $r\le2k$. The process $\omega$ is Gaussian, so the
moments are given by Wick's rule: for a centered Gaussian vector
$(Y_1,\dots,Y_n)$,
\[
 \mathbb E(Y_1\cdots Y_n)=\sum_{\pi}\prod_{\{a,b\}\in\pi}\mathbb E(Y_aY_b),
\]
where $\pi$ runs over the partitions of $\{1,\dots,n\}$ into pairs. In
particular, odd moments vanish. We apply it to $Y_a=\omega^{i_a}(s_a)$, for
which $\mathbb E(Y_aY_b)=\delta_{i_ai_b}G(s_a,s_b)$.

\smallskip\noindent\textbf{Step 4. Calculation of $\boldsymbol{c_2}$.} Expanding the exponential in
$\mathbb E\exp(\beta\varkappa X_1+\frac\beta2\varkappa^2X_2+\dots)$, the
coefficient of $\varkappa^2$ is
\[
 \tfrac\beta2\,\mathbb EX_2+\tfrac{\beta^2}2\,\mathbb EX_1^2 .
\]
In $\mathbb EX_2$ the factors $\omega^i(s)\omega^j(s)$ form the only pair,
and $\delta_{ij}$ contracts the Hessian to its trace. Since
$\int_0^1(s-s^2)\,\dd s=\frac16$,
\[
 \mathbb EX_2=\partial_i\partial_ju(x)\,\delta_{ij}\int_0^1G(s,s)\,\dd s
 =\tfrac16\Delta u .
\]
In $\mathbb EX_1^2$ the pair joins the two factors, and $\delta_{ij}$ gives a
scalar product. Since $\iint\min(s,t)\,\dd s\,\dd t=\frac13$ and
$\iint st\,\dd s\,\dd t=\frac14$, with the double integrals over $[0,1]^2$,
\[
 \mathbb EX_1^2=\partial_iu(x)\,\partial_ju(x)\,\delta_{ij}
 \iint G(s,t)\,\dd s\,\dd t=\tfrac1{12}|\nabla u|^2 .
\]
By Step~3, $c_2$ is $2\beta$ times the coefficient of $\varkappa^2$, that is,
$2\beta\big(\frac\beta{12}\Delta u+\frac{\beta^2}{24}|\nabla u|^2\big)$,
which is~\eqref{eq:c2}.

\begin{figure}[t]
\centering
\tikzset{v/.style={circle,fill,inner sep=1.4pt},
         lab/.style={font=\scriptsize,below=1pt}}
\newcommand{\vtx}[3]{\node[v] (#1) at (#2) {};
  \node[lab] at (#1) {$X_{#3}$};}
\newcommand{\lp}[3]{\draw (#1) .. controls +(#2:0.75) and +(#3:0.75) .. (#1);}
\renewcommand{\arraystretch}{1.2}
\begin{tabular}{@{}l@{\qquad}c@{\qquad}c@{}}
$\mathbb EX_4$ &
\begin{tikzpicture}[baseline=-2pt]
 \vtx{a}{0,0}{4}\lp{a}{15}{75}\lp{a}{105}{165}
\end{tikzpicture} & \\[-2pt]
& $3\cdot\frac1{30}\,\Delta^2u$ & \\[8pt]
$\mathbb EX_1X_3$ &
\begin{tikzpicture}[baseline=-2pt]
 \vtx{a}{0,0}{1}\vtx{b}{1,0}{3}\draw (a)--(b);\lp{b}{50}{130}
\end{tikzpicture} & \\[-2pt]
& $3\cdot\frac1{60}\,\nabla u\cdot\nabla\Delta u$ & \\[8pt]
$\mathbb EX_2^2$ &
\begin{tikzpicture}[baseline=-2pt]
 \vtx{a}{0,0}{2}\vtx{b}{1,0}{2}\lp{a}{50}{130}\lp{b}{50}{130}
\end{tikzpicture} &
\begin{tikzpicture}[baseline=-2pt]
 \vtx{a}{0,0}{2}\vtx{b}{1,0}{2}
 \draw (a) to[bend left=35] (b);\draw (a) to[bend right=35] (b);
\end{tikzpicture} \\[-2pt]
& $1\cdot\frac1{36}\,(\Delta u)^2$ & $2\cdot\frac1{90}\,|\D^2u|^2$ \\[8pt]
$\mathbb EX_1^2X_2$ &
\begin{tikzpicture}[baseline=-2pt]
 \vtx{a}{0,0}{1}\vtx{b}{0.8,0}{1}\vtx{c}{1.8,0}{2}
 \draw (a)--(b);\lp{c}{50}{130}
\end{tikzpicture} &
\begin{tikzpicture}[baseline=-2pt]
 \vtx{a}{0,0}{1}\vtx{c}{1,0}{2}\vtx{b}{2,0}{1}
 \draw (a)--(c)--(b);
\end{tikzpicture} \\[-2pt]
& $1\cdot\frac1{72}\,|\nabla u|^2\Delta u$
& $2\cdot\frac1{120}\,\nabla u\cdot(\D^2u)\nabla u$ \\[8pt]
$\mathbb EX_1^4$ &
\begin{tikzpicture}[baseline=-2pt]
 \vtx{a}{0,0}{1}\vtx{b}{0.8,0}{1}\vtx{c}{1.6,0}{1}\vtx{d}{2.4,0}{1}
 \draw (a)--(b);\draw (c)--(d);
\end{tikzpicture} & \\[-2pt]
& $3\cdot\frac1{144}\,|\nabla u|^4$ &
\end{tabular}
\caption{Pairing diagrams for the moments in Step~5 of the proof of
Proposition~\ref{prop:heat}. A vertex $X_m$ carries $m$ factors $\omega^i(s)$ at a
common time $s$. A loop pairs two factors of the same vertex and produces a
Laplacian and the weight $G(s,s)$. An edge between two vertices produces a
scalar product and the weight $G(s,t)$.}
\label{fig:pairings}
\end{figure}
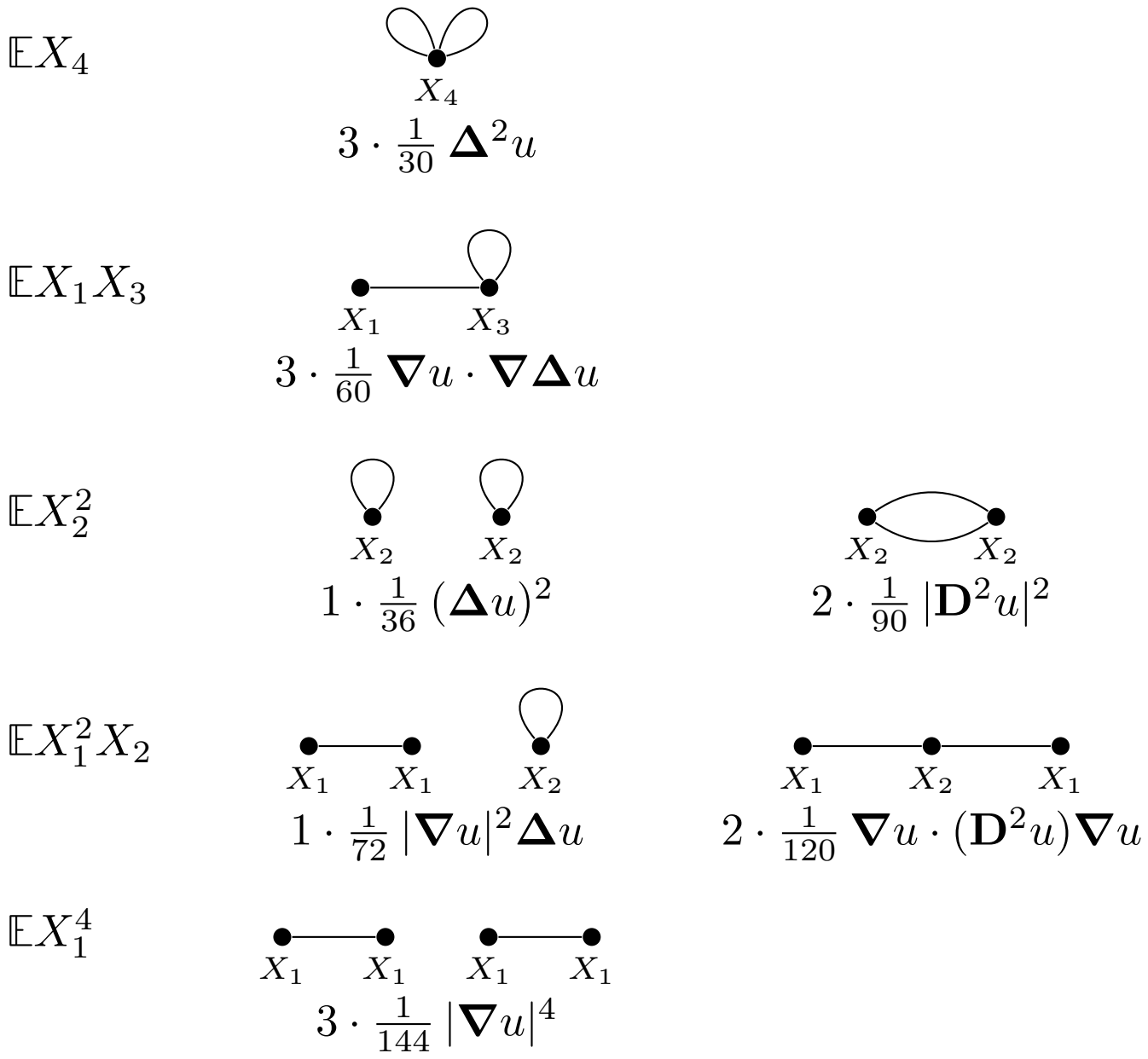

\smallskip\noindent\textbf{Step 5. Calculation of $\boldsymbol{c_4}$.} The coefficient of $\varkappa^4$ is
\[
 \frac{\beta}{24}\mathbb EX_4
 +\beta^2\Big(\frac18\mathbb EX_2^2+\frac16\mathbb EX_1X_3\Big)
 +\frac{\beta^3}4\mathbb EX_1^2X_2+\frac{\beta^4}{24}\mathbb EX_1^4 .
\]
Wick's rule as in Step~4, together with the integrals there and
\[
 \int_0^1\!G(s,s)^2\dd s=\tfrac1{30},\qquad
 \int_0^1\!G(s,t)\,\dd s=\tfrac12G(t,t),\qquad
 \iint G^2=\tfrac1{90},
\]
gives, with the pairings shown in Figure~\ref{fig:pairings},
\[
 \begin{gathered}
 \mathbb EX_4=\tfrac1{10}\Delta^2u,\qquad
 \mathbb EX_1X_3=\tfrac1{20}\nabla u\cdot\nabla\Delta u,\qquad
 \mathbb EX_2^2=\tfrac1{36}(\Delta u)^2+\tfrac1{45}|\D^2u|^2,\\
 \mathbb EX_1^2X_2=\tfrac1{72}|\nabla u|^2\Delta u
 +\tfrac1{60}\nabla u\cdot(\D^2u)\nabla u,\qquad
 \mathbb EX_1^4=\tfrac1{48}|\nabla u|^4 .
 \end{gathered}
\]
For instance, $\mathbb EX_1X_3$ has three pairings. Each contributes
$\nabla u\cdot\nabla\Delta u$ times
\[
 \iint G(s,t)G(t,t)\,\dd s\,\dd t=\frac12\int_0^1G(t,t)^2\,\dd t=\frac1{60}.
\]
In $\mathbb EX_1^2X_2$, each of the two pairings that link $X_2$ to both
factors $X_1$ contributes $\nabla u\cdot(\D^2u)\nabla u$ times
$\int_0^1(\frac12G(r,r))^2\dd r=\frac1{120}$. Multiplying the coefficient of
$\varkappa^4$ by $4\beta^2$ gives~\eqref{eq:c4}.
\end{proof}

For real $u\in C^\infty$ and points where $u(x)>0$, we define the local
density and pressure coefficients
\begin{equation}\label{eq:coeff}
 \begin{gathered}
 D_{2k}(x;u)=\sum_jc_{2k,j}(x;u)\,p^{(j+1)}(u(x)),\qquad
 \fp_{2k}(x;u)=\sum_jc_{2k,j}(x;u)\,p^{(j)}(u(x)),\\
 P_{2k}(u)=\int_Q\fp_{2k}(x;u)\,\dd x .
 \end{gathered}
\end{equation}
Thus each $\beta^j$ in $c_{2k}(x,\beta;u)$ is replaced by $p^{(j+1)}(u(x))$,
respectively $p^{(j)}(u(x))$. In particular $D_0(x;u)=p'(u(x))$, $\fp_0(x;u)=p(u(x))$, and
\begin{align}
 D_2(x;u)&=\frac{2p'''(u)\Delta u+p^{(4)}(u)|\nabla u|^2}{12},
 \label{eq:D2}\\
 D_4(x;u)&=\frac{p^{(4)}(u)\Delta^2u}{60}
 +p^{(5)}(u)\Big(\frac{(\Delta u)^2}{72}+\frac{|\D^2u|^2}{90}
 +\frac{\nabla u\cdot\nabla\Delta u}{30}\Big)\notag\\
 &\quad+p^{(6)}(u)\Big(\frac{|\nabla u|^2\Delta u}{72}
 +\frac{\nabla u\cdot(\D^2u)\nabla u}{60}\Big)
 +\frac{p^{(7)}(u)|\nabla u|^4}{288}.
 \label{eq:D4}
\end{align}
The local pressure coefficients $\fp_2(x;u)$ and $\fp_4(x;u)$ are
obtained
from~\eqref{eq:D2} and~\eqref{eq:D4} by lowering the order of every
derivative of $p$ by one. Since the $c_{2k,j}$ involve only derivatives of
$u$, we have $c_{2k,j}(x;u+E)=c_{2k,j}(x;u)$ for constants $E$, and hence
$D_{2k}(x;u+E)=\sum_jc_{2k,j}(x;u)\,p^{(j+1)}(u(x)+E)$.

Proposition~\ref{prop:heat} expands only the semigroup, that is, the function
$\lambda\mapsto e^{-\beta\lambda}$ of $-h^2\Delta-u$. The local density
and the local pressure correspond instead to the functions $\1_{(-\infty,E)}(\lambda)$ and
$(E-\lambda)_+$. The next theorem expands $h^3\varphi(-h^2\Delta-u)(x,x)$ for
$\varphi\in\mathcal S(\RR)$; the passage to these two nonsmooth functions is
carried out in Section~\ref{sec:sharp}. The coefficients of the expansion are distributions $\nu_k(x;u)$ in
the energy variable $\lambda$, and we identify them by comparing their
Laplace transforms with Proposition~\ref{prop:heat}. This is the rigorous
counterpart of the inverse Laplace transform in the formal
derivation~\cite[Sec.~6.7]{parr1989density}. Pairing a distribution with
$\1_{(-\infty,E)}$ or with $(E-\lambda)_+$ amounts to taking its first or
second primitive at $E$, so the local density and pressure coefficients
are
primitives of the $\nu_{2k}$. We define these primitives as follows.

Let $\nu$ be a distribution on $\RR$ with
$\supp\nu\subset[a,\infty)$. A primitive of $\nu$ is a
distribution on $\RR$ whose derivative is $\nu$. Any two primitives
differ by a constant. Since $\nu=0$ on $(-\infty,a)$, every primitive
equals a constant on $(-\infty,a)$. The first primitive $\pint\nu$ is
the primitive for which this constant is zero. The second primitive
is $\piint\nu=\pint(\pint\nu)$. If $\nu$ is a measure, then both are
functions,
\[
 \big(\pint\nu\big)(E)=\nu\big((-\infty,E)\big),\qquad
 \big(\piint\nu\big)(E)=\int(E-\lambda)_+\,\dd\nu(\lambda) .
\]
The second one is continuous. The first one has locally bounded
variation and jumps at the atoms of $\nu$, so it is continuous only
when $\nu$ has no atoms. For example, the density of states
$\nu(\lambda)=\lambda_+^{1/2}/(4\pi^2)$ of the free Fermi gas has
$\pint\nu=p'$ and $\piint\nu=p$. In general, for
$\varphi\in C_c^\infty(\RR)$ we have
$\langle\nu,\varphi\rangle=-\langle\pint\nu,\varphi'\rangle
=\langle\piint\nu,\varphi''\rangle$.

\begin{theorem}[Local functional calculus]\label{thm:fc}
Let $\cU$ be a family of real functions in $C^\infty(\RR^3)$ that is bounded
in every $C^m(\RR^3)$. For $k\in\NN_0$, $u\in\cU$ and $x\in\RR^3$ there are
distributions $\nu_k(x;u)\in\mathcal S'(\RR)$ with the following
properties.
\begin{enumerate}
\item[(i)] $\nu_k(x;u)$ is a finite linear combination of the
distributions $\partial_\lambda^j(\lambda+u(x))_+^{s}$ with $j\in\NN_0$
and $s\in\frac12+\NN_0$. Each coefficient is a polynomial in finitely
many derivatives $\partial^\alpha u(x)$, and the polynomial does not
depend on $u$ or $x$. In particular $\nu_k(x;u)$ is supported in
$[-u(x),\infty)$ and smooth on $(-u(x),\infty)$.
\item[(ii)] For every $\varphi\in\mathcal S(\RR)$ and $K\in\NN_0$,
\[
 \sup_{x\in\RR^3,\,u\in\cU}\Big|h^3\varphi(-h^2\Delta-u)(x,x)
 -\sum_{k=0}^Kh^k\langle\nu_k(x;u),\varphi\rangle\Big|
 \le C_{K,\varphi}h^{K+1}.
\]
\item[(iii)] $\nu_k=0$ for odd $k$, and for $k\ge1$,
\[
 \nu_{2k}(x;u)=\sum_{j=k+1}^{3k}c_{2k,j}(x;u)\,\partial_\lambda^j\nu_0(x;u),
 \qquad \nu_0(x;u)(\lambda)=\frac{1}{4\pi^2}\big(\lambda+u(x)\big)_+^{1/2}.
\]
\item[(iv)] For $E>-u(x)$,
\[
 \big(\pint\nu_{2k}(x;u)\big)(E)=D_{2k}(x;u+E),\qquad
 \big(\piint\nu_{2k}(x;u)\big)(E)=\fp_{2k}(x;u+E).
\]
\end{enumerate}
\end{theorem}

For example, by~(iii) and~\eqref{eq:c2},
\[
 \nu_2(x;u)=\frac{\Delta u(x)}{6}\,\partial_\lambda^2\nu_0(x;u)
 +\frac{|\nabla u(x)|^2}{12}\,\partial_\lambda^3\nu_0(x;u).
\]
The proof of the theorem is given in Appendix~\ref{app:fc}.

The integrated coefficients $P_{2k}(u)$ of~\eqref{eq:coeff} simplify
after integration by parts.

\begin{lemma}[Integrated coefficients]\label{lem:integrated}
Let $u\in C^\infty(\TT^3)$ be real with $u>0$. Then
\begin{align}
 P_0(u)&=\int_Qp(u(x))\,\dd x,\qquad
 P_2(u)=-\frac1{12}\int_Qp'''(u(x))\,|\nabla u(x)|^2\,\dd x,\label{eq:P2}\\
 P_4(u)&=\int_Q\Big(\frac{p^{(4)}(u(x))}{120}\big(\Delta u(x)\big)^2
 +\frac{p^{(5)}(u(x))}{180}\,|\nabla u(x)|^2\Delta u(x)\notag\\
 &\qquad\quad+\frac{p^{(6)}(u(x))}{1440}\,|\nabla u(x)|^4\Big)\dd x .\label{eq:pressure-coeff}
\end{align}
Moreover, for real $w\in C^\infty(\TT^3)$,
\begin{equation}\label{eq:D2-variation}
 \frac{\dd}{\dd t}P_2(u+tw)\Big|_{t=0}=\int_QD_2(x;u)\,w(x)\,\dd x .
\end{equation}
\end{lemma}

\begin{proof}
All integrals are over $Q$, and we integrate by parts on $\TT^3$ without
boundary terms.

\emph{$P_2$.} By~\eqref{eq:D2},
\[
 P_2=\int\Big(\frac16p''(u)\Delta u+\frac1{12}p'''(u)|\nabla u|^2\Big),
 \qquad \int p''(u)\Delta u=-\int p'''(u)|\nabla u|^2 .
\]

\emph{$P_4$.} Let
\[
 \begin{aligned}
 \mathcal I_1&=\int_Qp^{(4)}(u(x))\big(\Delta u(x)\big)^2\,\dd x,\\
 \mathcal I_2&=\int_Qp^{(5)}(u(x))\,|\nabla u(x)|^2\Delta u(x)\,\dd x,\\
 \mathcal I_3&=\int_Qp^{(6)}(u(x))\,|\nabla u(x)|^4\,\dd x,\\
 \mathcal J&=\int_Qp^{(5)}(u(x))\,\nabla u(x)\cdot\big(\D^2u(x)\big)\nabla u(x)\,\dd x .
 \end{aligned}
\]
Integration by parts gives
\[
 \begin{aligned}
 \int_Qp'''(u(x))\,\Delta^2u(x)\,\dd x&=\mathcal I_1+\mathcal I_2,\\
 \int_Qp^{(4)}(u(x))\,\nabla u(x)\cdot\nabla\Delta u(x)\,\dd x
   &=-(\mathcal I_1+\mathcal I_2),\\
 \int_Qp^{(4)}(u(x))\,|\D^2u(x)|^2\,\dd x
   &=\mathcal I_1+\mathcal I_2-\mathcal J,\\
 \mathcal J&=-\tfrac12(\mathcal I_2+\mathcal I_3).
 \end{aligned}
\]
For the first two, use $\nabla p'''(u)=p^{(4)}(u)\nabla u$ and
\[
 \operatorname{div}\big(p^{(4)}(u)\nabla u\big)=p^{(5)}(u)|\nabla u|^2+p^{(4)}(u)\Delta u .
\] For the third, use
$\partial_i(\partial_i\partial_ju)=\partial_j\Delta u$. For the fourth, use
$(\D^2u)\nabla u=\frac12\nabla|\nabla u|^2$. By~\eqref{eq:coeff},
$P_4=\int\fp_4$ with
\[
 \begin{aligned}
 \fp_4={}&\frac{p'''(u)\Delta^2u}{60}
 +p^{(4)}(u)\Big(\frac{(\Delta u)^2}{72}+\frac{|\D^2u|^2}{90}
 +\frac{\nabla u\cdot\nabla\Delta u}{30}\Big)\\
 &+p^{(5)}(u)\Big(\frac{|\nabla u|^2\Delta u}{72}+\frac{\nabla u\cdot(\D^2u)\nabla u}{60}\Big)
 +\frac{p^{(6)}(u)|\nabla u|^4}{288}.
 \end{aligned}
\]
Inserting the identities, we obtain the stated
formula~\eqref{eq:pressure-coeff}.

\emph{Variation.} By~\eqref{eq:P2},
\[
 \begin{aligned}
 \frac{\dd}{\dd t}P_2(u+tw)\Big|_{t=0}
 &=-\frac1{12}\int\big(p^{(4)}(u)|\nabla u|^2w+2p'''(u)\,\nabla u\cdot\nabla w\big)\\
 &=\frac1{12}\int\big(p^{(4)}(u)|\nabla u|^2+2p'''(u)\Delta u\big)w ,
 \end{aligned}
\]
using $-\int p'''(u)\nabla u\cdot\nabla w=\int(p^{(4)}(u)|\nabla u|^2+p'''(u)\Delta u)w$. This is
$\int D_2(\cdot;u)w$ by~\eqref{eq:D2}.
All these identities extend to positive $u\in C^4(\TT^3)$ and real
$w\in C^2(\TT^3)$ by periodic mollification, since the integrands
converge uniformly.
\end{proof}

\subsection{Sharp expansions at fixed potential}\label{sec:sharp}

We need the expansions of the local density and the local pressure for
potentials
of limited regularity whose Fourier series is cut off at a frequency
$h^{-\delta}$. Let $u_0>0$ and $0<\theta<\frac12$, and fix $\delta$ with
\begin{equation}\label{eq:frequency-scales}
 \frac{(3-\theta)\theta}{12}<\delta<\frac\theta4 .
\end{equation}
This interval is nonempty. For $M>0$ the polynomial class
$\cP^h(u_0,\theta,M)$ consists of the potentials
$u=u_0+h^\theta w^h$, where $w^h$ is a real Fourier polynomial
satisfying
\begin{equation}\label{eq:cutoff-hyp}
 \widehat w^h(k)=0\quad(|k|>h^{-\delta}),\qquad
 \|w^h\|_{H^{12/\theta}}\le M .
\end{equation}
On this class we have $u\ge u_0/2$ for sufficiently small $h$, by
Sobolev embedding. All estimates in this subsection are uniform on the
class. The proof of the sharp expansions uses a quantitative form of
momentum localization on the energy shell,
Theorem~\ref{lem:truncated-confinement} in Appendix~\ref{app:momentum}.

\begin{theorem}[Local density and pressure expansions]\label{prop:density}
Let $M>0$. There are $C,h_0>0$ such that for all
$u\in\cP^h(u_0,\theta,M)$, $x\in\TT^3$ and $0<h\le h_0$,
\begin{equation}\label{eq:density-C0}
 \begin{aligned}
 \big|\rho^h(x;u)-p'(u(x))-h^2D_2(x;u)-h^4D_4(x;u)\big| &\le Ch^6,\\
 \big|p^h(x;u)-p(u(x))-h^2\fp_2(x;u)-h^4\fp_4(x;u)\big| &\le Ch^6.
 \end{aligned}
\end{equation}
\end{theorem}

\begin{proof}
We first describe the plan. The functions
$\lambda\mapsto\1_{(-\infty,0)}(\lambda)$ and $\lambda\mapsto\lambda_-$
that define the local density and the local pressure are not smooth at
$\lambda=0$, so Theorem~\ref{thm:fc} does not apply to them.
We therefore regularize the step at $\lambda=0$ on a small energy scale
$\varepsilon$, expand the regularized quantities, and bound the error of
the regularization by $C\varepsilon$. For a remainder of order $h^6$ we
need
$\varepsilon\le Ch^6$. By the uncertainty principle, resolving energies
at the scale $\varepsilon$ requires the propagator up to times of order
$h/\varepsilon$, which is a negative power of $h$. Its diagonal can be
controlled for such long times because $u$ is close to a constant: a
particle on the energy shell keeps its momentum, moves away from its
starting point at a speed bounded below, and never returns.

The proof has five steps. Step~1 rescales the variable so that all
derivatives of the potential are uniformly bounded. Step~2 shows that
the diagonal of the propagator is negligible for all times between a
fixed small time and the long time $T$. Step~3 uses this to expand the
regularized density and pressure, with the coefficients of
Theorem~\ref{thm:fc}. Step~4 bounds the error of the regularization.
Step~5
chooses $\varepsilon$ and the order of the expansion.

\smallskip\noindent\textbf{Step 1. Rescaling.}
With $\delta$ as in~\eqref{eq:frequency-scales} put
\[
 H=-h^{2(1-\delta)}\Delta-u(h^\delta\,\cdot) .
\]
This is a Schr\"odinger operator on $L^2(\RR^3)$ with the semiclassical
parameter $h^{1-\delta}$ in place of $h$ and with the potential
$x\mapsto u(h^\delta x)$. Recall that $u=u_0+h^\theta w^h$, where
$w^h$ is the Fourier polynomial of~\eqref{eq:cutoff-hyp}. All
derivatives of $x\mapsto w^h(h^\delta x)$, and hence of the potential
of $H$, are uniformly bounded. Indeed,
\[
 w^h(h^\delta x)=\sum_{\substack{k\in\ZZ^3\\|k|\le h^{-\delta}}}
 \widehat w^h(k)\,e^{2\pi ih^\delta k\cdot x},
\]
and the derivative $\partial_j$ multiplies the $k$th term by
$2\pi ih^\delta k_j$, a factor of modulus at most $2\pi$. Hence, for
every multi-index $\alpha$,
\[
 \big|\partial_x^\alpha\big[w^h(h^\delta x)\big]\big|
 \le(2\pi)^{|\alpha|}\sum_{k\in\ZZ^3}|\widehat w^h(k)|
 \le C\|w^h\|_{H^{12/\theta}}\le C .
\]
Since $12/\theta>3/2$, the second inequality follows from the
Cauchy--Schwarz inequality. The unitary dilation of $L^2(\RR^3)$,
\[
 (V\psi)(x)=h^{3\delta/2}\psi(h^\delta x),
\]
conjugates $-h^2\Delta-u$ to $H$, that is,
\[
 V(-h^2\Delta-u)V^*=H,
\]
and the semiclassical momentum $-ih\nabla$ to $-ih^{1-\delta}\nabla$. Write
\[
 U(\tau)=\exp\big(-i\tau H/h^{1-\delta}\big)
\]
for the propagator of $H$. The dilation conjugates the propagator of
$-h^2\Delta-u$ at time $t$ to that of $H$ at the rescaled time
$\tau=h^{-\delta}t$, that is,
\[
 V\exp\big(-it(-h^2\Delta-u)/h\big)V^*=\exp\big(-itH/h\big)
 =U(h^{-\delta}t),\qquad t\in\RR,
\]
since $t/h=h^{-\delta}t/h^{1-\delta}$. It also preserves the normalized
diagonal, that is,
\[
 h^3F(-h^2\Delta-u)(x,x)=h^{3(1-\delta)}F(H)(h^{-\delta}x,h^{-\delta}x)
\]
for every bounded Borel function $F$ that vanishes on a half-line
$[a,\infty)$. The condition on $F$ is needed only for the diagonals to
be defined: for such $F$ the operators $F(-h^2\Delta-u)$ and $F(H)$
have smooth kernels by Lemma~\ref{lem:kernels}, whereas for $F=1$ they
are the identity operator. To prove the displayed relation, note that
$F(-h^2\Delta-u)=V^*F(H)V$ by the functional calculus. Since
\[
 (V^*\psi)(x)=h^{-3\delta/2}\psi(h^{-\delta}x),
\]
the substitution $y=h^{-\delta}x'$ gives
\begin{align*}
 \big(V^*F(H)V\psi\big)(x)
 &=\int_{\RR^3}F(H)(h^{-\delta}x,y)\,\psi(h^\delta y)\,\dd y\\
 &=h^{-3\delta}\int_{\RR^3}F(H)(h^{-\delta}x,h^{-\delta}x')\,\psi(x')\,\dd x' .
\end{align*}
Hence the kernels are related by
\[
 F(-h^2\Delta-u)(x,x')=h^{-3\delta}F(H)(h^{-\delta}x,h^{-\delta}x') ,
\]
and the claim follows by putting $x'=x$ and multiplying by $h^3$.

\smallskip\noindent\textbf{Step 2. Propagation.}
Fix an open interval $I\Subset(-u_0/4,u_0/4)$ containing zero. This is
the window of energies about the Fermi level zero in which we work: the
energy cutoffs $\chi$ of this step and $\eta$ of Step~3 are supported
in $I$. Put $T=h^{-m}$ for the long time, with an exponent $m>0$ to be
chosen in Step~5.
Here and below, $O(h^\infty)$ denotes a quantity that is $O(h^N)$ for
every $N\in\NN$, with a constant depending on $N$.

Let $\chi\in C_c^\infty(I)$. The operator $\chi(H)$ is localized in
momentum to the annulus
\[
 \mathcal A=\big\{\xi\in\RR^3:\ u_0/4\le|\xi|^2\le2u_0\big\},
\]
which is separated from zero, in the following sense. If
$Q\in C^\infty(\RR^3)$ is bounded together with all its derivatives and
$Q=1$ in a neighborhood of $\mathcal A$, then
\[
 \big\|\big(\1-Q(-ih^{1-\delta}\nabla)\big)\chi(H)\big\|=O(h^\infty) .
\]
Indeed, by the expansion of $\varphi(-h^2\Delta-u)$ in
Appendix~\ref{app:fc}, applied to $H$ and $\varphi=\chi$, for every $K$
the operator $\chi(H)$ is the Weyl quantization of a symbol supported in
\[
 \big\{(x,\xi):\ |\xi|^2-u(h^\delta x)\in\supp\chi\big\},
\]
up to an error $O(h^{(K+1)(1-\delta)})$ in operator norm. By the
bound of Step~1 with $\alpha=0$, we have
$|u(x)-u_0|=h^\theta|w^h(x)|\le Ch^\theta$ for all $x$. Hence
$u_0/2\le u(x)\le3u_0/2$ for all $x$ and small $h$. Moreover
$\supp\chi\subset(-u_0/4,u_0/4)$. On this set we therefore have
\mbox{$u_0/4<|\xi|^2<7u_0/4$}, so it lies in $\RR^3\times\mathcal A$ at
a positive distance from the support of $1-Q(\xi)$. The product of two
semiclassical operators whose symbols have supports a positive distance
apart is $O(h^\infty)$ in operator norm, by the composition formula of
the Weyl calculus~\cite[Ch.~4]{zworski2012}. As $K$ is arbitrary, the
claim follows.

The classical Hamiltonian of $H$ is $|\xi|^2-u(h^\delta x)$, so by
Hamilton's equations a classical particle with momentum $\xi$ has the
velocity $\dot x=2\xi$. We split $\mathcal A$ into small pieces on each
of which all velocities point roughly in the same direction; see
Figure~\ref{fig:balls}. Cover
$\mathcal A$ by finitely many balls of radius $r=\sqrt{u_0}/8$ with
centers in $\mathcal A$. Fix one of them, with center $\xi_0$, and put
$e=\xi_0/|\xi_0|$. Since $|\xi_0|\ge\sqrt{u_0}/2$, on the concentric
ball of radius $2r$ we have
\[
 2\xi\cdot e\ge2\big(|\xi_0|-2r\big)\ge2c,\qquad c=\sqrt{u_0}/4 .
\]
Thus every particle with momentum in the larger ball moves in the
direction $e$ at a speed of at least $2c$. This is what carries the
evolution away from its starting point.

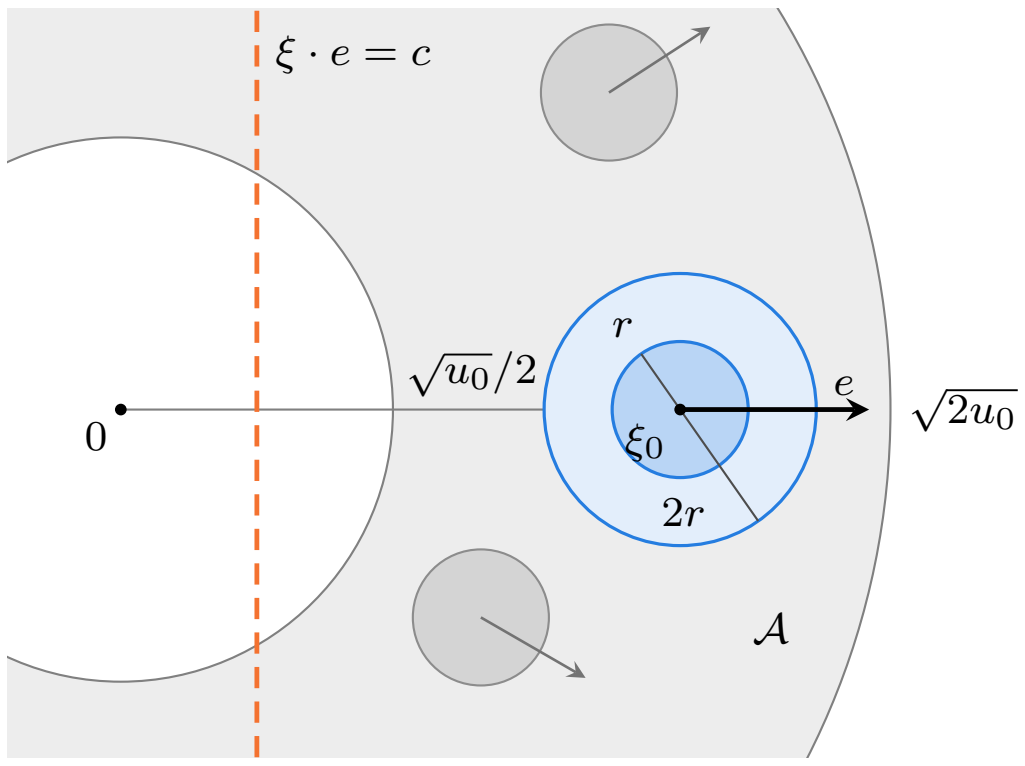
\begin{figure}[t]
\centering
\definecolor{lindblue}{HTML}{257DE0}
\definecolor{lindorange}{HTML}{F47230}
\begin{tikzpicture}[>=stealth,font=\footnotesize]
\clip (-0.75,-2.3) rectangle (6.15,2.65);
\fill[black!7,even odd rule] (0,0) circle (5.091) (0,0) circle (1.8);
\draw[black!50,line width=0.4pt] (0,0) circle (1.8) (0,0) circle (5.091);
\foreach \a/\d in {33/3.85,-30/2.75}{
  \fill[black!17] (\a:\d) circle (0.45);
  \draw[black!45,line width=0.4pt] (\a:\d) circle (0.45);
  \draw[black!55,->,line width=0.5pt] (\a:\d)--(\a:{\d+0.8});}
\draw[black!50,line width=0.4pt] (0,0)--(3.7,0);
\fill[lindblue!13] (3.7,0) circle (0.9);
\draw[lindblue,line width=0.6pt] (3.7,0) circle (0.9);
\fill[lindblue!32] (3.7,0) circle (0.45);
\draw[lindblue,line width=0.6pt] (3.7,0) circle (0.45);
\draw[black!70,line width=0.4pt] (3.7,0)--++(125:0.45);
\node at ([shift={(125:0.66)}]3.7,0) {$r$};
\draw[black!70,line width=0.4pt] (3.7,0)--++(-55:0.9);
\node at ([shift={(-88:0.68)}]3.7,0) {$2r$};
\draw[->,line width=0.9pt] (3.7,0)--(4.95,0) node[above left=-1pt] {$e$};
\fill (3.7,0) circle (1.1pt) node[below left=-1pt] {$\xi_0$};
\draw[lindorange,line width=0.9pt,dash pattern=on 4pt off 2.5pt] (0.9,-2.3)--(0.9,2.65);
\node[right] at (0.9,2.35) {$\xi\cdot e=c$};
\fill (0,0) circle (1.1pt) node[below left=-1pt] {$0$};
\node[above right=-1pt] at (1.8,0) {$\sqrt{u_0}/2$};
\node[right] at (5.091,0) {$\sqrt{2u_0}$};
\node at (4.3,-1.45) {$\mathcal A$};
\end{tikzpicture}
\caption{The construction in Step~2 of the proof of
Theorem~\ref{prop:density}, in a plane of momentum space through
the origin, drawn to scale. The annulus $\mathcal A$ (gray) is covered
by balls of radius $r=\sqrt{u_0}/8$ with centers in $\mathcal A$. For a
ball with center $\xi_0$ and $e=\xi_0/|\xi_0|$, the concentric ball
of radius $2r$ lies in the half-space $\xi\cdot e\ge c$ with
$c=\sqrt{u_0}/4$, so every velocity $2\xi$ in it has a component of at
least $2c$ along $e$. The cutoff $Q_1$ is supported in the smaller
ball and $B$ in the larger one. Each ball of the cover has its own
direction $e$.}
\label{fig:balls}
\end{figure}

The potential does change the momentum of the particle. By Hamilton's
equations,
\[
 \dot\xi=\nabla_x\big(u(h^\delta x)\big)
 =h^\theta\,\nabla_x\big(w^h(h^\delta x)\big),
\]
which is at most $Ch^\theta$ in absolute value by Step~1. This force is
small, but over the long times $|\tau|\le T$ its effect could add up
and turn the momentum out of the larger ball.
Theorem~\ref{lem:truncated-confinement} shows that this does not happen:
a momentum that starts in the smaller ball stays in the larger ball for
all these times, up to a negligible error. To state this, let $Q_1$ be a
smooth momentum cutoff supported in the smaller ball, and choose a
smooth momentum cutoff $0\le B\le1$ supported in the larger
ball and equal to one near $\supp Q_1$. Fix $L>0$. After conjugation
with the dilation, Theorem~\ref{lem:truncated-confinement} gives
\begin{equation}\label{eq:momentum-estimate}
 \big(\1-B(-ih^{1-\delta}\nabla)\big)U(\tau)\,
 Q_1(-ih^{1-\delta}\nabla)\chi(H)=O(h^L),\qquad|\tau|\le T .
\end{equation}

It remains to pass from~\eqref{eq:momentum-estimate} to the diagonal of
the kernel of $U(\tau)\chi(H)$. We follow the propagation argument
of~\cite[Proposition~2.14]{ivrii2018}. The idea is that a state with
momentum in the larger ball advances in the direction $e$ by at least
$cs/2$ during every short time $s$. After any number of such steps it
has therefore left a neighborhood of its starting point. The argument
has four parts, Steps~2(i)--2(iv). Below we write $B$ for the operator
$B(-ih^{1-\delta}\nabla)$.

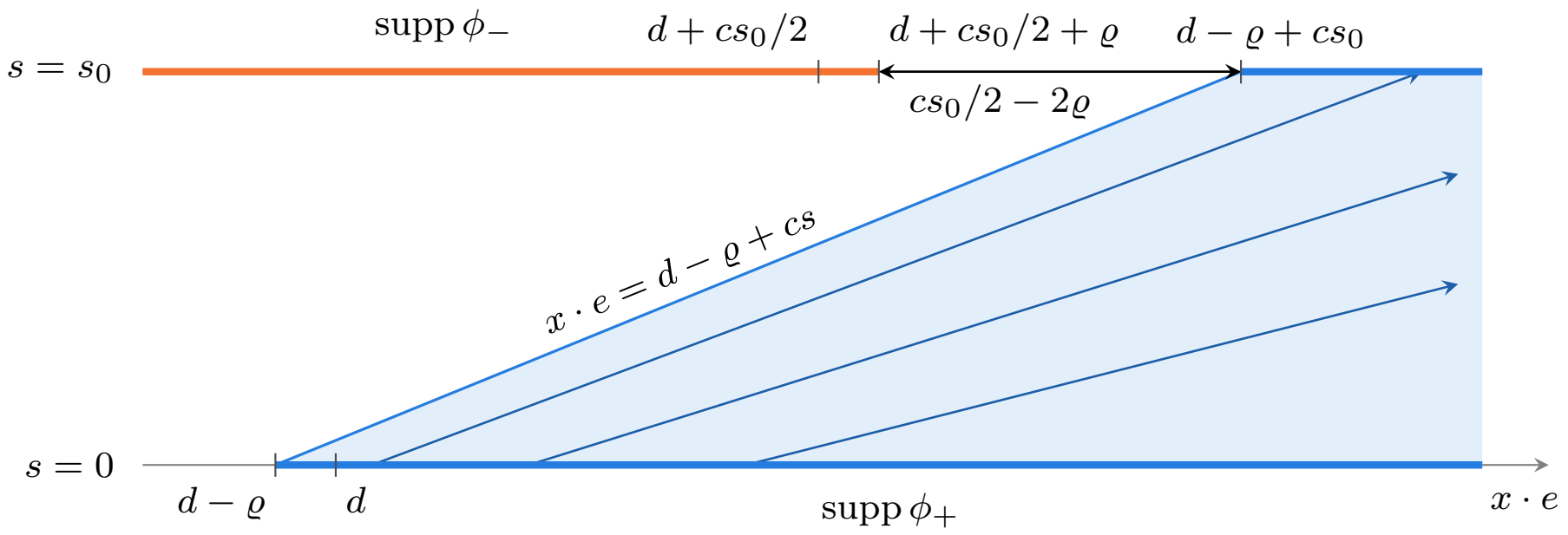
\begin{figure}[t]
\centering
\definecolor{lindblue}{HTML}{257DE0}
\definecolor{lindorange}{HTML}{F47230}
\begin{tikzpicture}[>=stealth,font=\footnotesize,x=0.92cm,y=1cm]
\fill[lindblue!13] (-0.5,0)--(7.5,3)--(9.5,3)--(9.5,0)--cycle;
\draw[black!50,line width=0.4pt] (-1.6,0)--(9.5,0);
\draw[black!50,line width=0.4pt] (-1.6,3)--(9.5,3);
\draw[black!50,->,line width=0.4pt] (9.5,0)--(10.05,0);
\node[anchor=north] at (9.85,-0.08) {$x\cdot e$};
\foreach \a/\b/\c in {0.3/9.0/3,1.6/9.3/2.22,3.4/9.3/1.38}
  \draw[lindblue!75!black,->,line width=0.5pt] (\a,0)--(\b,\c);
\draw[lindblue,line width=0.6pt] (-0.5,0)--(7.5,3)
  node[pos=0.43,sloped,above,inner sep=2pt,text=black]
  {$x\cdot e=d-\varrho+cs$};
\draw[lindblue,line width=1.6pt] (-0.5,0)--(9.5,0);
\draw[lindblue,line width=1.6pt] (7.5,3)--(9.5,3);
\draw[lindorange,line width=1.6pt] (-1.6,3)--(4.5,3);
\draw[<->,line width=0.5pt] (4.5,3)--(7.5,3);
\node[anchor=north,inner sep=2.5pt] at (5.5,3) {$cs_0/2-2\varrho$};
\foreach \x in {-0.5,0}
  \draw[black!70,line width=0.4pt] (\x,-0.09)--(\x,0.09);
\foreach \x in {4,4.5,7.5}
  \draw[black!70,line width=0.4pt] (\x,2.91)--(\x,3.09);
\node[anchor=north east,inner sep=2pt] at (-0.5,-0.09) {$d-\varrho$};
\node[anchor=north west,inner sep=2pt] at (0,-0.09) {$d$};
\node[anchor=north] at (4.6,-0.09) {$\supp\phi_+$};
\node[anchor=south] at (0.9,3.09) {$\supp\phi_-$};
\node[anchor=south east,inner sep=2pt] at (4,3.09) {$d+cs_0/2$};
\node[anchor=south west,inner sep=2pt] at (4.5,3.09) {$d+cs_0/2+\varrho$};
\node[anchor=south,inner sep=2pt] at (7.75,3.09) {$d-\varrho+cs_0$};
\node[anchor=east] at (-1.7,0) {$s=0$};
\node[anchor=east] at (-1.7,3) {$s=s_0$};
\end{tikzpicture}
\caption{The short step of Step~2(i), with the coordinate $x\cdot e$
horizontal and the time $s$ vertical, drawn to scale for the shortest
step $s_0=\tau_0/2$. At time zero the symbol $\phi_+(x)B(\xi)$ is
supported in $\{x\cdot e\ge d-\varrho\}$ (lower line). Every classical
trajectory that starts there (arrows) advances in the direction $e$ at a
speed of at least $c$, so it stays in the shaded region. At time $s_0$
it lies in $\{x\cdot e\ge d-\varrho+cs_0\}$, at the distance
$cs_0/2-2\varrho\ge3c\tau_0/16$ from the support
$\{x\cdot e\le d+cs_0/2+\varrho\}$ of $\phi_-$ (upper line, left).}
\label{fig:short-step}
\end{figure}

\smallskip\noindent\textbf{Step 2(i). One short step.}
Let $C_0$ be a bound for the gradient of the potential of $H$, which is
uniform by Step~1. Fix a sufficiently small $\tau_0$ with
$0<\tau_0\le c/(2C_0)$ and put $\varrho=c\tau_0/32$. We claim that,
uniformly for $s_0\in[\tau_0/2,\tau_0]$ and $d\in\RR$,
\begin{equation}\label{eq:half-space}
 \big\|\1_{\{x\cdot e<d+cs_0/2\}}\,U(s_0)\,B\,
 \1_{\{x\cdot e\ge d\}}\big\|=O(h^\infty).
\end{equation}
In words, a state in the half-space $\{x\cdot e\ge d\}$ with momentum
in the larger ball lies in the half-space $\{x\cdot e\ge d+cs_0/2\}$
after the time $s_0$; see Figure~\ref{fig:short-step}. To prove this, consider first a classical
trajectory $(x(s),\xi(s))$ of the Hamiltonian $|\xi|^2-u(h^\delta x)$
with $\xi(0)\in\supp B$. Then $2\xi(0)\cdot e\ge2c$ and
$|\dot\xi|\le C_0$, so
\[
 2\xi(s)\cdot e\ge2c-2C_0s\ge c,\qquad 0\le s\le\tau_0 .
\]
Since $\dot x=2\xi$, this gives $x(s_0)\cdot e\ge x(0)\cdot e+cs_0$.
Now fix $\phi\in C^\infty(\RR)$ with $\phi=1$ on $[0,\infty)$ and
$\phi=0$ on $(-\infty,-\varrho]$, and put
\[
 \phi_+(x)=\phi(x\cdot e-d),\qquad
 \phi_-(x)=\phi(d+cs_0/2-x\cdot e) .
\]
These functions are smooth, with derivatives bounded independently of
$d$ and $s_0$. Since $\phi_+=1$ on $\{x\cdot e\ge d\}$ and $\phi_-=1$
on $\{x\cdot e<d+cs_0/2\}$, the operator in~\eqref{eq:half-space} does
not change if we insert $\phi_-$ after the first indicator and $\phi_+$
before the second. It therefore suffices to show that
$\phi_-U(s_0)B\phi_+=O(h^\infty)$ in operator norm. The classical flow
at time $s_0$ maps the support of $\phi_+(x)B(\xi)$ into
$\{x\cdot e\ge d-\varrho+cs_0\}$, while $\phi_-$ is supported in
$\{x\cdot e\le d+cs_0/2+\varrho\}$. These two sets are at a distance of
at least $cs_0/2-2\varrho\ge3c\tau_0/16$ from each other. For a fixed
time the evolution transports the support of a symbol along the
classical flow, up to $O(h^\infty)$~\cite[Chs.~10 and~11]{zworski2012}.
Hence the product is $O(h^\infty)$. The bound depends on the potential
only through bounds on its derivatives, which do not change under
translations, so it is uniform in $d$.

\smallskip\noindent\textbf{Step 2(ii). Many steps.}
Let $f\in L^2(\RR^3)$ and put $g=Q_1(-ih^{1-\delta}\nabla)\chi(H)f$, so
that $\|g\|\le C\|f\|$. Fix $s_0\in[\tau_0/2,\tau_0]$ and $d_0\in\RR$.
For integers $i\ge0$ with $is_0\le T$ let
\[
 g_i=U(is_0)g,\qquad d_i=d_0+ics_0/2 .
\]
By~\eqref{eq:momentum-estimate} we have
$\|(\1-B)g_i\|\le Ch^L\|f\|$. We split
\[
 g_{i+1}=U(s_0)B\,\1_{\{x\cdot e\ge d_i\}}g_i
 +U(s_0)B\,\1_{\{x\cdot e<d_i\}}g_i+U(s_0)(\1-B)g_i
\]
and multiply by $\1_{\{x\cdot e<d_{i+1}\}}$. The first term becomes
$O(h^\infty)\|f\|$ by~\eqref{eq:half-space} with $d=d_i$. The second
has norm at most $\|\1_{\{x\cdot e<d_i\}}g_i\|$, since $U(s_0)$, $B$ and
the indicators are contractions. The third has norm at most
$Ch^L\|f\|$. Hence
\[
 \|\1_{\{x\cdot e<d_{i+1}\}}g_{i+1}\|
 \le\|\1_{\{x\cdot e<d_i\}}g_i\|+Ch^L\|f\| ,
\]
and by induction, for every $j\ge1$ with $js_0\le T$,
\begin{equation}\label{eq:many-steps}
 \|\1_{\{x\cdot e<d_j\}}U(js_0)g\|
 \le\|\1_{\{x\cdot e<d_0\}}g\|+Cjh^L\|f\| .
\end{equation}
Thus the part of the state behind the moving threshold $d_j$ does not
grow, up to the error of the momentum estimate.

\smallskip\noindent\textbf{Step 2(iii). Localization.}
Fix $x_0\in\RR^3$, let $\Omega=\{x\in\RR^3:|x-x_0|<\varrho\}$, and let
$f$ be supported in $\Omega$. The kernel of
$Q_1(-ih^{1-\delta}\nabla)\chi(H)$ is negligible away from the diagonal.
Indeed, by the expansion in Appendix~\ref{app:fc}, for every $K$ this
operator is the Weyl quantization of a symbol that is a Schwartz
function of $\xi$, uniformly in $x$, up to an error
$O(h^{(K+1)(1-\delta)})$ in operator norm. The kernel of such a
quantization at $(x,y)$ is bounded by
$C_Nh^{-3(1-\delta)}(h^{1-\delta}/|x-y|)^N$ for every $N$. Hence
\[
 \|\1_{\{|x-x_0|\ge2\varrho\}}\,g\|=O(h^\infty)\|f\| .
\]
Take $d_0=x_0\cdot e-2\varrho$. Then the half-space $\{x\cdot e<d_0\}$
does not meet the ball of radius $2\varrho$ about $x_0$, so the first
term on the right of~\eqref{eq:many-steps} is $O(h^\infty)\|f\|$. On
the other hand, for $j\ge1$ we have
$d_j\ge d_0+c\tau_0/4=x_0\cdot e+6\varrho$, so that
$\Omega\subset\{x\cdot e<d_j\}$. Since $j\le T/s_0\le2T/\tau_0$, we
obtain from~\eqref{eq:many-steps}
\[
 \big\|\1_\Omega\,U(js_0)\,Q_1(-ih^{1-\delta}\nabla)\chi(H)\,
 \1_\Omega\big\|\le CTh^L ,
\]
uniformly in $x_0$, $s_0$ and $j$. Every $\tau\in[\tau_0,T]$ is of the
form $js_0$ with an integer $j\ge1$ and $s_0\in[\tau_0/2,\tau_0]$: take
$j=\lceil\tau/\tau_0\rceil$ and $s_0=\tau/j$. For $-T\le\tau\le-\tau_0$
the same argument applies with the half-spaces reversed, since the
backward evolution moves the state in the direction $-e$. Finally, let
$Q_1$ run through a smooth partition of unity on a neighborhood of
$\mathcal A$ that is subordinate to the cover by the smaller balls. The
sum $Q$ of these cutoffs equals one near $\mathcal A$, so
$\big(\1-Q(-ih^{1-\delta}\nabla)\big)\chi(H)=O(h^\infty)$ by the momentum
localization of $\chi(H)$ shown at the beginning of this step. Summing
over the partition, we obtain
\begin{equation}\label{eq:local-norm}
 \big\|\1_\Omega\,U(\tau)\chi(H)\,\1_\Omega\big\|\le CTh^L,
 \qquad\tau_0\le|\tau|\le T ,
\end{equation}
uniformly in $x_0\in\RR^3$.

\smallskip\noindent\textbf{Step 2(iv). The diagonal.}
Fix a real $\tilde\chi\in C_c^\infty(\RR)$ equal to one on $\supp\chi$,
so that $U(\tau)\chi(H)=\tilde\chi(H)\,U(\tau)\chi(H)\,\tilde\chi(H)$.
As in Step~3 of the proof of Lemma~\ref{lem:kernels}, let
$\psi_{x_0}\in L^2(\RR^3)$ be the function with
$(\tilde\chi(H)f)(x_0)=\langle\psi_{x_0},f\rangle$ for all
$f\in L^2(\RR^3)$. Then
\[
 [U(\tau)\chi(H)](x_0,x_0)
 =\big\langle\psi_{x_0},U(\tau)\chi(H)\,\psi_{x_0}\big\rangle ,
\]
and $\|\psi_{x_0}\|\le Ch^{-3(1-\delta)/2}$ by Steps~1 and~2 of that
proof. Up to complex conjugation, $\psi_{x_0}(y)$ is the kernel of
$\tilde\chi(H)$ at $(x_0,y)$. The expansion in Appendix~\ref{app:fc},
together with the weighted bound on its remainder and Step~2 of the
proof of Lemma~\ref{lem:kernels}, shows that this kernel is negligible
away from the diagonal in the sense that
$\|\1_{\Omega^c}\psi_{x_0}\|=O(h^\infty)$. We split
$\psi_{x_0}=\1_\Omega\psi_{x_0}+\1_{\Omega^c}\psi_{x_0}$ on both sides
of the scalar product. The terms that contain $\1_{\Omega^c}\psi_{x_0}$
are $O(h^\infty)$, and by~\eqref{eq:local-norm} the remaining term is
at most $CTh^L\|\psi_{x_0}\|^2\le CTh^{L-3(1-\delta)}$ in absolute
value. Since $x_0$ was arbitrary, we obtain
\begin{equation}\label{eq:diagonal-estimate}
  h^{3(1-\delta)}[U(\tau)\chi(H)](x,x)=O(Th^L),
  \qquad \tau_0\le|\tau|\le T ,
\end{equation}
uniformly in $x\in\RR^3$.

\smallskip\noindent\textbf{Step 3. Expansion of the regularized quantities.}
This step has six parts, Steps~3(i)--3(vi).

\smallskip\noindent\textbf{Step 3(i). The local spectral measure.}
For $x\in\TT^3$ let $\mu_x$ be the local spectral measure of
$-h^2\Delta-u$ at $x$, normalized by $h^3$. This is the positive
measure on $\RR$ with
\begin{equation}\label{eq:mu-def}
 \int F\,\dd\mu_x=h^3F(-h^2\Delta-u)(x,x)
 =h^{3(1-\delta)}F(H)(h^{-\delta}x,h^{-\delta}x)
\end{equation}
for every bounded Borel function $F$ that vanishes on a half-line
$[a,\infty)$. The second equality is the identity of Step~1. Since
$u(x)\le3u_0/2$ for all $x$, we have
\[
 \big\langle\psi,(-h^2\Delta-u)\psi\big\rangle
 =h^2\|\nabla\psi\|^2-\int_{\RR^3}u\,|\psi|^2\,\dd x
 \ge-\frac{3u_0}2\,\|\psi\|^2
\]
for all $\psi\in H^1(\RR^3)$. Hence the spectrum of $-h^2\Delta-u$ lies
in $[-3u_0/2,\infty)\subset[-2u_0,\infty)$. If $F$ vanishes on the
spectrum, then $F(-h^2\Delta-u)=0$, so $\mu_x$ is supported in
$[-2u_0,\infty)$ as well. The function $\lambda_-$ is bounded there,
and by the definitions of the local density and the local pressure,
\begin{equation}\label{eq:spectral-measure}
 \rho^h(x;u)=\int\1_{(-\infty,0)}(\lambda)\,\dd\mu_x(\lambda),\qquad
 p^h(x;u)=\int\lambda_-\,\dd\mu_x(\lambda).
\end{equation}

\smallskip\noindent\textbf{Step 3(ii). Regularization in energy.}
Fix a cutoff $0\le\eta\in C_c^\infty(I)$ equal to one near zero. Let
$\kappa$ be an even nonnegative Schwartz function of integral one that
is positive near zero and satisfies
$\supp\widehat\kappa\subset[-1,1]$, where
$\widehat\kappa(t)=\int\kappa(z)e^{-itz}\,\dd z$. Such a function
exists. Indeed, take
a nonnegative even $\vartheta\in C_c^\infty(\RR)$ supported in
$[-1/2,1/2]$ and not identically zero, and let $\check\vartheta$ be its
inverse Fourier transform. This is a real even Schwartz function with
$\check\vartheta(0)\ne0$, and the Fourier transform of its square is a
constant multiple of the convolution $\vartheta*\vartheta$, which is
supported in $[-1,1]$. Hence
$\kappa=\check\vartheta^2/\int\check\vartheta^2$ has the required
properties. Put
\[
 \varepsilon=\frac{h^{1-\delta}}T=h^{m+1-\delta},\qquad
 \kappa_\varepsilon(z)=\varepsilon^{-1}\kappa(z/\varepsilon).
\]
Thus $\kappa_\varepsilon$ is an approximate identity on the energy scale
$\varepsilon$. Let $b\in C_c^\infty(I)$ be arbitrary. Below we need two
such functions, $b=\eta$ for the local density and
$b(\lambda)=\lambda\eta(\lambda)$ for the local pressure, and
Steps~3(ii)--3(iv) apply to both. We study the smooth function
\[
 \big(\kappa_\varepsilon*(b\mu_x)\big)(z)
 =\int\kappa_\varepsilon(z-\lambda)\,b(\lambda)\,\dd\mu_x(\lambda),
 \qquad z\in\RR .
\]
Fourier inversion and the substitution $t=\tau/h^{1-\delta}$ give
\[
 \kappa_\varepsilon(z-\lambda)=\frac1{2\pi h^{1-\delta}}\int_{-T}^T
 \widehat\kappa(\tau/T)\,
 \exp\big(i\tau(z-\lambda)/h^{1-\delta}\big)\,\dd\tau .
\]
Only the times $|\tau|\le T$ occur, because
$\supp\widehat\kappa\subset[-1,1]$ and $\varepsilon/h^{1-\delta}=1/T$.
We integrate against $b\,\dd\mu_x$ and use~\eqref{eq:mu-def} with
$F(\lambda)=\exp(-i\tau\lambda/h^{1-\delta})\,b(\lambda)$. This gives
\begin{equation}\label{eq:fourier-rep}
 \big(\kappa_\varepsilon*(b\mu_x)\big)(z)
 =\frac1{2\pi h^{1-\delta}}\int_{-T}^T\widehat\kappa(\tau/T)\,
 \exp\big(i\tau z/h^{1-\delta}\big)\,\Theta_b(\tau)\,\dd\tau ,
\end{equation}
where
\[
 \Theta_b(\tau)
 =\int\exp\big(-i\tau\lambda/h^{1-\delta}\big)\,b(\lambda)\,\dd\mu_x(\lambda)
 =h^{3(1-\delta)}[U(\tau)b(H)](h^{-\delta}x,h^{-\delta}x) .
\]
Thus~\eqref{eq:fourier-rep} expresses the regularized measure through
the diagonal of $U(\tau)b(H)$ at the times $|\tau|\le T$. The finer the
energy scale $\varepsilon$, the longer the time
$T=h^{1-\delta}/\varepsilon$ that is needed.

\smallskip\noindent\textbf{Step 3(iii). Long and short times.}
We use two bounds on $\Theta_b$. First, choose
$\bar b\in C_c^\infty(I)$ with $|b|\le\bar b$.
By~\eqref{eq:mu-def} and Theorem~\ref{thm:fc}(ii) with $K=0$, applied
to $H$,
\[
 |\Theta_b(\tau)|\le\int|b|\,\dd\mu_x\le\int\bar b\,\dd\mu_x\le C,
 \qquad\tau\in\RR .
\]
Second, by~\eqref{eq:diagonal-estimate} with $\chi=b$,
\[
 |\Theta_b(\tau)|\le CTh^L,\qquad\tau_0\le|\tau|\le T .
\]
Fix an even $\zeta\in C_c^\infty(\RR)$ with $\zeta=1$ on
$[-\tau_0,\tau_0]$ and $\supp\zeta\subset[-2\tau_0,2\tau_0]$, and insert
$1=\zeta(\tau)+(1-\zeta(\tau))$ into~\eqref{eq:fourier-rep}. In the part
with $1-\zeta$ we have $\tau_0\le|\tau|\le T$. Since
$|\widehat\kappa|\le1$, this part is at most
\[
 \frac1{2\pi h^{1-\delta}}\cdot2T\cdot CTh^L
 =\frac C\pi\,T^2h^{L-1+\delta}\le CT^2h^{L-1}
\]
in absolute value, where we dropped the factor $h^\delta\le1$. In the
part with $\zeta$ we replace
$\widehat\kappa(\tau/T)$ by one. Since $\kappa$ is even and has integral
one, we have $\widehat\kappa(0)=1$ and $\widehat\kappa'(0)=0$, so that
$|\widehat\kappa(\tau/T)-1|\le C\tau^2/T^2$. By the first bound on
$\Theta_b$, the replacement changes this part by at most
\[
 \frac1{2\pi h^{1-\delta}}\int_{-2\tau_0}^{2\tau_0}
 \frac{C\tau^2}{T^2}\,\dd\tau\le Ch^{\delta-1}T^{-2} .
\]
Altogether, uniformly in $z\in\RR$,
\begin{equation}\label{eq:short-long}
 \big(\kappa_\varepsilon*(b\mu_x)\big)(z)
 =S_b(z)+O\big(h^{\delta-1}T^{-2}+T^2h^{L-1}\big),
\end{equation}
with the short-time integral
\[
 S_b(z)=\frac1{2\pi h^{1-\delta}}\int\zeta(\tau)\,
 \exp\big(i\tau z/h^{1-\delta}\big)\,\Theta_b(\tau)\,\dd\tau .
\]
The second error in~\eqref{eq:short-long} is of arbitrary order in $h$,
since $L$ is chosen after $m$.

\smallskip\noindent\textbf{Step 3(iv). The short-time expansion.}
In this part and the next we write $\nu_j$ for the distribution
$\nu_j\big(h^{-\delta}x;u(h^\delta\,\cdot)\big)$ of
Theorem~\ref{thm:fc}, which belongs to the potential of $H$ at the
point $h^{-\delta}x$. By Theorem~\ref{thm:fc}(i) it is a smooth function
on $(-u(x),\infty)$. This interval contains the closure of $I$, since
$u(x)\ge u_0/2$ and $I\Subset(-u_0/4,u_0/4)$. We claim that for every
$J\in\NN_0$ and every compact interval $I'\subset I$,
\begin{equation}\label{eq:short-time-expansion}
 S_b(z)=\sum_{j=0}^Jh^{j(1-\delta)}\,b(z)\,\nu_j(z)
 +O\big(h^{(J+1)(1-\delta)}\big),\qquad z\in I' ,
\end{equation}
uniformly in $z$, $x$ and $u$. The expansion holds to every order, but
we will use it only for $J=7$, in Step~5.

That $S_b$ has an expansion of this form, with some coefficients
$s_j(z)$ in place of $b(z)\nu_j(z)$, is the standard short-time
expansion of the spectral function. For the short times
$|\tau|\le2\tau_0$ the propagator $U(\tau)$ is given by an oscillatory
integral, and the integral over $\tau$ is then evaluated by the method
of stationary phase. The method applies by microhyperbolicity: on the
energy shells $|\xi|^2-u(h^\delta x)=\lambda$ with $\lambda\in\supp b$
we have $|\xi|\ge c$, as shown in Step~2, so the gradient $2\xi$ of the
symbol with respect to $\xi$ does not vanish.
See~\cite[(1.4) and (1.8)]{ivrii2018}. Here $\tau_0$ is assumed to be
sufficiently small. The coefficients $s_j(z)$ are smooth in $z$ and
depend on the potential only through its derivatives at the point
$h^{-\delta}x$, and the remainder is bounded in terms of finitely many
of the derivative bounds of Step~1.

It remains to show that $s_j=b\,\nu_j$ on $I$. Let
$\varphi\in C_c^\infty(I)$. By the definition of $\Theta_b$,
\[
 \int S_b(z)\,\varphi(z)\,\dd z
 =\int\varphi_h(\lambda)\,b(\lambda)\,\dd\mu_x(\lambda),
\]
where $\varphi_h$ is the function whose Fourier transform is
$\zeta(h^{1-\delta}t)\,\widehat\varphi(t)$. Since $\zeta=1$ on
$[-\tau_0,\tau_0]$ and $\widehat\varphi$ is a Schwartz function,
\[
 \sup_\lambda|\varphi_h(\lambda)-\varphi(\lambda)|
 \le\frac1{2\pi}\int_{|t|\ge\tau_0/h^{1-\delta}}|\widehat\varphi(t)|\,\dd t
 =O(h^\infty) .
\]
Thus testing against $\varphi$ removes the time cutoff. As
$\int|b|\,\dd\mu_x\le C$, we obtain from~\eqref{eq:mu-def} and
Theorem~\ref{thm:fc}(ii), applied to $H$ and to the function
$\varphi b\in C_c^\infty(\RR)$,
\[
 \int S_b\,\varphi\,\dd z=\int\varphi\,b\,\dd\mu_x+O(h^\infty)
 =\sum_{j=0}^Jh^{j(1-\delta)}\int b\,\nu_j\,\varphi\,\dd z
 +O\big(h^{(J+1)(1-\delta)}\big) .
\]
On the other hand, integrating the expansion of $S_b$ against $\varphi$
gives the same formula with $\int s_j\varphi\,\dd z$ in place of
$\int b\,\nu_j\varphi\,\dd z$. Both expansions hold for every
Schr\"odinger operator with a potential from a family that is bounded
in every $C^m$, in powers of its semiclassical parameter. For a fixed
potential the coefficients do not depend on this parameter, and the
uniqueness of asymptotic expansions gives
$\int s_j\varphi\,\dd z=\int b\,\nu_j\varphi\,\dd z$ for all $\varphi$,
that is, $s_j=b\,\nu_j$ on $I$. Since both sides depend on the
potential only through its derivatives at the point, the identity holds
in general. This proves~\eqref{eq:short-time-expansion}.

\smallskip\noindent\textbf{Step 3(v). The regularized density and pressure.}
Since $\eta=1$ near zero, the functions
$(1-\eta(\lambda))\1_{(-\infty,0)}(\lambda)$ and
$(1-\eta(\lambda))\lambda_-$ are smooth, and they vanish for
$\lambda\ge0$. Hence there are
$\varphi_1,\varphi_2\in C_c^\infty(\RR)$ with
\[
 \varphi_1(\lambda)=(1-\eta(\lambda))\1_{(-\infty,0)}(\lambda),\qquad
 \varphi_2(\lambda)=(1-\eta(\lambda))\lambda_-
 \qquad\text{for }\lambda\ge-2u_0 .
\]
The measure $\mu_x$ is supported in $[-2u_0,\infty)$, and
$\lambda_-=-\lambda\1_{(-\infty,0)}(\lambda)$.
By~\eqref{eq:spectral-measure},
\begin{align*}
 \rho^h(x;u)&=\int\varphi_1\,\dd\mu_x
 +\int\eta(\lambda)\,\1_{(-\infty,0)}(\lambda)\,\dd\mu_x(\lambda),\\
 p^h(x;u)&=\int\varphi_2\,\dd\mu_x
 -\int\lambda\,\eta(\lambda)\,\1_{(-\infty,0)}(\lambda)\,\dd\mu_x(\lambda).
\end{align*}
The first terms are smooth functions of $H$. By~\eqref{eq:mu-def} and
Theorem~\ref{thm:fc}(ii), for $i=1,2$,
\[
 \int\varphi_i\,\dd\mu_x=\sum_{j=0}^Jh^{j(1-\delta)}
 \langle\nu_j,\varphi_i\rangle+O\big(h^{(J+1)(1-\delta)}\big) .
\]
In the second terms we replace the step $\1_{(-\infty,0)}(\lambda)$ by
the regularized step $F(-\lambda/\varepsilon)$, where
$F(t)=\int_{-\infty}^t\kappa(z)\,\dd z$. The error of this replacement
is bounded in Step~4. Since
\[
 F(-\lambda/\varepsilon)
 =\int_{-\infty}^0\kappa_\varepsilon(z-\lambda)\,\dd z ,
\]
the regularized second terms are
\[
 \rho_\varepsilon
 =\int_{-\infty}^0\big(\kappa_\varepsilon*(\eta\mu_x)\big)(z)\,\dd z,
 \qquad
 p_\varepsilon
 =-\int_{-\infty}^0\big(\kappa_\varepsilon*(b\mu_x)\big)(z)\,\dd z
 \quad\text{with }b(\lambda)=\lambda\eta(\lambda) .
\]
Fix a point $z_1\in I$ below the support of $\eta$. For
$\lambda\in\supp\eta$ we have
\[
 \int_{-\infty}^{z_1}\kappa_\varepsilon(z-\lambda)\,\dd z
 =F\big((z_1-\lambda)/\varepsilon\big),
\]
and $\lambda-z_1$ is bounded below by a positive constant. As $F(t)$
decays faster than any power of $|t|$ for
$t\to-\infty$, the parts of the two integrals over $z\le z_1$ are
$O(\varepsilon^N)$ for every $N$. On the compact interval
$[z_1,0]\subset I$ we use~\eqref{eq:short-long}
and~\eqref{eq:short-time-expansion}. This gives
\begin{align*}
 \rho_\varepsilon&=\sum_{j=0}^Jh^{j(1-\delta)}
 \int_{z_1}^0\eta(z)\,\nu_j(z)\,\dd z
 +O\big(h^{(J+1)(1-\delta)}+h^{\delta-1}T^{-2}+T^2h^{L-1}\big),\\
 p_\varepsilon&=-\sum_{j=0}^Jh^{j(1-\delta)}
 \int_{z_1}^0z\,\eta(z)\,\nu_j(z)\,\dd z
 +O\big(h^{(J+1)(1-\delta)}+h^{\delta-1}T^{-2}+T^2h^{L-1}\big).
\end{align*}
We now add the smooth parts. Recall that
$\langle\nu,\varphi\rangle=-\langle\pint\nu,\varphi'\rangle
=\langle\piint\nu,\varphi''\rangle$ for $\varphi\in C_c^\infty(\RR)$.
The primitives of $\nu_j$ vanish below $-2u_0$ and are smooth on $I$,
and $\varphi_1'=-\eta'\,\1_{(-\infty,0)}$ on $[-2u_0,\infty)$. An
integration by parts therefore gives
\[
 \langle\nu_j,\varphi_1\rangle
 =\int_{-\infty}^0\big(\pint\nu_j\big)(\lambda)\,\eta'(\lambda)\,\dd\lambda
 =\big(\pint\nu_j\big)(0)-\int_{z_1}^0\eta(z)\,\nu_j(z)\,\dd z .
\]
In the same way, $\langle\nu_j,\varphi_2\rangle
=\langle\piint\nu_j,\varphi_2''\rangle$ and two integrations by parts
give
\[
 \langle\nu_j,\varphi_2\rangle
 =\big(\piint\nu_j\big)(0)+\int_{z_1}^0z\,\eta(z)\,\nu_j(z)\,\dd z .
\]
Hence the integrals over $[z_1,0]$ cancel, and
\begin{equation}\label{eq:regularized-expansion}
 \begin{aligned}
 \int\varphi_1\,\dd\mu_x+\rho_\varepsilon
 &=\sum_{j=0}^Jh^{j(1-\delta)}\big(\pint\nu_j\big)(0),\\
 \int\varphi_2\,\dd\mu_x+p_\varepsilon
 &=\sum_{j=0}^Jh^{j(1-\delta)}\big(\piint\nu_j\big)(0),
 \end{aligned}
\end{equation}
up to errors of the size
$O\big(h^{(J+1)(1-\delta)}+h^{\delta-1}T^{-2}+T^2h^{L-1}\big)$. The left
sides are the local density and the local pressure with the step
replaced by the regularized step.

\smallskip\noindent\textbf{Step 3(vi). Rescaling the coefficients.}
We express the coefficients in~\eqref{eq:regularized-expansion} through
$u$. By Theorem~\ref{thm:fc}(iii), $\nu_j=0$ for odd $j$, and
\[
 \nu_{2k}(x;u)=\sum_ic_{2k,i}(x;u)\,\partial_\lambda^i\nu_0(x;u),
 \qquad k\ge1 .
\]
Here $\nu_0(x;u)$ depends on the potential only through its
value at the point, and every monomial of $c_{2k,i}(x;u)$ contains
exactly $2k$ derivatives in total, by Step~3 of the proof of
Proposition~\ref{prop:heat}. The potential $u(h^\delta\,\cdot)$ of $H$
takes the value $u(x)$ at the point $h^{-\delta}x$, and each of its
derivatives carries a factor $h^\delta$. Hence
\[
 h^{2k(1-\delta)}\,\nu_{2k}\big(h^{-\delta}x;u(h^\delta\,\cdot)\big)
 =h^{2k}\,\nu_{2k}(x;u) .
\]
By Theorem~\ref{thm:fc}(iv), the terms of order $2k$
in~\eqref{eq:regularized-expansion} are therefore
\[
 h^{2k}\big(\pint\nu_{2k}(x;u)\big)(0)=h^{2k}D_{2k}(x;u),\qquad
 h^{2k}\big(\piint\nu_{2k}(x;u)\big)(0)=h^{2k}\fp_{2k}(x;u) .
\]

\smallskip\noindent\textbf{Step 4. Comparison with the sharp projector.}
It remains to bound the error of the replacement. The convolution
$\kappa_\varepsilon*(\eta\mu_x)$ is uniformly bounded on a neighborhood
of $\supp\eta$, by its expansion. Since $\kappa$ is positive near zero,
$\eta\mu_x$ gives mass at most $C\varepsilon$ to every interval of
length $\varepsilon$. By the Schwartz decay of $\kappa$, for every $l$,
\[
 \big|\1_{(-\infty,0)}(\lambda)-F(-\lambda/\varepsilon)\big|
 \le C_l\big(1+|\lambda|/\varepsilon\big)^{-l}.
\]
Summing over the intervals
$j\varepsilon\le|\lambda|<(j+1)\varepsilon$ shows that the
replacement changes the local density by at most $C\varepsilon$. The
same holds for the local pressure, whose integrand carries the additional bounded
factor $|\lambda|$.

\smallskip\noindent\textbf{Step 5. Choice of the orders.}
Choose $m\ge2$ so large that $\varepsilon\le h^6$. Then the short-time
error is $O(h^{2m-1+\delta})=O(\varepsilon)$ as well. Expand through
degree seven in $h^{1-\delta}$, that is, take $J=7$ in Step~3. The
degree-six term is $O(h^6)$ by
$H^{12/\theta}\subset C^6$, and the remainder is
$O(h^{8(1-\delta)})=O(h^6)$ since $\delta<1/4$. This
proves~\eqref{eq:density-C0}.
\end{proof}

\subsection{Proof of \texorpdfstring{Theorem~\ref{thm:main}}{Theorem 1.1}}\label{sec:proof}

As explained at the beginning of Section~\ref{sec:local}, two tasks
remain. The first is to construct a potential $u^h$ and a state
$\gamma$ of normalized density $m$ with
\[
 \mathcal E_{u^h}(\gamma)=O(h^6),\qquad
 \|m-\rho\|_2+h\|\nabla(m-\rho)\|_2=O(h^3).
\]
Then $h^5T(h^{-3}\rho)=e^h(\rho,u^h)+O(h^6)$ by
Proposition~\ref{prop:lower} and Theorem~\ref{thm:trial}. The second is to
expand $e^h(\rho,u^h)$ up to $O(h^6)$.

Both conditions hold with $\gamma=\gamma^h_{u^h}$ if this Fermi sea has
density exactly $\rho$. We solve this equation only up to an error
$O(h^4)$. By Theorem~\ref{prop:density} the Fermi sea of a
potential $v$ in the polynomial class has density
$p'(v)+h^2D_2(\cdot;v)+O(h^4)$. Formally, for $v=u+h^2u_2$ this is
\[
 p'(u)+h^2\big(p''(u)u_2+D_2(\cdot;u)\big)+O(h^4),
\]
which agrees with $\rho$ to this order if $p'(u)=\rho$ and
$p''(u)u_2+D_2(\cdot;u)=0$. These two equations define $u$ and $u_2$
in Step~1. No further correction is needed, since the conditions above
tolerate an error of order $h^3$ in the density.

The function $u+h^2u_2$ is not a Fourier polynomial, so it does not
belong to the polynomial class. Step~1 therefore truncates its Fourier
series at $|k|\le h^{-\delta}$. The resulting potential
$u^h$ lies in the polynomial class, and the truncation error is
$O(h^3)$ in $L^2$. Theorem~\ref{thm:trial} requires that $m$ and
$\rho$ have the same integral, which may fail for the Fermi sea of
$u^h$. Step~2 therefore takes for $\gamma$ a mixture of two Fermi
projections at levels $\pm\Lambda h^3$ and verifies the two
conditions. Step~3 expands $e^h(\rho,u^h)$ about $u$ by
Theorem~\ref{prop:density} and Lemma~\ref{lem:integrated}. Step~4
expresses the coefficients in terms of $\rho$.

\smallskip\noindent\textbf{Step 1. Approximate potential.}
Let $\rho=\rho_0+h^\theta\sigma$ satisfy the assumptions of the theorem.
For small $h$, $\rho\ge\rho_0/2$ by Sobolev embedding. Put
\[
 \begin{aligned}
 u_0&=(6\pi^2\rho_0)^{2/3},\\
 u(x)&=(6\pi^2\rho(x))^{2/3},\\
 u_2(x)&=-D_2(x;u)/p''(u(x)),\\
 w(x)&=u(x)+h^2u_2(x) .
 \end{aligned}
\]
Thus $p'(u)=\rho$. Since $D_2$ involves derivatives of order at most
two and vanishes on constants, Sobolev multiplication and smooth
composition on a compact positive interval give
\[
 \|u-u_0\|_{H^s}+\|u_2\|_{H^{s-2}}\le Ch^\theta .
\]
With $\delta$ as in~\eqref{eq:frequency-scales}, let $S^h$ be the Fourier
projection onto the modes $|k|\le h^{-\delta}$,
\[
 S^hf(x)=\sum_{\substack{k\in\ZZ^3\\|k|\le h^{-\delta}}}\widehat f(k)e^{2\pi ik\cdot x},
\]
and put $u^h=S^hw$. Since $S^h$ retains only these modes,
\[
 \|S^hu_2\|_{H^s}\le Ch^{-2\delta}\|u_2\|_{H^{s-2}} .
\]
Moreover $S^h$ fixes constants, so the preceding bounds give
\[
 \|u^h-u_0\|_{H^s}\le\|u-u_0\|_{H^s}+h^2\|S^hu_2\|_{H^s}\le Ch^\theta .
\]
In particular $u^h\in\cP^h(u_0,\theta,M)$ for some $M$ independent
of $h$. Moreover $w$ and $u^h$ are uniformly
bounded in $C^8$ by Sobolev embedding, since $s-2>8+3/2$.
Put $g^h=u^h-w$. Then
\[
 g^h=-(\1-S^h)(u-u_0)-h^2(\1-S^h)u_2
\]
consists of the modes $|k|>h^{-\delta}$. By Parseval, for
$0\le j\le r$ and $f\in H^r(\TT^3)$,
\[
 \|(\1-S^h)f\|_{H^j}\le h^{\delta(r-j)}\|f\|_{H^r} .
\]
Applying this to $u-u_0$ with $r=s$ and to $u_2$ with $r=s-2$ gives,
for $0\le j\le3$,
\begin{equation}\label{eq:fourier-tail}
 \|g^h\|_{H^j}
 \le C h^{\theta+\delta(s-j)}(1+h^{2-2\delta})
 \le C h^{3-j\delta}.
\end{equation}
Here $\theta+\delta s\ge3$ by~\eqref{eq:frequency-scales} and $s\ge12/\theta$.

\smallskip\noindent\textbf{Step 2. The trial state.}
Let $D^h(x;v)$ be the expansion of the density in
Theorem~\ref{prop:density},
\[
 D^h(x;v)=p'(v(x))+h^2D_2(x;v)+h^4D_4(x;v).
\]
We expand $D^h(\cdot;w)$ at $u$, where $w=u+h^2u_2$. Put
$v_t=u+th^2u_2$ for $t\in[0,1]$. By Taylor's formula with integral
remainder,
\[
 p'(w)=p'(u)+h^2p''(u)u_2+h^4\mathcal R_0,\qquad
 D_2(\cdot;w)=D_2(\cdot;u)+h^2\mathcal R_2 ,
\]
where, by~\eqref{eq:D2},
\begin{align*}
 \mathcal R_0&=u_2^2\int_0^1(1-t)\,p'''(v_t)\,\dd t,\\
 \mathcal R_2&=\frac1{12}\int_0^1\Big(2p'''(v_t)\Delta u_2
 +2p^{(4)}(v_t)\big(u_2\Delta v_t+\nabla v_t\cdot\nabla u_2\big)
 +p^{(5)}(v_t)u_2|\nabla v_t|^2\Big)\dd t .
\end{align*}
By the bounds of Step~1 and Sobolev embedding, $u$ and $u_2$ are
bounded in $C^8$ uniformly in $h$, and $u\ge u_0/2$. Hence
$u_0/4\le v_t\le C$ and $\|v_t\|_{C^3}\le C$ for small $h$, and the
derivatives of $p$ are bounded on $[u_0/4,C]$. Differentiating under
the integrals gives
\[
 \|\mathcal R_0\|_{C^1}\le C\|u_2\|_{C^1}^2\le C,\qquad
 \|\mathcal R_2\|_{C^1}\le C\|u_2\|_{C^3}\le C .
\]
In the same way $\|D_4(\cdot;w)\|_{C^1}\le C$ by~\eqref{eq:D4}, since
$w$ is bounded in $C^5$. By the definitions of $u$ and $u_2$ we have
$p'(u)=\rho$ and $p''(u)u_2+D_2(\cdot;u)=0$. Hence
\[
 \|D^h(\cdot;w)-\rho\|_{C^1}=h^4\|\mathcal R_0+\mathcal R_2+D_4(\cdot;w)\|_{C^1}\le Ch^4 .
\]
We now pass from $w$ to $u^h=w+g^h$. Put $w_t=w+tg^h$ for
$t\in[0,1]$. In the same way as for $\mathcal R_0$ and $\mathcal R_2$,
\begin{align*}
 p'(u^h)-p'(w)&=g^h\int_0^1p''(w_t)\,\dd t,\\
 D_2(\cdot;u^h)-D_2(\cdot;w)&=\frac1{12}\int_0^1\Big(2p'''(w_t)\Delta g^h
 +p^{(5)}(w_t)g^h|\nabla w_t|^2\\
 &\qquad\qquad\quad
 +2p^{(4)}(w_t)\big(g^h\Delta w_t+\nabla w_t\cdot\nabla g^h\big)\Big)\dd t .
\end{align*}
For small $h$ the functions $w$ and $u^h$ are bounded in $C^8$ and
bounded below by $u_0/2$, hence so is $w_t$. The factors of $g^h$ and
of its derivatives in the two integrals are therefore bounded in $C^1$.
This gives the following bounds in $H^j(\TT^3)$, $j=0,1$,
\[
 \|p'(u^h)-p'(w)\|_{H^j}\le C\|g^h\|_{H^j},\qquad
 \|D_2(\cdot;u^h)-D_2(\cdot;w)\|_{H^j}\le C\|g^h\|_{H^{j+2}} .
\]
Moreover $\|D_4(\cdot;u^h)-D_4(\cdot;w)\|_{C^1}\le C$. Adding these
three differences with the weights $1$, $h^2$, $h^4$ and the bound on
$D^h(\cdot;w)-\rho$, we obtain from~\eqref{eq:fourier-tail}
\begin{equation}\label{eq:approximate-density}
 \begin{aligned}
 \|D^h(\cdot;u^h)-\rho\|_2
 &\le C\big(\|g^h\|_2+h^2\|g^h\|_{H^2}+h^4\big)\le Ch^3,\\
 \|\nabla(D^h(\cdot;u^h)-\rho)\|_2
 &\le C\big(\|g^h\|_{H^1}+h^2\|g^h\|_{H^3}+h^4\big)\le Ch^2 .
 \end{aligned}
\end{equation}

The Fermi sea of $u^h$ need not have the same mass as $\rho$. We
correct the mass by shifting the Fermi level by $\pm\Lambda h^3$ and
mixing the two resulting states.
Let $\Lambda>0$, to be fixed below, and let $|E|\le\Lambda h^3$.
Adding the constant $E$ changes only the zero Fourier mode of
$h^{-\theta}(u^h-u_0)$, by at most $\Lambda$. Hence
$u^h+E\in\cP^h(u_0,\theta,M+\Lambda)$ for all such $E$. Put
\[
 r_E(x)=\rho^h(x;u^h+E)-D^h(x;u^h+E).
\]
By Theorem~\ref{prop:density},
$\|r_E\|_\infty\le Ch^6$.
As in the proof of that theorem, all derivatives of
$x\mapsto u^h(h^\delta x)$ are uniformly bounded. Put
\[
 \tilde\rho(x)=h^{3(1-\delta)}\,
 \1_{(-\infty,E)}\big(-h^{2(1-\delta)}\Delta-u^h(h^\delta\,\cdot)\big)(x,x) .
\]
Then $\rho^h(x;u^h+E)=\tilde\rho(h^{-\delta}x)$, since the dilation
preserves the normalized diagonal. Lemma~\ref{lem:kernels}, applied
with $h^{1-\delta}$ in place of $h$, bounds the derivatives of order $j$
of $\tilde\rho$ by $Ch^{-j(1-\delta)}$, and each derivative in $x$
carries a factor $h^{-\delta}$. This gives the first of the bounds
\[
 \|\rho^h(\cdot;u^h+E)\|_{C^4}\le Ch^{-4},\qquad
 \|D^h(\cdot;u^h+E)\|_{C^4}\le C .
\]
The second holds because $u^h$ is
bounded in $C^8$. Hence $\|r_E\|_{C^4}\le Ch^{-4}$. We interpolate
between this bound and $\|r_E\|_\infty\le Ch^6$ by the
Landau--Kolmogorov inequality
\[
 \|f\|_{C^j}\le C\|f\|_\infty^{1-j/4}\,\|f\|_{C^4}^{j/4},\qquad
 f\in C^4(\TT^3),\quad j=1,2 .
\]
This gives
\[
 \|r_E\|_{C^1}\le C(h^6)^{3/4}(h^{-4})^{1/4}=Ch^{7/2},\qquad
 \|r_E\|_{C^2}\le C(h^6)^{1/2}(h^{-4})^{1/2}=Ch .
\]
These constants depend on $\Lambda$. Moreover
\[
 \|\partial_ED^h(\cdot;u^h+E)-p''(u^h+E)\|_{C^1}\le Ch^2 ,
\]
so $\partial_ED^h(\cdot;u^h+E)$ is bounded above and away from zero,
independently of $\Lambda$ for small $h$. Consider the Fermi
projections
\[
 \gamma^h_\pm=\1_{(-\infty,\pm\Lambda h^3)}(-h^2\Delta-u^h),
\]
whose normalized densities are $\rho^h(\cdot;u^h\pm\Lambda h^3)$. We
split
\[
 \rho^h(\cdot;u^h+E)-\rho=r_E
 +\big(D^h(\cdot;u^h+E)-D^h(\cdot;u^h)\big)
 +\big(D^h(\cdot;u^h)-\rho\big)
\]
at $E=\pm\Lambda h^3$ and integrate over $Q$. Let $c>0$ be a lower
bound for $\partial_ED^h$, let $C_1$ be the constant
in~\eqref{eq:approximate-density}, both independent of $\Lambda$, and
let $C_\Lambda$ be the constant in $\|r_E\|_\infty\le C_\Lambda h^6$.
Then
\[
 \pm\int_Q\big(\rho^h(x;u^h\pm\Lambda h^3)-\rho(x)\big)\,\dd x
 \ge c\Lambda h^3-C_1h^3-C_\Lambda h^6 .
\]
We fix $\Lambda=2C_1/c$. For small $h$ the right side is positive, so
the normalized masses of $\gamma^h_-$ and $\gamma^h_+$ lie below and
above $\int_Q\rho$. Hence there is $\alpha\in[0,1]$ such that the
convex combination
\[
 \boxed{\gamma=(1-\alpha)\,\gamma^h_-+\alpha\,\gamma^h_+}
\]
has exactly that mass. This is the trial state. Write
$m=h^3\rho_\gamma$.
Then $m-\rho$ is the same convex combination of the two functions
$\rho^h(\cdot;u^h\pm\Lambda h^3)-\rho$. We bound the three terms of the
splitting above for $|E|\le\Lambda h^3$. The first is $r_E$. The second
satisfies
\[
 \|D^h(\cdot;u^h+E)-D^h(\cdot;u^h)\|_{C^1}\le C|E|\le Ch^3 ,
\]
since $\partial_ED^h$ is bounded in $C^1$. The third is bounded
by~\eqref{eq:approximate-density}. In this order,
\begin{align*}
 \|\rho^h(\cdot;u^h+E)-\rho\|_2&\le C\big(h^6+h^3+h^3\big)\le Ch^3,\\
 \|\nabla(\rho^h(\cdot;u^h+E)-\rho)\|_2&\le C\big(h^{7/2}+h^3+h^2\big)\le Ch^2 .
\end{align*}
Hence
\[
 \|m-\rho\|_2+h\|\nabla(m-\rho)\|_2\le Ch^3 .
\]
Moreover $m$ is bounded below by a positive constant and bounded in
$C^2$, uniformly in $h$. Indeed
$\rho^h(\cdot;u^h+E)=D^h(\cdot;u^h+E)+r_E$, and for $|E|\le\Lambda h^3$
and small $h$,
\[
 D^h(x;u^h+E)\ge p'(u_0/4)-Ch^2,\qquad
 \|D^h(\cdot;u^h+E)\|_{C^2}+\|r_E\|_{C^2}\le C ,
\]
since $u^h+E\ge u_0/4$ and $u^h$ is bounded in $C^8$. As
$|r_E|\le Ch^6$, the two functions $\rho^h(\cdot;u^h\pm\Lambda h^3)$
are at least $\frac12p'(u_0/4)>0$ and bounded in $C^2$ for small $h$,
and so is their convex combination $m$.

We now check that $h^5\tau_\gamma$ is bounded. We have
$\gamma^h_\pm=F(-h^2\Delta-u^h)$ with $F=\1_{(-\infty,\pm\Lambda h^3)}$.
As in the proof of Theorem~\ref{prop:density}, all derivatives of
$x\mapsto u^h(h^\delta x)$ are uniformly bounded. Let
$\tilde\gamma_\pm=F\big(-h^{2(1-\delta)}\Delta-u^h(h^\delta\,\cdot)\big)$.
The dilation conjugates
$\gamma^h_\pm$ to $\tilde\gamma_\pm$, and the kernels are related by
\[
 \gamma^h_\pm(x,x')=h^{-3\delta}\,\tilde\gamma_\pm(h^{-\delta}x,h^{-\delta}x').
\]
Write $\nabla_1$ and $\nabla_2$ for the gradients in the first and the
second kernel variable. Lemma~\ref{lem:kernels}, applied to
$\tilde\gamma_\pm$ with $h^{1-\delta}$ in place of $h$, with its cutoff
parameter equal to one and with one derivative in each kernel variable,
gives
\[
 \big|\nabla_x\cdot\nabla_{x'}\gamma^h_\pm(x,x')\big|
 =h^{-5\delta}\big|(\nabla_1\cdot\nabla_2\tilde\gamma_\pm)(h^{-\delta}x,h^{-\delta}x')\big|
 \le Ch^{-5\delta}h^{-5(1-\delta)}=Ch^{-5} .
\]
At $x'=x$ this bounds $\tau_{\gamma^h_\pm}$, and hence
$h^5|\tau_\gamma|\le C$ for the convex combination $\gamma$.

It remains to bound the excess $\mathcal E_{u^h}$ of the trial state.
Write $H=-h^2\Delta-u^h$, so that
$P^h(u^h)=h^3\Tr_QH_-=-h^3\Tr_Q\big(H\1_{(-\infty,0)}(H)\big)$. By the
definition of the excess,
\[
 \mathcal E_{u^h}(\gamma^h_\pm)
 =h^3\Tr_Q\big(H\gamma^h_\pm\big)-h^3\Tr_Q\big(H\1_{(-\infty,0)}(H)\big)
 =\pm h^3\Tr_Q\big(H\1_{I_\pm}(H)\big),
\]
where $I_+=[0,\Lambda h^3)$ and $I_-=[-\Lambda h^3,0)$. Indeed
$\gamma^h_\pm$ differs from the Fermi sea $\1_{(-\infty,0)}(H)$ by
$\pm\1_{I_\pm}(H)$. Since $0\le\pm H\le\Lambda h^3$ on the range of
$\1_{I_\pm}(H)$,
\[
 0\le\mathcal E_{u^h}(\gamma^h_\pm)
 \le\Lambda h^3\cdot h^3\Tr_Q\1_{I_\pm}(H)
 =\pm\Lambda h^3\int_Q\big(\rho^h(x;u^h\pm\Lambda h^3)-\rho^h(x;u^h)\big)\,\dd x .
\]
The integral is the normalized number of states between the two
levels. By the splitting $\rho^h(\cdot;u^h+E)=D^h(\cdot;u^h+E)+r_E$ and
the bounds above,
\begin{align*}
 \big|\rho^h(x;u^h\pm\Lambda h^3)-\rho^h(x;u^h)\big|
 &\le\big|D^h(x;u^h\pm\Lambda h^3)-D^h(x;u^h)\big|\\
 &\quad+|r_{\pm\Lambda h^3}(x)|+|r_0(x)|
 \le C\Lambda h^3+Ch^6\le Ch^3 .
\end{align*}
Hence $\mathcal E_{u^h}(\gamma^h_\pm)\le Ch^6$. The excess is affine in
the state, by its definition, so $\mathcal E_{u^h}(\gamma)\le Ch^6$ for
the convex combination $\gamma$. By the bounds of this step, $\gamma$
and $m$ satisfy the assumptions of Theorem~\ref{thm:trial} with
$u=u^h$, with constants uniform in $h$. Together with
Proposition~\ref{prop:lower} we obtain
\begin{equation}\label{eq:T=J}
 \begin{aligned}
 0&\le h^5T(h^{-3}\rho)-e^h(\rho,u^h)\\
 &\le2\mathcal E_{u^h}(\gamma)
 +C\big(\|m-\rho\|_2^2+h^2\|\nabla(m-\rho)\|_2^2\big)\le Ch^6 .
 \end{aligned}
\end{equation}

\smallskip\noindent\textbf{Step 3. Expansion of the dual functional.}
Put $v=u^h-u=h^2u_2+g^h$. By~\eqref{eq:fourier-tail},
$\|v\|_{H^2}\le Ch^2$, $\|v\|_\infty\le Ch^2$ and
$\|g^h\|_2\le Ch^3$. By the definition~\eqref{eq:J} of the dual
functional, the local pressure expansion of
Theorem~\ref{prop:density} and~\eqref{eq:coeff},
\begin{align*}
 e^h(\rho,u^h)&=\int_Q\big(u^h(x)\rho(x)-p^h(x;u^h)\big)\,\dd x\\
 &=\int_Q\big(u^h(x)\rho(x)-p(u^h(x))\big)\,\dd x
 -h^2P_2(u^h)-h^4P_4(u^h)+O(h^6).
\end{align*}
Here $p(u^h(x))$ is the pressure function $p$ of
Section~\ref{sec:notation} at the value $u^h(x)$.

We now expand the three terms on the right at $u$, in powers of
$v=u^h-u$. Since $v$ is of order $h^2$, an error $O(h^6)$ allows us to
stop at second order in $v$ in the integral, at first order in $P_2$
and at zeroth order in $P_4$:
\begin{align*}
 \int_Q\big(u^h(x)\rho(x)-p(u^h(x))\big)\,\dd x
 &=T_\TF(\rho)-\frac12\int_Qp''(u)v^2\,\dd x+O(h^6),\\
 -h^2P_2(u^h)&=-h^2P_2(u)-h^2\int_QD_2(\cdot;u)v\,\dd x+O(h^6),\\
 -h^4P_4(u^h)&=-h^4P_4(u)+O(h^6).
\end{align*}
In the first line the value at $v=0$ is $T_\TF(\rho)$
by~\eqref{eq:legendre-TF}, the term linear in $v$ vanishes since
$p'(u)=\rho$, and the cubic remainder is bounded by
$C\|v\|_\infty\|v\|_2^2\le Ch^6$. The second line follows
from~\eqref{eq:P2} and~\eqref{eq:D2-variation}, with a remainder
$O(h^2\|v\|_{H^2}^2)$. The third follows
from~\eqref{eq:pressure-coeff}, with a remainder $O(h^4\|v\|_{H^2})$ on
this bounded $C^2$ set. Adding the three lines gives
\begin{align*}
 e^h(\rho,u^h)&=T_\TF(\rho)-h^2P_2(u)-h^4P_4(u)\\
 &\quad-\frac12\int_Qp''(u)v^2\,\dd x
 -h^2\int_QD_2(\cdot;u)v\,\dd x+O(h^6).
\end{align*}
Only the two integrals depend on $v$. We complete the square in $v$,
using $u_2=-D_2(\cdot;u)/p''(u)$ and $v-h^2u_2=g^h$,
\begin{align*}
 -\frac12\int_Q p''(u)v^2\,\dd x&-h^2\int_QD_2(\cdot;u)v\,\dd x\\
 &=\frac{h^4}{2}\int_Q\frac{D_2(\cdot;u)^2}{p''(u)}\,\dd x
 -\frac12\int_Qp''(u)(g^h)^2\,\dd x .
\end{align*}
The last integral is $O(h^6)$, since $\|g^h\|_2\le Ch^3$. Together
with~\eqref{eq:T=J} this gives
\begin{equation}\label{eq:legendre-expansion}
 h^5T(h^{-3}\rho)=T_\TF(\rho)-h^2P_2(u)
 +h^4\Big(\frac12\int_Q\frac{D_2(\cdot;u)^2}{p''(u)}\,\dd x-P_4(u)\Big)
 +O(h^6).
\end{equation}

\smallskip\noindent\textbf{Step 4. Eliminating the potential.} Put
\[
 X=\frac{\Delta\rho}{\rho},\qquad Y=\frac{|\nabla\rho|^2}{\rho^2} .
\]
From $u=(6\pi^2\rho)^{2/3}$,
\[
 \nabla u=\frac23u\frac{\nabla \rho}{\rho},\qquad
 |\nabla u|^2=\frac49u^2Y,\qquad
 \Delta u=u\Big(\frac23X-\frac29Y\Big).
\]
Since $p'(u)=\rho$ and $p'(z)$ is proportional to $z^{3/2}$, we have
\begin{gather*}
 p''(u)=\frac32\,\rho u^{-1},\qquad
 p'''(u)=\frac34\,\rho u^{-2},\qquad
 p^{(4)}(u)=-\frac38\,\rho u^{-3},\\
 p^{(5)}(u)=\frac9{16}\,\rho u^{-4},\qquad
 p^{(6)}(u)=-\frac{45}{32}\,\rho u^{-5}.
\end{gather*}
Moreover
$\rho/u=(6\pi^2)^{-2/3}\rho^{1/3}=\frac{3}{5c_\TF}\rho^{1/3}$.

\emph{Order $h^2$.} By~\eqref{eq:P2},
\[
 \begin{split}
 -P_2(u)&=\frac1{12}\int_Q\frac34\frac{\rho}{u^2}\cdot\frac49u^2Y
 =\frac1{36}\int_Q\rho\,Y\\
 &=\frac1{36}\int_Q\frac{|\nabla \rho|^2}{\rho}
 =\frac19\int_Q|\nabla\sqrt\rho|^2=\TW(\rho).
 \end{split}
\]

\emph{Order $h^4$.} By~\eqref{eq:D2},
$D_2(\cdot;u)=\frac{\rho}{8u^2}(\Delta u-\frac{|\nabla u|^2}{4u})
=\frac{\rho}{24u}(2X-Y)$. Hence
\[
 \frac12\int_Q\frac{D_2(\cdot;u)^2}{p''(u)}
 =\frac{1}{1728}\int_Q\frac{\rho}{u}\big(4X^2-4XY+Y^2\big).
\]
By~\eqref{eq:pressure-coeff},
\[
 P_4(u)=\int_Q\frac{\rho}{u}\Big(-\frac{X^2}{720}+\frac{XY}{540}
 -\frac{17\,Y^2}{25920}\Big).
\]
The $h^4$ coefficient in~\eqref{eq:legendre-expansion} is therefore
\[
 \begin{split}
 \int_Q\frac{\rho}{u}\Big(\frac{X^2}{270}-\frac{XY}{240}+\frac{Y^2}{810}\Big)
 &=\frac{1}{450\,c_\TF}\int_Q\rho^{1/3}
 \Big(X^2-\frac98XY+\frac13Y^2\Big)\\
 &=T_4(\rho).
 \end{split}
\]
Inserting the two coefficients
into~\eqref{eq:legendre-expansion} proves~\eqref{eq:rigorous-GE}.\qed

\subsection{Proof of \texorpdfstring{Proposition~\ref{prop:sobolev-lower}}{Proposition 1.2}}\label{sec:sobolev-lower}

It suffices to consider $s\ge0$, by inclusion of Sobolev balls. Let
$K=2\pi n$, $h=\lambda/K$ and $a=h^\theta K^{-s}$, where $\lambda>0$
will be fixed and $n\to\infty$. Define
\[
 F_j(x)=x_j+\frac{a}{K}\sin(Kx_j),\qquad f_j=1+a\cos(Kx_j),\qquad
 J=\det\D F=\prod_{j=1}^3 f_j .
\]
Set $\rho=\rho_0J$. For $a\le1/2$, $F$ is a diffeomorphism of $\RR^3$ commuting with lattice
translations. The mean of $J$ is one. Its nonconstant modes have
frequencies between $K$ and $\sqrt3K$, and their finitely many
coefficients are $O(a)$ uniformly in $n$. Thus
$h^{-\theta}(\rho-\rho_0)$ is bounded in $H^s$.

Let $u_0=(6\pi^2\rho_0)^{2/3}$. Conjugating $\gamma^h_{u_0}$ by the
periodic unitary $U\psi=\sqrt J\,\psi\circ F$ gives an admissible state
of normalized density $\rho$. Differentiating the occupied plane waves
$\sqrt J\, e^{ip\cdot F/h}$ and averaging $p_i p_j$ over the Fermi ball
gives
\[
 h^5T(h^{-3}\rho)\le t(\rho_0)\int_Q\frac{J}{3}\sum_{j=1}^3 f_j^2\,\dd x
       +\frac{h^2\rho_0}{4}\int_Q\frac{|\nabla J|^2}{J}\,\dd x .
\]
Each integral $\int_Q J f_j^2\,\dd x$ equals $1+3a^2/2$. Since
$|\nabla J|\le CaK$ and $T_\TF(\rho)\ge t(\rho_0)$ by convexity,
we obtain $h^5T(h^{-3}\rho)-T_\TF(\rho)\le Ca^2(1+\lambda^2)$.
Recall from~\eqref{eq:functionals} that the integrand of $T_4(\rho)$
is a constant times $\rho^{1/3}\big(X^2-\tfrac98XY+\tfrac13Y^2\big)$,
where, as in Step~4 of Section~\ref{sec:proof},
\[
 X=\frac{\Delta\rho}{\rho},\qquad Y=\frac{|\nabla\rho|^2}{\rho^2} .
\]
This quadratic form in $X$ and $Y$ is positive definite, since
$(9/8)^2<4/3$. For $\rho=\rho_0J$ we have $X=\Delta J/J$. Since $J$ is
bounded above and away from zero, we obtain
$T_4(\rho)\ge c\|\Delta J\|_2^2$. The modes
$\pm Ke_j$, where $e_j$ are the coordinate vectors, alone contribute
$3a^2K^4/2$ to this squared norm. Consequently
\[
 T_\TF(\rho)+h^2\TW(\rho)+h^4T_4(\rho)
 -h^5T(h^{-3}\rho)\ge a^2\big(c\lambda^4-C(1+\lambda^2)\big).
\]
The constants are independent of $\lambda$ and $n$. Fixing $\lambda$
large makes the right side at least $a^2=\lambda^{-2s}h^{2s+2\theta}$.
This proves both assertions.\qed

\appendix

\section{Kernels of spectral multipliers}

\begin{lemma}[Kernels of spectral multipliers]\label{lem:kernels}
Let $u\in C^\infty(\RR^3)$ be real, let $\|u\|_{C^m}\le M_m$ for all $m$,
and let $\Lambda\in\RR$. Let $F$ be a Borel function on $\RR$ that is
bounded on $[-M_0,\infty)$ and vanishes on $(\Lambda,\infty)$. Then the
operator $F(-h^2\Delta-u)$ has a kernel in $C^\infty(\RR^3\times\RR^3)$, and for all
multi-indices $\alpha,\alpha'$ and $h\in(0,1]$,
\begin{equation}\label{eq:kernel-bounds}
 \big|\partial_x^\alpha\partial_y^{\alpha'}F(-h^2\Delta-u)(x,y)\big|
 \le C\,h^{-3-|\alpha|-|\alpha'|}\sup_{[-M_0,\infty)}|F| ,
\end{equation}
where $C$ depends only on $\alpha$, $\alpha'$, $\Lambda$ and $(M_m)$. In
particular, for $E\le\Lambda$ the functions $\rho^h(\cdot;u+E)$ and $p^h(\cdot;u+E)$ are
smooth, periodic if $u$ is, and $|\partial^\alpha \rho^h(\cdot;u+E)|\le C_\alpha
h^{-|\alpha|}$.
\end{lemma}

\begin{proof}
Since $\spec(-h^2\Delta-u)\subset[-M_0,\infty)$, we may fix $\chi\in C_c^\infty(\RR)$
with $\chi=1$ on $[-M_0,\Lambda]$ and write
\[
 F(-h^2\Delta-u)=\chi(-h^2\Delta-u)\,F(-h^2\Delta-u)\,\chi(-h^2\Delta-u) .
\]

\smallskip\noindent\textbf{Step 1. Elliptic regularity.} We claim that
\[
 \big\|(\1-h^2\Delta)^s\chi(-h^2\Delta-u)\big\|\le C_s
\]
for every $s\in\NN$. Let $C_0=M_0+1$.
Then $\1-h^2\Delta=(-h^2\Delta-u+C_0)+g$ with $g=1+u-C_0\in C_b^\infty$. We show by
induction on $s$ that the operator
\[
 (\1-h^2\Delta)^s(-h^2\Delta-u+C_0)^{-s}
\]
is bounded uniformly in $h\in(0,1]$. For $s=1$ it equals
$\1+g(-h^2\Delta-u+C_0)^{-1}$. For the induction step write
\begin{multline*}
 (\1-h^2\Delta)^s(-h^2\Delta-u+C_0)^{-s}
 =(\1-h^2\Delta)^{s-1}(-h^2\Delta-u+C_0)^{-(s-1)}\\
 +(\1-h^2\Delta)^{s-1}g\,(-h^2\Delta-u+C_0)^{-s}.
\end{multline*}
By Leibniz' rule, $(\1-h^2\Delta)^{s-1}g$ is a sum of terms
$h^{|\gamma|}(\partial^\gamma g)(h\partial)^{\gamma'}$ with
$|\gamma|+|\gamma'|\le2s-2$. Each $(h\partial)^{\gamma'}(-h^2\Delta-u+C_0)^{-s}$ is
bounded by the induction hypothesis, since
$\|(h\partial)^{\gamma'}(\1-h^2\Delta)^{-(s-1)}\|\le1$. Finally,
\[
 \big\|(\1-h^2\Delta)^s\chi(-h^2\Delta-u)\big\|
 \le\big\|(\1-h^2\Delta)^s(-h^2\Delta-u+C_0)^{-s}\big\|\,
 \sup_\lambda\big|(\lambda+C_0)^s\chi(\lambda)\big| .
\]

\smallskip\noindent\textbf{Step 2. Scaled Sobolev embedding.} If $2s>|\alpha|+\frac32$, then
\[
 \|\partial^\alpha\psi\|_\infty\le Ch^{-|\alpha|-3/2}\|(\1-h^2\Delta)^s\psi\|_2 .
\]
Indeed, by the Fourier inversion formula and the Cauchy--Schwarz inequality,
\[
 |\partial^\alpha\psi(x)|\le(2\pi)^{-3}\Big(\int|\xi|^{2|\alpha|}
 (1+h^2|\xi|^2)^{-2s}\dd\xi\Big)^{1/2}\big\|(1+h^2|\xi|^2)^s\hat\psi\big\|_2 ,
\]
and the substitution $\xi=\eta/h$ shows that the integral is
$Ch^{-2|\alpha|-3}$.

\smallskip\noindent\textbf{Step 3. Kernels.} By Steps~1 and~2, the map
\[
 \psi\longmapsto\big(\partial^\alpha\chi(-h^2\Delta-u)\psi\big)(x)
\]
is a bounded linear functional on $L^2$ of norm at most
$Ch^{-|\alpha|-3/2}$, uniformly in $x$. Let $e_{\alpha,x}\in L^2$ be its
Riesz representative. The kernel of
$\chi(-h^2\Delta-u)F(-h^2\Delta-u)\chi(-h^2\Delta-u)$ is
\[
 K(x,y)=\big\langle e_{0,x},F(-h^2\Delta-u)\,e_{0,y}\big\rangle ,
\]
and its derivatives are
obtained by replacing $e_{0,x},e_{0,y}$ with $e_{\alpha,x},e_{\alpha',y}$.
This gives smoothness and~\eqref{eq:kernel-bounds}. The bound on
$\partial^\alpha \rho^h(\cdot;u+E)$ follows from Leibniz' rule for $K(x,x)$ with
$F=\1_{(-\infty,E)}$, together with the prefactor $h^3$.
Periodicity of $u$ implies that $F(-h^2\Delta-u)$ commutes with lattice translations.
\end{proof}

\section{Proof of \texorpdfstring{Theorem~\ref{thm:trial}}{Theorem 2.2}}\label{app:transport}

We use the notation of Section~\ref{sec:potential}.
The transport changes the kinetic energy density of the state. To define
it, let $\psi_{q,j}$, $j=1,\dots,N_q$, be orthonormal periodic
eigenfunctions spanning the occupied subspace of $\gamma_q$, with
occupations $\mu_{q,j}>0$, chosen measurably in $q$. Here $N_q\le\infty$
is the rank of $\gamma_q$. Finiteness of the kinetic energy gives
$\psi_{q,j}\in H^1(\TT^3)$ for almost every $q$. Write
$\varphi_{q,j}(x)=e^{iq\cdot x}\psi_{q,j}(x)$ for the corresponding
quasiperiodic orbitals. The particle density and the kinetic
energy density are given almost everywhere by
\[
 \begin{aligned}
 \rho_\gamma(x)&=\frac1{(2\pi)^3}\int_{Q^*}\sum_{j=1}^{N_q}\mu_{q,j}|\varphi_{q,j}(x)|^2\,\dd q,\\
 \tau_\gamma(x)&=\frac1{(2\pi)^3}\int_{Q^*}\sum_{j=1}^{N_q}\mu_{q,j}|\nabla\varphi_{q,j}(x)|^2\,\dd q .
 \end{aligned}
\]
By~\eqref{eq:bloch-trace}, $\tau_\gamma$ is a nonnegative $L^1(Q)$
function with $\int_Q\tau_\gamma\,\dd x=\Tr_Q(-\Delta\gamma)$.
For a smooth kernel this gives
$\tau_\gamma(x)=\nabla_x\cdot\nabla_y\gamma(x,y)|_{y=x}$.

\begin{proof}[Proof of Theorem~\ref{thm:trial}]
Set $\eta=m-\rho$ and $m_t=(1-t)m+t\rho$ for $t\in[0,1]$. Since $m$ and
$\rho$ have equal integrals, $\eta$ has mean zero, and we let $\Delta^{-1}\eta$ be
the unique mean-zero solution of $\Delta f=\eta$ on $\TT^3$, that is,
\[
 \widehat{\Delta^{-1}\eta}(k)=-\frac{\widehat\eta(k)}{4\pi^2|k|^2}\quad(k\ne0),
 \qquad \widehat{\Delta^{-1}\eta}(0)=0 .
\]
For $t\in[0,1]$ define the $C^2$ vector field $X_t:\TT^3\to\RR^3$ by
$X_t=m_t^{-1}\nabla\Delta^{-1}\eta$. Then
\[
 \partial_t m_t+\operatorname{div}(m_tX_t)=0 .
\]
Let $\Phi_t:\RR^3\to\RR^3$, $t\in[0,1]$, be the flow of $X_t$,
\[
 \partial_t\Phi_t=X_t\circ\Phi_t,\qquad \Phi_0=\mathrm{id}.
\]
The flow exists for all $t\in[0,1]$. Indeed, $m_t$ is affine in $t$ and
$m_t\ge c$, so the field $X_t(x)$, extended periodically to $\RR^3$, is
continuous in $(t,x)$ together with its first two derivatives in $x$, and
these are bounded. In particular $X_t$ is Lipschitz in $x$ uniformly in
$t$. By the Picard--Lindel\"of theorem, the equation has a unique solution
on $[0,1]$ for every initial point $x\in\RR^3$, and the solution is $C^2$
in $x$. The inverse of $\Phi_t$ is obtained by solving the equation
backwards from time $t$ to time $0$, so each $\Phi_t$ is a $C^2$
diffeomorphism of $\RR^3$. For $n\in\ZZ^3$ both $\Phi_t(x+n)$ and
$\Phi_t(x)+n$ solve the equation with initial point $x+n$, since $X_t$ is
periodic. By uniqueness they coincide. Thus $\Phi_t$ commutes with lattice
translations, and $\Phi_t-\mathrm{id}$ is periodic.
By the continuity equation, $\Phi_t$ pushes $m$ forward to $m_t$
as in~\cite{moser1965}, that is,
\[
 m_t\big(\Phi_t(x)\big)\det\D\Phi_t(x)=m(x),\qquad x\in\RR^3,\ t\in[0,1].
\]
Indeed, differentiating the flow equation gives
$\partial_t\D\Phi_t=\big((\D X_t)\circ\Phi_t\big)\,\D\Phi_t$, so by Jacobi's formula
$\partial_t\det\D\Phi_t=\big((\operatorname{div}X_t)\circ\Phi_t\big)\det\D\Phi_t$. Hence
\[
 \partial_t\big((m_t\circ\Phi_t)\det\D\Phi_t\big)
 =\Big(\big(\partial_tm_t+\operatorname{div}(m_tX_t)\big)\circ\Phi_t\Big)\det\D\Phi_t=0,
\]
and the identity holds at $t=0$.

Since $|\widehat{\nabla\Delta^{-1}\eta}(k)|=|\widehat\eta(k)|/(2\pi|k|)$ for $k\ne0$,
Parseval gives $\|\nabla\Delta^{-1}\eta\|_{H^{j+1}}\le C\|\eta\|_{H^j}$ for $j=0,1$. With the
product rule and the $C^2$ bound on $m_t^{-1}$ this gives
\[
 \|X_t\|_{H^1}\le C\|\eta\|_2,\qquad \|X_t\|_{H^2}\le C\|\eta\|_{H^1}.
\]
The fields $X_t$ are bounded in $C^2(\TT^3)$ uniformly in $t\in[0,1]$.
Indeed, $\eta=m-\rho$ is in $C^2(\TT^3)$, hence in the H\"older space
$C^{1,1/2}(\TT^3)$, with
\[
 \|\eta\|_{C^{1,1/2}}\le C\|\eta\|_{C^2}\le C\big(\|m\|_{C^2}+\|\rho\|_{C^2}\big).
\]
The H\"older exponent is needed, since $\Delta f\in C^1$ does not imply
$f\in C^3$. Each derivative $\partial_i\Delta^{-1}\eta$ solves the Poisson
equation $\Delta\big(\partial_i\Delta^{-1}\eta\big)=\partial_i\eta$ on
$\TT^3$, with right side in $C^{0,1/2}$. The interior Schauder estimate
for the Poisson equation~\cite[Theorem~4.6]{gilbarg2001} holds for $C^2$
solutions. We apply it on balls covering $Q$ to the difference quotients
of $\Delta^{-1}\eta\in H^4(\TT^3)\subset C^2(\TT^3)$ and let the step tend
to zero. This gives
\[
 \|\nabla\Delta^{-1}\eta\|_{C^{2,1/2}}
 \le C\big(\|\nabla\eta\|_{C^{0,1/2}}+\|\nabla\Delta^{-1}\eta\|_\infty\big)
 \le C\|\eta\|_{C^{1,1/2}} .
\]
In the last step we used the Sobolev embedding $H^2(\TT^3)\subset C(\TT^3)$
and the preceding bound with $j=1$, so that
$\|\nabla\Delta^{-1}\eta\|_\infty\le C\|\nabla\Delta^{-1}\eta\|_{H^2}
\le C\|\eta\|_{H^1}\le C\|\eta\|_{C^{1,1/2}}$. Finally, $m_t\ge c$ and
$\|m_t\|_{C^2}\le\|m\|_{C^2}+\|\rho\|_{C^2}$, so $m_t^{-1}$ is bounded in
$C^2$ uniformly in $t$, and the product rule gives
\[
 \|X_t\|_{C^2}\le C\|m_t^{-1}\|_{C^2}\,\|\nabla\Delta^{-1}\eta\|_{C^2}\le C,
 \qquad t\in[0,1].
\]
In particular $X_t$ is a $C^2$ vector field, as stated in its definition.
Interpolation between $L^2$ and $H^2$ makes $\|\eta\|_{H^{7/4}}$
small with $\|\eta\|_2$. Hence $\nabla\Delta^{-1}\eta$ is small in
$H^{11/4}\subset C^1$, and therefore $\|X_t\|_{C^1}$ is small.

Differentiating the flow gives uniform bounds on its first two
derivatives and on its inverse Jacobian. Let
\[
 \zeta(x)=\Phi_1(x)-x=\int_0^1X_t\big(\Phi_t(x)\big)\,\dd t ,
\]
a periodic $C^2$ vector field. By Gr\"onwall's inequality,
$\|\D\Phi_t\|_\infty\le e^{\varepsilon}$ with
$\varepsilon=\sup_t\|X_t\|_{C^1}$, so
$\D\zeta(x)=\int_0^1(\D X_t)\big(\Phi_t(x)\big)\,\D\Phi_t(x)\,\dd t$ satisfies
$\|\D\zeta\|_\infty\le\varepsilon e^{\varepsilon}$. Since $\Phi_t$ is a
bijection of $\RR^3$ commuting with lattice translations, the translates
of $\Phi_t(Q)$ by $\ZZ^3$ tile $\RR^3$, so $\Phi_t(Q)$ is a fundamental
domain. The inverse Jacobian of $\Phi_t$ is bounded, hence the
substitution $y=\Phi_t(x)$ gives $\|f\circ\Phi_t\|_2\le C\|f\|_2$ for
periodic $f$.
By the chain rule,
\begin{align*}
 \D(X_t\circ\Phi_t)&=\big((\D X_t)\circ\Phi_t\big)\,\D\Phi_t,\\
 \D^2(X_t\circ\Phi_t)&=\big((\D^2X_t)\circ\Phi_t\big)[\D\Phi_t,\D\Phi_t]
                       +\big((\D X_t)\circ\Phi_t\big)\,\D^2\Phi_t .
\end{align*}
We apply the preceding estimate to the periodic functions $f=X_t$,
$\D X_t$ and $\D^2X_t$, and use the uniform bounds on $\D\Phi_t$ and
$\D^2\Phi_t$. This gives $\|X_t\circ\Phi_t\|_2\le C\|X_t\|_2$ and
\[
 \|\D(X_t\circ\Phi_t)\|_2\le C\|\D X_t\|_2,\qquad
 \|\D^2(X_t\circ\Phi_t)\|_2\le C\big(\|\D^2X_t\|_2+\|\D X_t\|_2\big),
\]
hence $\|X_t\circ\Phi_t\|_{H^j}\le C\|X_t\|_{H^j}$ for $j=1,2$. By
Minkowski's inequality in $t$,
\[
 \|\D\zeta\|_\infty<1/2,\qquad
 \|\zeta\|_{H^1}\le C\|\eta\|_2,\qquad \|\zeta\|_{H^2}\le C\|\eta\|_{H^1}.
\]

Since $\|\D\zeta\|_\infty<1/2$ and $\zeta$ is periodic, both
$\Psi_\pm(x)=x\pm\zeta(x)$ are diffeomorphisms commuting with
lattice translations, with $|(\D\Psi_\pm(x))^{-1}|\le2$ and
$\det\D\Psi_\pm(x)\ge1/8$. Define the unitaries
$U_{\Psi_\pm}:L^2(\RR^3)\to L^2(\RR^3)$ by
\[
 (U_{\Psi_\pm}\varphi)(x)=\sqrt{\det\D(\Psi_\pm^{-1})(x)}\;
 \varphi\big(\Psi_\pm^{-1}(x)\big),
\]
and put $\gamma_\pm=U_{\Psi_\pm}\gamma U_{\Psi_\pm}^*$. By the pushforward identity
at $t=1$, $\gamma_+$ has normalized density $\rho$.

Each occupied orbital $\varphi_q$ in the fiber $q$ satisfies
$\varphi_q(x+n)=e^{iq\cdot n}\varphi_q(x)$ for $n\in\ZZ^3$.
The kinetic energy of an orbital
per unit cell is $h^2\int_Q|\nabla\varphi_q|^2$. Since $\Psi_\pm$ commute
with lattice translations, $U_{\Psi_\pm}\varphi_q$ is quasiperiodic with
the same $q$. After the substitution $y=\Psi_\pm(x)$, the kinetic energy
of the transformed orbital is
\begin{equation}\label{eq:orbital-kinetic}
 h^2\int_Q\Big|\big(\D\Psi_\pm(x)\big)^{-T}\Big(\nabla\varphi_q(x)
      -\tfrac12\varphi_q(x)\nabla\log\det\D\Psi_\pm(x)\Big)\Big|^2\,\dd x .
\end{equation}
The operators $\gamma_\pm$ are one-particle density matrices. They
satisfy $0\le\gamma_\pm\le\1$ because $U_{\Psi_\pm}$ are unitary, and
they are periodic because $U_{\Psi_\pm}$ commute with lattice
translations. Their orbitals are the transformed orbitals
$U_{\Psi_\pm}\varphi_q$ with the same occupations, so
$\Tr_Q\gamma_\pm=\Tr_Q\gamma$. Since $|(\D\Psi_\pm)^{-1}|\le2$ and
$\D^2\zeta$ is bounded, \eqref{eq:orbital-kinetic} bounds the kinetic
energy of
a transformed orbital by $Ch^2\int_Q(|\nabla\varphi_q|^2+|\varphi_q|^2)$.
Summing over the orbitals with their occupations and integrating over
the Bloch fibers gives
$\Tr_Q(-\Delta\gamma_\pm)\le C\big(\Tr_Q(-\Delta\gamma)+\Tr_Q\gamma\big)
<\infty$.

It remains to bound the excess of $\gamma_+$. Since $\gamma_+$ is a
one-particle density matrix with normalized density $\rho$, the
definition of $\mathcal E_u$ gives
\[
 h^5T(h^{-3}\rho)\le h^5\Tr_Q(-\Delta\gamma_+)
 =e^h(\rho,u)+\mathcal E_u(\gamma_+).
\]
We do not estimate $\mathcal E_u(\gamma_+)$ directly, because it contains
terms that are linear in $\zeta$. These cancel in the symmetric
combination with $\gamma_-$, and we claim that
\begin{equation}\label{eq:second-difference}
 \mathcal E_u(\gamma_+)+\mathcal E_u(\gamma_-)-2\mathcal E_u(\gamma)
     \le C\big(\|\zeta\|_{H^1}^2+h^2\|\D^2\zeta\|_2^2\big).
\end{equation}
The pressure $P^h(u)$ cancels on the left side, which leaves a kinetic
part and a potential part.

\emph{Kinetic part.}
Put $A_\pm=(\D\Psi_\pm)^{-1}(\D\Psi_\pm)^{-T}$ and
$b_\pm=\frac12\nabla\log\det \D\Psi_\pm$. By~\eqref{eq:orbital-kinetic}, the
kinetic energy of $U_{\Psi_\pm}\varphi_q$ is
\[
 h^2\int_Q\Big(\overline{\nabla\varphi_q}\cdot A_\pm\nabla\varphi_q
   -2\Re\big(\overline{\varphi_q}\,A_\pm b_\pm\cdot\nabla\varphi_q\big)
   +|\varphi_q|^2\,b_\pm\cdot A_\pm b_\pm\Big)\,\dd x .
\]
Since $\D\Psi_\pm=\1\pm\D\zeta$, Taylor's formula in $\D\zeta$ gives
\[
 A_\pm=\1\mp(\D\zeta+\D\zeta^T)+O(|\D\zeta|^2),\qquad
 b_\pm=\pm\tfrac12\nabla\operatorname{div}\zeta+O(|\D\zeta|\,|\D^2\zeta|).
\]
The first-order terms cancel between the two signs, so
\[
 |A_++A_--2\cdot\1|\le C|\D\zeta|^2,\qquad
 |A_+b_++A_-b_-|\le C|\D\zeta|\,|\D^2\zeta|,\qquad
 |b_\pm|\le C|\D^2\zeta|.
\]
Summing the orbital energies with occupations $\mu_{q,j}$ and averaging
over $q$, we find that the kinetic part of the left side
of~\eqref{eq:second-difference}, which is
$h^5\big(\Tr_Q(-\Delta\gamma_+)+\Tr_Q(-\Delta\gamma_-)
-2\Tr_Q(-\Delta\gamma)\big)$, equals
\begin{multline*}
 \frac{h^5}{(2\pi)^3}\int_{Q^*}\sum_{j=1}^{N_q}\mu_{q,j}\int_Q\Big(
   \overline{\nabla\varphi_{q,j}}\cdot(A_++A_--2\cdot\1)\nabla\varphi_{q,j}\\
   -2\Re\big(\overline{\varphi_{q,j}}\,(A_+b_++A_-b_-)\cdot\nabla\varphi_{q,j}\big)\\
   +|\varphi_{q,j}|^2\,(b_+\cdot A_+b_++b_-\cdot A_-b_-)\Big)\,\dd x\,\dd q .
\end{multline*}
We bound the three terms separately, with constants depending on
$\|m\|_\infty$ and $\|h^5\tau_\gamma\|_\infty$. The first term is at most
\[
 \int_Q|A_++A_--2\cdot\1|\,h^5\tau_\gamma\,\dd x
 \le C\int_Q|\D\zeta|^2\,\dd x .
\]
For the second term, the Cauchy--Schwarz inequality gives
\[
 \frac1{(2\pi)^3}\int_{Q^*}\sum_{j=1}^{N_q}\mu_{q,j}
 |\varphi_{q,j}|\,|\nabla\varphi_{q,j}|\,\dd q
 \le(\rho_\gamma\tau_\gamma)^{1/2} .
\]
Since $h^5\rho_\gamma=h^2m$, the second term is at most
\[
 2h\int_Q|A_+b_++A_-b_-|\,(m\,h^5\tau_\gamma)^{1/2}\,\dd x
 \le Ch\int_Q|\D\zeta|\,|\D^2\zeta|\,\dd x .
\]
For the third term, $|A_\pm|\le4$ gives the bound
\[
 h^2\int_Q\big(|A_+|\,|b_+|^2+|A_-|\,|b_-|^2\big)\,m\,\dd x
 \le Ch^2\int_Q|\D^2\zeta|^2\,\dd x .
\]
Since $2h|\D\zeta|\,|\D^2\zeta|\le|\D\zeta|^2+h^2|\D^2\zeta|^2$, the
kinetic part is at most
$C(\|\D\zeta\|_2^2+h^2\|\D^2\zeta\|_2^2)$.

\emph{Potential part.}
The density of $\gamma_\pm$ satisfies
$\rho_{\gamma_\pm}(\Psi_\pm(x))\det\D\Psi_\pm(x)=\rho_\gamma(x)$, so the
substitution $y=\Psi_\pm(x)$ gives
$\int_Qu\rho_{\gamma_\pm}\,\dd x=\int_Q(u\circ\Psi_\pm)\rho_\gamma\,\dd x$.
Hence the potential part is
\[
 -\int_Q\big(u\circ\Psi_++u\circ\Psi_--2u\big)\,m\,\dd x .
\]
Since $\Psi_\pm(x)=x\pm\zeta(x)$, Taylor's formula bounds it by
$C\|u\|_{C^2}\|m\|_\infty\|\zeta\|_2^2$ in absolute value. This
proves~\eqref{eq:second-difference}.

\emph{Conclusion.}
By Proposition~\ref{prop:lower}, $\mathcal E_u(\gamma_-)\ge0$.
Hence~\eqref{eq:second-difference} gives
\[
 \mathcal E_u(\gamma_+)\le2\mathcal E_u(\gamma)
   +C\big(\|\zeta\|_{H^1}^2+h^2\|\D^2\zeta\|_2^2\big),
\]
and~\eqref{eq:upper} follows from the bounds
$\|\zeta\|_{H^1}\le C\|\eta\|_2$ and $\|\zeta\|_{H^2}\le C\|\eta\|_{H^1}$,
where $\eta=m-\rho$ and $h\le1$.
\end{proof}

\section{Proof of \texorpdfstring{Theorem~\ref{thm:fc}}{Theorem 2.4}}\label{app:fc}

(i)--(ii). We have $-h^2\Delta-u=\Op_h^{\mathrm{W}}(|\xi|^2-u(x))$ in the Weyl
quantization, whose kernels are
\[
 \Op_h^{\mathrm{W}}(a)(x,y)=(2\pi h)^{-3}\int_{\RR^3}e^{i(x-y)\cdot\xi/h}\,
 a\big(\tfrac{x+y}2,\xi\big)\,\dd\xi .
\]
We expand $\varphi(-h^2\Delta-u)$ by the Helffer--Sj\"ostrand functional
calculus~\cite[Ch.~8]{dimassi1999spectral},~\cite[Ch.~14]{zworski2012}.
The argument has three steps. Write $H=-h^2\Delta-u$.

First, for any given $N$ and $L$ the function $\varphi$ has an almost
analytic extension $\tilde\varphi\in C^\infty(\mathbb C)$, that is,
$\tilde\varphi=\varphi$ on $\RR$ and
\[
 |\bar\partial\tilde\varphi(z)|\le C|\Im z|^N\langle z\rangle^{-L},
 \qquad\langle z\rangle=(1+|z|^2)^{1/2},
\]
see~\cite[Sec.~2.2]{davies1995spectral}. We fix $N$ and $L$ below,
depending on $K$. Since $\tilde\varphi$ is not
holomorphic, Cauchy's contour formula is replaced by the
Cauchy--Pompeiu formula
\[
 \varphi(\lambda)=-\frac1\pi\int_{\mathbb C}\bar\partial\tilde\varphi(z)\,
 (z-\lambda)^{-1}\,\dd^2z,\qquad\lambda\in\RR .
\]
This is an integral over the plane, and the factor
$\bar\partial\tilde\varphi$ measures the failure of $\tilde\varphi$ to
be holomorphic. By the spectral theorem it gives the
Helffer--Sj\"ostrand formula, which expresses $\varphi(H)$ through the
resolvent,
\[
 \varphi(H)=-\frac1\pi\int_{\mathbb C}\bar\partial\tilde\varphi(z)\,
 (z-H)^{-1}\,\dd^2z .
\]

Second, for $\Im z\ne0$ we construct a parametrix, that is, an
approximate inverse of $z-H$ with an explicit symbol and an error of
order $h^{K+1}$. There are symbols $q_k(x,\xi;z)$, $k\ge0$, with
$q_0=(z-|\xi|^2+u(x))^{-1}$, and a symbol $r_K(x,\xi;z)$ such that
\[
 (z-H)\,\Op_h^{\mathrm{W}}\Big(\sum_{k=0}^Kh^kq_k\Big)
 =\1-h^{K+1}\Op_h^{\mathrm{W}}(r_K) .
\]
The $q_k$ are determined recursively by the composition formula of the
Weyl calculus. For $k\ge1$, each $q_k$ is a finite sum of terms
$d(x,\xi)\,(z-|\xi|^2+u(x))^{-j-1}$ with $j\ge1$, where $d$ is a
polynomial in $\xi$ whose coefficients are universal polynomials in the
derivatives of $u$ at $x$. There is an $M$, depending on
$K$, such that
$\|\Op_h^{\mathrm{W}}(r_K)\|\le C(\langle z\rangle/|\Im z|)^M$,
uniformly for $u\in\cU$ and $0<h\le1$.

Third, we insert the parametrix into the Helffer--Sj\"ostrand formula.
Multiplying the parametrix identity by $(z-H)^{-1}$ from the left gives
\[
 (z-H)^{-1}=\Op_h^{\mathrm{W}}\Big(\sum_{k=0}^Kh^kq_k\Big)
 +h^{K+1}(z-H)^{-1}\,\Op_h^{\mathrm{W}}(r_K) .
\]
We multiply this by $-\frac1\pi\bar\partial\tilde\varphi(z)$ and integrate
over $z\in\mathbb C$. The left side becomes $\varphi(H)$. Since the
quantization is linear in the symbol, the right side becomes
\[
 \varphi(-h^2\Delta-u)=\Op_h^{\mathrm{W}}\Big(\sum_{k=0}^Kh^ka_k\Big)+h^{K+1}\mathcal R_K
\]
with the symbols and the remainder
\begin{gather*}
 a_k(x,\xi)=-\frac1\pi\int_{\mathbb C}\bar\partial\tilde\varphi(z)\,
 q_k(x,\xi;z)\,\dd^2z,\\
 \mathcal R_K=-\frac1\pi\int_{\mathbb C}\bar\partial\tilde\varphi(z)\,
 (z-H)^{-1}\,\Op_h^{\mathrm{W}}(r_K)\,\dd^2z .
\end{gather*}
To evaluate $a_k$, put $\lambda=|\xi|^2-u(x)$. For $k=0$ the
Cauchy--Pompeiu formula gives $a_0(x,\xi)=\varphi(|\xi|^2-u(x))$.
Differentiating that formula $j$ times in $\lambda$ gives
\[
 -\frac1\pi\int_{\mathbb C}\bar\partial\tilde\varphi(z)\,
 (z-\lambda)^{-j-1}\,\dd^2z=\frac{\varphi^{(j)}(\lambda)}{j!},
\]
so a term $d(x,\xi)\,(z-\lambda)^{-j-1}$ of $q_k$ contributes
$d(x,\xi)\,\varphi^{(j)}(\lambda)/j!$ to $a_k$. Collecting the terms with
the same $j$, we obtain for $k\ge1$
\[
 a_k(x,\xi)=\sum_{j=1}^{2k-1}d_{k,j}(x,\xi)\,\varphi^{(j)}\big(|\xi|^2-u(x)\big),
\]
where $d_{k,j}$ are polynomials in $\xi$ whose coefficients are universal
polynomials in the derivatives of $u$ at $x$.

The integral defining $\mathcal R_K$ converges in operator norm. Indeed,
$\|(z-H)^{-1}\|\le|\Im z|^{-1}$ because $H$ is self-adjoint. Together
with the bounds on $r_K$ and on $\bar\partial\tilde\varphi$, the norm
of the integrand is at most
\[
 C\,|\Im z|^N\langle z\rangle^{-L}\cdot|\Im z|^{-1}\cdot
 \Big(\frac{\langle z\rangle}{|\Im z|}\Big)^M
 =C\,|\Im z|^{N-M-1}\langle z\rangle^{M-L} .
\]
We choose $N=M+1$ and $L=M+3$. Then the powers of $1/|\Im z|$ are
compensated and the bound is $C\langle z\rangle^{-3}$, which is
integrable over $\mathbb C$. In particular $\|\mathcal R_K\|\le C$ for
every $K$. In~\cite[Ch.~8]{dimassi1999spectral} the expansion is derived
for $\varphi\in C_c^\infty(\RR)$. The bound on
$\bar\partial\tilde\varphi$ shows that the same argument applies to
$\varphi\in\mathcal S(\RR)$, and this is the case used in~(iii) below.

The remainder also satisfies
$\|(\1-h^2\Delta)^s\mathcal R_K(\1-h^2\Delta)^s\|\le C$ for every
$s\in\NN$, uniformly for $u\in\cU$ and $0<h\le1$. We prove this by
interpolation. First, for every $s'\in\NN$ the operators
\[
 (\1-h^2\Delta)^{s'}\varphi(H)\,(\1-h^2\Delta)^{s'},\qquad
 (\1-h^2\Delta)^{s'}\,\Op_h^{\mathrm{W}}(a_k)\,(\1-h^2\Delta)^{s'}
\]
are bounded uniformly. For the first one, let
$C_0=\sup_{u\in\cU}\|u\|_\infty+1$ and write it as
$B\,(H+C_0)^{2s'}\varphi(H)\,B^*$ with
$B=(\1-h^2\Delta)^{s'}(H+C_0)^{-s'}$. Here $B$ is bounded by Step~1 of the
proof of Lemma~\ref{lem:kernels}, and $(H+C_0)^{2s'}\varphi(H)$ is bounded
because $\varphi$ is a Schwartz function. For the second one, $a_k$ is a
Schwartz function of $\xi$, uniformly in $x$ and $u$, so the bound
follows from the Calder\'on--Vaillancourt
theorem~\cite[Ch.~4]{zworski2012}. Since
$h^{K+1}\mathcal R_K=\varphi(H)-\Op_h^{\mathrm{W}}(\sum_{k\le K}h^ka_k)$,
we obtain
\[
 \|(\1-h^2\Delta)^{s'}\mathcal R_K(\1-h^2\Delta)^{s'}\|\le Ch^{-K-1} .
\]
This bound has the weights but loses powers of $h$, while
$\|\mathcal R_K\|\le C$ has no loss and no weights. We apply both to
$\mathcal R_{K+1}$, with $s'=s(K+2)$, and interpolate. Complex
interpolation with the parameter $1/(K+2)$ gives
\[
 \|(\1-h^2\Delta)^{s}\mathcal R_{K+1}(\1-h^2\Delta)^{s}\|
 \le C^{(K+1)/(K+2)}\big(Ch^{-K-2}\big)^{1/(K+2)}=Ch^{-1} .
\]
Finally $\mathcal R_K=\Op_h^{\mathrm{W}}(a_{K+1})+h\mathcal R_{K+1}$, and
both terms satisfy the weighted bound.

By Step~2 of the proof of Lemma~\ref{lem:kernels}, the kernel of $\mathcal R_K$
is $O(h^{-3})$ on the diagonal. Since $\Op_h^{\mathrm{W}}(a)(x,x)=(2\pi
h)^{-3}\int a(x,\xi)\,\dd\xi$, (ii)~holds with
\[
 \langle\nu_k(x;u),\varphi\rangle
 =(2\pi)^{-3}\int_{\RR^3}a_k(x,\xi)\,\dd\xi .
\]
In polar coordinates, $\int\xi^\gamma\psi(|\xi|^2)\,\dd\xi$ vanishes for
odd $|\gamma|$ and equals a constant times
$\int_0^\infty\lambda^{(|\gamma|+1)/2}\psi(\lambda)\,\dd\lambda$ for even
$|\gamma|$. Hence $\nu_k(x;u)$ is a finite linear combination of
distributional derivatives of $(\lambda+u(x))_+^{s}$ with
$s\in\frac12+\NN_0$, whose coefficients are constant multiples of the
coefficients of the polynomials $d_{k,j}$. This proves~(i).

(iii). First let $u$ be fixed, that is, independent of $h$. Choose
$\chi\in C^\infty(\RR)$ with $\chi=1$ on $[-\|u\|_\infty-1,\infty)$ and $\chi=0$
on $(-\infty,-\|u\|_\infty-2]$, and put $\varphi_\beta=\chi e^{-\beta\,\cdot}\in
\mathcal S(\RR)$ for $\beta>0$. Then $\varphi_\beta(-h^2\Delta-u)=e^{\beta(h^2\Delta+u)}$.
Comparing~(ii) with Proposition~\ref{prop:heat}, and using that the coefficients of
an asymptotic expansion in powers of $h$ are unique, we find
\[
 \langle\nu_k(x;u),\varphi_\beta\rangle=0\ \ (k\text{ odd}),\qquad
 \langle\nu_{2k}(x;u),\varphi_\beta\rangle
 =(4\pi\beta)^{-3/2}e^{\beta u(x)}c_{2k}(x,\beta;u).
\]
Because $\chi=1$ on the support of $\nu_k(x;u)$, the left sides are the
Laplace transforms $\mathcal L[\nu_k(x;u)](\beta)$. Now
$\mathcal L[\nu_0](\beta)=\frac{1}{4\pi^2}\Gamma(\frac32)\beta^{-3/2}e^{\beta u}
=(4\pi\beta)^{-3/2}e^{\beta u}$, and
$\mathcal L[\partial^j_\lambda\nu_0]=\beta^j\mathcal L[\nu_0]$ because the support
is bounded below. Therefore $\mathcal L[\nu_{2k}]=\mathcal L[\sum_jc_{2k,j}
\partial^j\nu_0]$ for all $\beta>0$, and $\mathcal L[\nu_{2k+1}]=0$. The
Laplace transform is injective on distributions supported in a half-line
$[a,\infty)$, which proves~(iii) for fixed $u$. Both sides of~(iii) are given
by universal formulas in the jet of $u$ at $x$, so~(iii) holds for every $u$.

(iv). We have
\begin{gather*}
 \big(\pint\nu_0(x;u)\big)(E)=\frac{(E+u(x))_+^{3/2}}{6\pi^2}=p'(E+u(x)),\\
 \big(\piint\nu_0(x;u)\big)(E)=p(E+u(x)).
\end{gather*}
The distributions
$\pint\partial^j\nu_0$ and $\partial^j\pint\nu_0$ both vanish on
$(-\infty,-u(x))$ and have the same derivative, so they coincide. In the
same way $\piint\partial^j\nu_0=\partial^j\piint\nu_0$. On
$(-u(x),\infty)$ these equal $p^{(j+1)}(u(x)+E)$ and $p^{(j)}(u(x)+E)$,
respectively. Now~(iv)
follows from~(iii) and~\eqref{eq:coeff}.\qed

\section{Momentum localization}\label{app:momentum}

For a bounded function $Q$ on $\RR^3$ we denote by
$Q(-ih\nabla)$ the Fourier multiplier
\[
 \big(Q(-ih\nabla)f\big)(x)=(2\pi h)^{-3}\int_{\RR^3}\int_{\RR^3}
 e^{i(x-y)\cdot\xi/h}\,Q(\xi)\,f(y)\,\dd y\,\dd\xi .
\]
It is a bounded operator on $L^2(\RR^3)$, and it multiplies the plane
wave $e^{ip\cdot x/h}$ by $Q(p)$. We call $Q$ a momentum cutoff.

\begin{theorem}[Momentum localization]\label{lem:truncated-confinement}
Let $Q_1,Q_2\in C^\infty(\RR^3)$ be bounded together with all their
derivatives. Suppose that $Q_1$ has compact support and that
\[
 \dist(\supp Q_1,\supp Q_2)>0 .
\]
Let $w^h$ be a real Fourier polynomial satisfying~\eqref{eq:cutoff-hyp},
with $\delta$ as in~\eqref{eq:frequency-scales}.
For all $L,m>0$ there is $C$ such that
\[
 \|Q_2(-ih\nabla)e^{-it(-h^2\Delta-h^\theta w^h)/h}Q_1(-ih\nabla)\|\le C h^L,
 \qquad |t|\le h^{-m}.
\]
Here $\|\cdot\|$ is the operator norm on $L^2(\RR^3)$. The constants are
uniform in $w^h$.
\end{theorem}

\begin{remark}[Related work]
The conjugation in the proof below is a normal form transformation that
removes the nonresonant Fourier modes of the potential. In the spectral
theory of periodic operators such transformations are known as the
gauge transform method. It was adapted to periodic Schr\"odinger
operators by Sobolev~\cite{sobolev2005} and to almost-periodic ones by
Parnovski and Shterenberg, who used it to prove complete high-energy
asymptotic expansions of the integrated density of
states~\cite{parnovski2012} and of the spectral
function~\cite{parnovski2016}. Galkowski, Parnovski and
Shterenberg~\cite{galkowski2023} combined the gauge transform with wave
methods in dimension one. This is close in spirit to the way
Theorem~\ref{lem:truncated-confinement} enters the proof of
Theorem~\ref{prop:density}. Related long-time bounds, on the growth
of Sobolev norms of solutions of Schr\"odinger equations on flat tori,
were obtained by normal form methods by Bambusi, Langella and
Montalto~\cite{bambusi2022}. The classical counterpart of the theorem is
the stability of the momenta over long times under small perturbations
of the convex Hamiltonian $|\xi|^2$, in the sense of Nekhoroshev;
see~\cite{bounemoura2011} and, for finitely differentiable
perturbations, where the stability times are
polynomial,~\cite{bounemoura2010}. In the present theorem the setting is
semiclassical. The potential has size $h^\theta$ and frequencies up to
$h^{-\delta}$, and the theorem controls both the size and the direction
of the momentum, in operator norm, for the times $|t|\le h^{-m}$.
\end{remark}

\begin{proof}
We first describe the plan, which follows perturbation theory. We
regard $-h^\theta w^h$ as a perturbation of $-h^2\Delta$. The
generalized eigenfunctions of $-h^2\Delta$ are the plane waves
$e^{ip\cdot x/h}$, with the energies $|p|^2$. The Fourier mode of the
perturbation with index $k$ couples the plane wave of momentum $p$ to
the one of momentum $p+2\pi hk$. The shift is small: we have
$|2\pi hk|\le2\pi h^{1-\delta}$, because $\widehat w^h(k)=0$ for
$|k|>h^{-\delta}$. The two energies differ by
$|p+2\pi hk|^2-|p|^2=4\pi h\,\xi\cdot k$, where $\xi=p+\pi hk$ is the
midpoint. This
difference is the energy denominator of first-order perturbation
theory. As long as it is not small, the coupling can be removed by a
unitary
transformation close to the identity, and it does not transport the
momentum. The modes with small $\xi\cdot k$ are called resonant, and
only they can move the momentum. The momentum can leave the support of $Q_1$
in two ways, by changing its length or by changing its direction. A
change of length is excluded because the kinetic energy is almost
conserved. A change of direction is excluded because, near a given
momentum, all resonant modes lie in a single plane, and the
conservation of the kinetic energy leaves no room to move within that
plane.

The proof has seven steps. Step~1 sets up a calculus for symbols that
are Fourier polynomials in $x$. Step~2 removes the nonresonant modes of
the potential by unitary conjugations, up to an error $O(h^J)$. Step~3
reduces the theorem to an estimate for the resulting operator
$-h^2\Delta+Z$ between two sets $S_1$ and $S_2$ of momenta. Step~4
shows that this operator conserves the kinetic energy up to $O(h^\theta)$
for all times, which settles the case in which $S_1$ and $S_2$ have
different kinetic energies. Step~5 reduces the remaining case to sets
$S_1$ and $S_2$ on opposite sides of a plane through the origin with
an integer normal $k_0$. To cross this plane, the momentum must pass
through a thin corridor about it. Step~6 shows that a state that starts
in the corridor stays close to its initial momentum for the times
$|t|\le h^{-m}$, and in particular does not reach $S_1$. By time
reversal, a state that starts in $S_1$ does not enter the corridor.
Step~7 concludes that such a state cannot cross the plane.

Put $a=\theta/4$ and $\varsigma=\theta-2a-2\delta=\theta/2-2\delta>0$.
The proof
uses~\eqref{eq:cutoff-hyp} only through the support condition and
$\sum_{k\in\ZZ^3}|\widehat w^h(k)|\le CM$.

\smallskip\noindent\textbf{Step 1. Symbols.}
We use Weyl symbols of the form
\begin{equation}\label{eq:symbol}
 G(x,\xi)=\sum_{k\in\ZZ^3}G_k(\xi)\,e^{2\pi ik\cdot x},
 \qquad x,\xi\in\RR^3 ,
\end{equation}
with finitely many terms. Here $x$ is the position and $\xi$ the
momentum, and the coefficients $G_k$ are functions of the momentum
alone. We denote the Weyl quantization of $G$ by the same letter. The
term with index $k$ is the operator
\[
 e^{i\pi k\cdot x}\,G_k(-ih\nabla)\,e^{i\pi k\cdot x} .
\]
It maps $e^{ip\cdot x/h}$ to
$G_k(p+\pi hk)\,e^{i(p+2\pi hk)\cdot x/h}$. Thus it
shifts the momentum $p$ by $2\pi hk$, with coefficient evaluated at the
midpoint $\xi=p+\pi hk$. We say that $G$ has order $\ell$ if $G_k=0$
for $|k|>Dh^{-\delta}$, with some constant $D$, and
\[
 \sum_{k\in\ZZ^3}\sup_\xi|\partial_\xi^\alpha G_k(\xi)|
 \le C_\alpha h^{\ell-(a+\delta)|\alpha|}
\]
for every multi-index $\alpha$. Then $\|G\|\le Ch^\ell$. The
perturbation $-h^\theta w^h$ has order $\theta$, and a cutoff
$Q(-ih\nabla)$ with bounded derivatives has order zero.

Let $G$ and $B$ be two such symbols. Applying first $B$ and then $G$
to $e^{ip\cdot x/h}$ shows that the product $GB$ is again of this form,
with the coefficients
\[
 (GB)_n(\xi)=\sum_{k+l=n}G_k(\xi+\pi hl)\,B_l(\xi-\pi hk),
 \qquad n\in\ZZ^3 .
\]
Exchanging the roles of $G$ and $B$ gives the coefficients of $BG$.
The commutator therefore has the coefficients
\[
 [G,B]_n(\xi)=\sum_{k+l=n}\Big(G_k(\xi+\pi hl)\,B_l(\xi-\pi hk)
 -G_k(\xi-\pi hl)\,B_l(\xi+\pi hk)\Big) .
\]
We write each summand as
\[
 \big(G_k(\xi+\pi hl)-G_k(\xi-\pi hl)\big)B_l(\xi-\pi hk)
 -G_k(\xi-\pi hl)\big(B_l(\xi+\pi hk)-B_l(\xi-\pi hk)\big) .
\]
Let $\|\cdot\|_\infty$ denote the supremum over $\xi$. By the mean
value theorem,
\begin{align*}
 |G_k(\xi+\pi hl)-G_k(\xi-\pi hl)|&\le2\pi h\,|l|\,\|\nabla G_k\|_\infty,\\
 |B_l(\xi+\pi hk)-B_l(\xi-\pi hk)|&\le2\pi h\,|k|\,\|\nabla B_l\|_\infty .
\end{align*}
Thus each term pairs a momentum derivative of one factor with a
frequency of the other. Let $G$ and $B$ have orders $\ell$ and $\ell'$. By
the definition of the order, a momentum derivative costs a factor
$h^{-a-\delta}$, and a frequency costs a factor $h^{-\delta}$, because
$|k|,|l|\le Dh^{-\delta}$. Dividing by $h$ and summing over $n$, we
obtain
\begin{align*}
 \sum_{n\in\ZZ^3}\Big\|\frac ih[G,B]_n\Big\|_\infty
 &\le2\pi\sum_{k,l\in\ZZ^3}\Big(|l|\,\|\nabla G_k\|_\infty\|B_l\|_\infty
 +|k|\,\|G_k\|_\infty\|\nabla B_l\|_\infty\Big)\\
 &\le Ch^{-\delta}\big(h^{\ell-a-\delta}h^{\ell'}+h^\ell h^{\ell'-a-\delta}\big)
 =Ch^{\ell+\ell'-a-2\delta} .
\end{align*}
Derivatives with respect to $\xi$ are distributed over the factors by
Leibniz' rule, and each costs another factor $h^{-a-\delta}$. Moreover
the coefficients vanish for $|n|>2Dh^{-\delta}$. Hence $(i/h)[G,B]$ has
order $\ell+\ell'-a-2\delta$.

\smallskip\noindent\textbf{Step 2. Conjugation.}
We regard the potential term $-h^\theta w^h$ of the operator
$-h^2\Delta-h^\theta w^h$ as a perturbation of the kinetic term
$-h^2\Delta$, and we remove its nonresonant part by a sequence of
unitary conjugations. Here a Fourier mode $k$ of a symbol is called
resonant at the momentum $\xi$ if $|\xi\cdot k|\le2h^a$. We will see
that the term with index $k$ changes the kinetic energy by
$4\pi h\,\xi\cdot k$, so the resonant modes are those that almost
conserve the kinetic energy; see Figure~\ref{fig:conjugation}.

\begin{figure}[t]
\centering
\definecolor{lindblue}{HTML}{257DE0}
\definecolor{lindorange}{HTML}{F47230}
\begin{tikzpicture}[>=stealth,font=\footnotesize]
\begin{scope}
\clip (-3.3,0) rectangle (4.7,4.15);
\fill[lindblue!10] (-1.2,0) rectangle (1.2,4.15);
\fill[lindblue!24] (-0.6,0) rectangle (0.6,4.15);
\draw[lindblue,line width=0.4pt] (0,0)--(0,4.15);
\foreach \r in {1.75,2.5,3.25,4,4.75,5.5}
  \draw[black!40,line width=0.4pt] (0,0) circle (\r);
\end{scope}
\node[fill=white,inner sep=1.5pt] at (136:3.25) {$|\xi|^2=\mathrm{const}$};
\draw[lindblue,->,line width=0.9pt] (-0.3,3.236)--(0.7,3.236);
\fill (-0.3,3.236) circle (1.1pt);
\fill (0.2,3.236) circle (1.1pt);
\node at (0.2,3.62) {resonant};
\draw[lindorange,->,line width=0.9pt] (1.656,1.873)--(2.656,1.873);
\fill (1.656,1.873) circle (1.1pt) node[left=1pt,fill=white,inner sep=1pt] {$p$};
\fill (2.156,1.873) circle (1.1pt) node[below=2pt,fill=white,inner sep=1pt] {$\xi$};
\node[right=1pt,fill=white,inner sep=1pt] at (2.656,1.873) {$p+2\pi hk$};
\node[fill=white,inner sep=1pt] at (2.3,2.3) {nonresonant};
\draw[->,line width=0.5pt] (-3.3,0)--(5.1,0) node[right] {$\xi\cdot k$};
\foreach \x in {-1.2,-0.6,0,0.6,1.2} \draw[line width=0.5pt] (\x,0)--(\x,-0.08);
\node[below] at (0,-0.08) {$0$};
\node[below] at (0.6,-0.08) {$h^a$};
\node[below] at (1.2,-0.08) {$2h^a$};
\fill (0,0) circle (1.1pt);
\end{tikzpicture}
\caption{The term with index $k$ shifts the momentum $p$
to \mbox{$p+2\pi hk$}, and its coefficient is evaluated at the midpoint
\mbox{$\xi=p+\pi hk$}. The shift changes the kinetic energy by
$4\pi h\,\xi\cdot k$. The circles are the kinetic energy shells. If
$|\xi\cdot k|\le h^a$ (dark), the shift almost conserves the kinetic
energy, and the term is kept in $Z$. If \mbox{$|\xi\cdot k|\ge2h^a$}, the
shift leads to a different shell, and the term is removed by the
conjugation with $e^{iP/h}$. In between (light), the cutoff
\mbox{$\chi(h^{-a}\xi\cdot k)$} divides the term between the two parts.}
\label{fig:conjugation}
\end{figure}
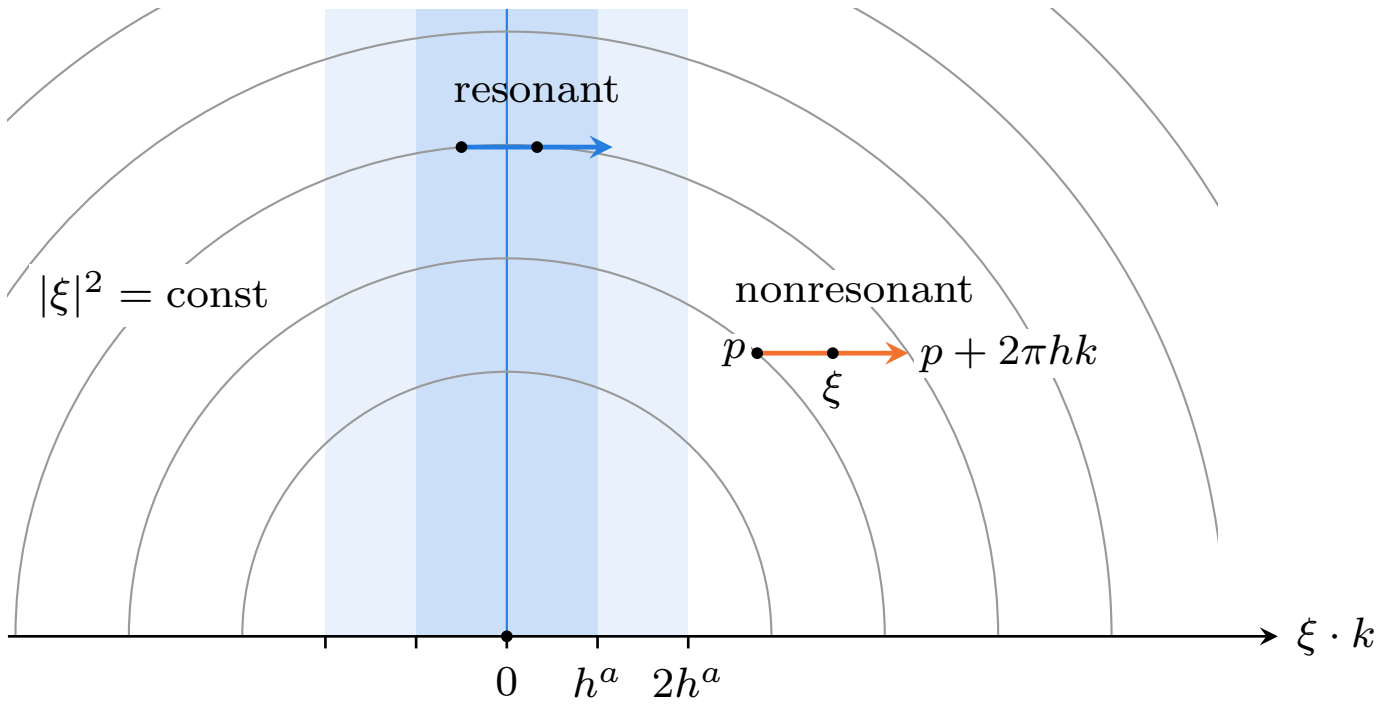

Let $\chi$ be a real even smooth cutoff equal to one on $[-1,1]$ and
supported in $[-2,2]$. Let $G$ be a self-adjoint symbol of the
form~\eqref{eq:symbol}, of order $\ell\ge\theta$. Self-adjointness means that
$G_{-k}=\overline{G_k}$ for all $k$. We split $G=G^{\mathrm{res}}+G^{\mathrm{nr}}$ into its
resonant and its nonresonant part,
\[
 G^{\mathrm{res}}_k(\xi)=\chi(h^{-a}\xi\cdot k)\,G_k(\xi),\qquad
 G^{\mathrm{nr}}_k(\xi)=\big(1-\chi(h^{-a}\xi\cdot k)\big)\,G_k(\xi) .
\]
Then $|\xi\cdot k|\le2h^a$ on the support of $G^{\mathrm{res}}_k$ and
$|\xi\cdot k|\ge h^a$ on the support of $G^{\mathrm{nr}}_k$. In particular
$G^{\mathrm{nr}}_0=0$. Both parts are self-adjoint, since $\chi$ is real and even.
A derivative of $\chi(h^{-a}\xi\cdot k)$ with respect to $\xi$ costs a
factor $h^{-a}|k|\le Dh^{-a-\delta}$, so both parts have order $\ell$.
This is the reason for the exponent $a+\delta$ in the definition of
the order.

We define the generator $P$ by
\[
 P_k(\xi)=\frac{G^{\mathrm{nr}}_k(\xi)}{4\pi i\,\xi\cdot k}\quad(k\ne0),
 \qquad P_0=0 .
\]
The symbol $P$ is self-adjoint. It has order $\ell-a$, since
$|\xi\cdot k|\ge h^a$ on the support of $G^{\mathrm{nr}}_k$ and a derivative of
$1/(\xi\cdot k)$ costs a factor
$|k|/|\xi\cdot k|\le Dh^{-a-\delta}$ there.

We claim that
\[
 \frac ih\,[P,-h^2\Delta]=-G^{\mathrm{nr}}
\]
exactly, without a remainder. To prove the claim, recall that the
plane wave $e^{ip\cdot x/h}$ is an eigenfunction of $-h^2\Delta$ with
the eigenvalue $|p|^2$. The term of $P$ with index $k$ maps it to
$P_k(\xi)\,e^{i(p+2\pi hk)\cdot x/h}$ with $\xi=p+\pi hk$, which is
an eigenfunction with the eigenvalue $|p+2\pi hk|^2$. We apply this
term and $-h^2\Delta$ to $e^{ip\cdot x/h}$ in both orders. If
$-h^2\Delta$ acts first, we obtain the factor $|p|^2$, and if it acts
last, the factor $|p+2\pi hk|^2$. Hence the commutator of this term
with $-h^2\Delta$ maps $e^{ip\cdot x/h}$ to
\[
 \big(|p|^2-|p+2\pi hk|^2\big)\,P_k(\xi)\,e^{i(p+2\pi hk)\cdot x/h}
 =-4\pi h\,\xi\cdot k\,P_k(\xi)\,e^{i(p+2\pi hk)\cdot x/h} .
\]
Thus $[P,-h^2\Delta]$ is again of the form~\eqref{eq:symbol}, with
the coefficients
\[
 -4\pi h\,\xi\cdot k\,P_k(\xi)=-\frac hi\,G^{\mathrm{nr}}_k(\xi)
 =ih\,G^{\mathrm{nr}}_k(\xi)
\]
by the definition of $P_k$. Multiplying by $i/h$ proves the claim.

We now conjugate by the unitary $e^{iP/h}$. For an operator $X$ we
write
\[
 \operatorname{ad}X=\frac ih\,[P,X],\qquad
 F(s)=e^{isP/h}Xe^{-isP/h}\quad(0\le s\le1) .
\]
Then $F(0)=X$ and $F(1)=e^{iP/h}Xe^{-iP/h}$. Suppose first that $X$ is
bounded. Since $P$ is bounded, $F$ is differentiable in norm, and
\[
 F'(s)=e^{isP/h}\,\frac ih\big(PX-XP\big)\,e^{-isP/h}
 =e^{isP/h}\big(\operatorname{ad}X\big)e^{-isP/h} .
\]
This is the same function with $\operatorname{ad}X$ in place of $X$.
By induction,
\[
 F^{(q)}(s)=e^{isP/h}\big(\operatorname{ad}^qX\big)e^{-isP/h},
 \qquad q\ge0 ,
\]
and in particular $F^{(q)}(0)=\operatorname{ad}^qX$. By Taylor's
formula with integral remainder, for every $N\ge1$,
\[
 F(1)=\sum_{q=0}^{N-1}\frac{F^{(q)}(0)}{q!}
 +\int_0^1\frac{(1-s)^{N-1}}{(N-1)!}\,F^{(N)}(s)\,\dd s .
\]
That is,
\begin{equation}\label{eq:conj-expansion}
 e^{iP/h}Xe^{-iP/h}=\sum_{q=0}^{N-1}\frac1{q!}\operatorname{ad}^qX
 +\int_0^1\frac{(1-s)^{N-1}}{(N-1)!}\,
 e^{isP/h}\big(\operatorname{ad}^NX\big)e^{-isP/h}\,\dd s .
\end{equation}
By unitarity the remainder has norm at most
\[
 \|\operatorname{ad}^NX\|\int_0^1\frac{(1-s)^{N-1}}{(N-1)!}\,\dd s
 =\frac{\|\operatorname{ad}^NX\|}{N!} .
\]
If $X$ is a symbol of order $\ell'$, then by
the commutator estimate above $\operatorname{ad}X$ has order
\[
 \ell'+(\ell-a)-a-2\delta=\ell'+\ell-\theta+\varsigma\ge\ell'+\varsigma .
\]
Thus each commutation with $P$ raises the order by at least
$\varsigma$. The expansion of $e^{iP/h}Xe^{-iP/h}$ also holds for
$X=-h^2\Delta$. Indeed, at fixed $h$ the finite Fourier shifts preserve
the domain of $-h^2\Delta$, so $F$ is defined on this domain. By the
claim above, $\operatorname{ad}(-h^2\Delta)=-G^{\mathrm{nr}}$ is
bounded, so the derivatives of $F$ are computed as before.

Suppose that $Z'$ is a self-adjoint symbol of order $\theta$. Adding
the expansions~\eqref{eq:conj-expansion} of $-h^2\Delta$, $Z'$ and
$G$, we obtain
\[
 e^{iP/h}\big(-h^2\Delta+Z'+G\big)e^{-iP/h}
 =-h^2\Delta+Z'+G-G^{\mathrm{nr}}+G'=-h^2\Delta+(Z'+G^{\mathrm{res}})+G' ,
\]
up to the Taylor remainders, where
\[
 G'=\sum_{q=1}^{N-1}\frac1{q!}\operatorname{ad}^q(Z'+G)
 -\sum_{q=2}^{N}\frac1{q!}\operatorname{ad}^{q-1}G^{\mathrm{nr}} .
\]
Thus the conjugation cancels $G^{\mathrm{nr}}$ and keeps only the resonant part
$G^{\mathrm{res}}$ of $G$. The price is the new term $G'$. It is self-adjoint, and
all its terms contain at least one commutation with $P$ applied to a
symbol of order at least $\theta$. Hence $G'$ has order at least
$\theta+(\ell-\theta+\varsigma)=\ell+\varsigma$. Fix $J$. We choose $N$
so large that $\theta+N\varsigma\ge J$. Then the Taylor remainders are
$O(h^J)$ in norm.

We iterate this step. Start with $Z_0=0$ and $G_0=-h^\theta w^h$, which
has order $\theta$. After $j$ steps the operator is
\[
 -h^2\Delta+Z_j+G_j+O(h^J),
\]
where $Z_j=G_0^{\mathrm{res}}+\dots+G_{j-1}^{\mathrm{res}}$ collects the retained resonant parts
and $G_j$ is self-adjoint of order $\theta+j\varsigma$. The next step
takes $Z'=Z_j$ and $G=G_j$. As soon as $\theta+j\varsigma\ge J$, the
term $G_j$ is itself $O(h^J)$ in norm and we stop. The finitely many
steps give a product $\mathcal U$ of unitaries with
\[
 \mathcal U^*(-h^2\Delta-h^\theta w^h)\,\mathcal U=-h^2\Delta+Z+O(h^J).
\]
Here $Z$ is self-adjoint of order $\theta$, and by the support of
$\chi(h^{-a}\xi\cdot k)$,
\begin{equation}\label{eq:resonant}
 Z_k(\xi)\ne0\quad\Longrightarrow\quad
 |k|\le Dh^{-\delta}\ \text{ and }\ |\xi\cdot k|\le2h^a .
\end{equation}
The constants now depend on $J$, since the number of steps and of
commutations does.

The unitaries $\mathcal U$ and $\mathcal U^*$ preserve momentum
supports up to any fixed enlargement, in the following sense. If $Q$
and $Q'$ are smooth momentum cutoffs with bounded derivatives and
supports a positive distance apart, then
\[
 \|Q'(-ih\nabla)\,\mathcal U\,Q(-ih\nabla)\|
 +\|Q'(-ih\nabla)\,\mathcal U^*\,Q(-ih\nabla)\|=O(h^J) .
\]
To see this for a single factor $e^{\pm iP/h}$, apply the
expansion~\eqref{eq:conj-expansion} to $X=Q(-ih\nabla)$, with $-P$ in
place of $P$ for the lower sign. The cutoff $Q(-ih\nabla)$ is bounded
and has order zero. Each commutation with $P$ gains at least
$\varsigma$, so the remainder is $O(h^J)$ for large $N$. By the
product formula, the coefficients of $[P,Q]$ are
\[
 P_k(\xi)\big(Q(\xi-\pi hk)-Q(\xi+\pi hk)\big) .
\]
They vanish unless $\xi$ lies within $\pi h|k|\le\pi Dh^{1-\delta}$ of
$\supp Q$. In the same way the coefficients of every iterated
commutator are supported within $O(h^{1-\delta})$ of $\supp Q$. For
small $h$ the product of $Q'(-ih\nabla)$ with each of these terms
therefore vanishes. Hence
$Q'(-ih\nabla)\,e^{\pm iP/h}Q(-ih\nabla)\,e^{\mp iP/h}=O(h^J)$, and
multiplying by $e^{\pm iP/h}$ from the right gives the claim for a
single factor. For the product $\mathcal U$ we insert cutoffs with
nested supports between the factors.

\smallskip\noindent\textbf{Step 3. Reduction.}
Write $H_0=-h^2\Delta-h^\theta w^h$ and $H=-h^2\Delta+Z$. By Step~2,
\[
 \mathcal U^*H_0\,\mathcal U=H+R,\qquad\|R\|\le C_Jh^J ,
\]
where $R$ is the remainder, a bounded operator. Since $\mathcal U$ is
unitary, it follows that
\[
 e^{-itH_0/h}=\mathcal U\,e^{-it(H+R)/h}\,\mathcal U^*,
 \qquad t\in\RR .
\]
We compare the evolutions of $H+R$ and $H$. On the domain of $H$, the
derivative of $s\mapsto e^{-i(t-s)(H+R)/h}e^{-isH/h}$ is
\[
 \frac ih\,e^{-i(t-s)(H+R)/h}\big((H+R)-H\big)e^{-isH/h}
 =\frac ih\,e^{-i(t-s)(H+R)/h}\,R\,e^{-isH/h} .
\]
Integrating from $s=0$ to $s=t$ gives Duhamel's formula,
\[
 e^{-itH/h}-e^{-it(H+R)/h}
 =\frac ih\int_0^te^{-i(t-s)(H+R)/h}\,R\,e^{-isH/h}\,\dd s .
\]
The two propagators are unitary, so the right side has norm at most
$|t|\,\|R\|/h$. Hence
\[
 \big\|e^{-itH_0/h}-\mathcal U\,e^{-itH/h}\,\mathcal U^*\big\|
 \le\frac{|t|\,\|R\|}h\le C_Jh^{J-1-m},\qquad|t|\le h^{-m} .
\]
Moreover $\mathcal U$ and
$\mathcal U^*$ preserve the two supports up to a fixed enlargement,
which keeps a positive separation. Taking $J\ge L+m+1$, it therefore
suffices to prove for $H=-h^2\Delta+Z$ and every $N$ that
\begin{equation}\label{eq:sets}
 \|\1_{S_2}e^{-itH/h}\1_{S_1}\|=O(h^N),\qquad|t|\le h^{-m}.
\end{equation}
Here $S_1,S_2\subset\RR^3$ are closed sets of momenta a positive
distance apart, $S_1$ is compact, and $\1_S$ stands for
$\1_S(-ih\nabla)$.

We prove~\eqref{eq:sets} fiber by fiber in the Bloch--Floquet
decomposition of Section~\ref{sec:notation}. The operator $H$ is
periodic, since $-h^2\Delta$ commutes with all translations and the
symbol $Z$ is $\ZZ^3$-periodic in $x$. Fix a quasimomentum $q\in Q^*$.
The functions $e^{2\pi in\cdot x}$, $n\in\ZZ^3$, form an orthonormal
basis of the fiber space $L^2(\TT^3)$. The basis function with index
$n$ represents the plane wave
\[
 e^{ip\cdot x/h}=e^{iq\cdot x}\,e^{2\pi in\cdot x},\qquad p=h(2\pi n+q),
\]
and we denote it by $\delta_p$. We call the points $p$ of the shifted
lattice $h(2\pi\ZZ^3+q)$ the lattice momenta of the fiber. By Step~1,
$H$ maps $e^{ip\cdot x/h}$ to
\[
 |p|^2e^{ip\cdot x/h}
 +\sum_{k\in\ZZ^3}Z_k(p+\pi hk)\,e^{i(p+2\pi hk)\cdot x/h} .
\]
Hence the fiber of $H$ is the matrix, indexed by the lattice momenta,
whose entry from $p$ to $p+2\pi hk$ is $Z_k(p+\pi hk)$ for $k\ne0$ and
whose diagonal entry at $p$ is $|p|^2+Z_0(p)$. A function of the
momentum, such as $\1_S$, acts in the fiber as the diagonal matrix of
its values at the lattice momenta. The norm of a periodic operator is
the essential supremum over $q$ of the norms of its
fibers~\cite[Sec.~XIII.16]{reed1978methods}. It therefore suffices to
prove~\eqref{eq:sets} in each fiber, with constants independent of
$q$. From now on $H$, $Z$ and $\1_S$ denote the fibers at a fixed $q$,
and all estimates are uniform in $q$.

\smallskip\noindent\textbf{Step 4. Kinetic energy shells.}
In this step we show that the evolution of $H$ conserves the kinetic
energy up to $O(h^\theta)$, for all times.
Fix a constant $C_J$ with $\|Z\|\le C_Jh^\theta$, and let $I$ be an
interval of length $16C_Jh^\theta$ with center in a bounded
kinetic energy range. Write $lI$ for the interval with the same center
and $l$ times the length. We claim that for every fixed $N$,
\[
 \|\1_{(3I)^c}(-h^2\Delta)\,\1_{2I}(H)\|
 +\|\1_{(2I)^c}(H)\,\1_I(-h^2\Delta)\|=O(h^N).
\]
The first term concerns a state with energy in $2I$: almost none of it
has kinetic energy outside $3I$. The second term concerns a state with
kinetic energy in $I$: almost none of it has energy outside $2I$. Since
$\|Z\|$ is of the same order as the length of $I$, the size of $Z$ alone
only shows that the two norms are less than one. The gain comes
from~\eqref{eq:resonant}, by which $Z$ changes the kinetic energy by
much less than $h^\theta$.

We first prove a general gap estimate. Let $A$ and $B$ be self-adjoint
operators with the same domain and with $A-B$ bounded. Let $T$ be a
bounded interval and let $S\subset\RR$ be a Borel set at a distance at
least $b>0$ from $T$. Then
\begin{equation}\label{eq:gap}
 \|\1_S(A)\1_T(B)\|\le\frac2b\,\big\|\1_S(A)(A-B)\1_T(B)\big\| .
\end{equation}
To prove this, put $X=\1_S(A)\1_T(B)$ and $Y=\1_S(A)(A-B)\1_T(B)$,
so that \mbox{$AX-XB=Y$}. Suppose first that $S$ lies above $T$, and let $\mu$ be
the midpoint of the gap between them. Then $A-\mu\ge b/2$ on the range
of $\1_S(A)$ and $B-\mu\le-b/2$ on the range of $\1_T(B)$. Hence, for
$s\ge0$, both $e^{-s(A-\mu)}\1_S(A)$ and $e^{s(B-\mu)}\1_T(B)$ have norm
at most $e^{-sb/2}$. The function $s\mapsto e^{-s(A-\mu)}Xe^{s(B-\mu)}$
equals $X$ at $s=0$ and tends to zero as $s\to\infty$, and its
derivative is
\[
 -e^{-s(A-\mu)}\big(AX-XB\big)e^{s(B-\mu)}=-e^{-s(A-\mu)}\,Y\,e^{s(B-\mu)} .
\]
Integrating over $s\ge0$ gives
\[
 X=\int_0^\infty e^{-s(A-\mu)}\,Y\,e^{s(B-\mu)}\,\dd s,\qquad
 \|X\|\le\|Y\|\int_0^\infty e^{-sb}\,\dd s=\frac{\|Y\|}b .
\]
If $S$ lies below $T$, the same argument applies to $-A$ and $-B$. In
general, split $S$ into its parts $S_+$ above and $S_-$ below $T$. Then
$X=\1_{S_+}(A)X+\1_{S_-}(A)X$, and each of the two terms has norm at most
$\|\1_{S_\pm}(A)Y\|/b\le\|Y\|/b$. This proves~\eqref{eq:gap}.

Next, $Z$ is local in the kinetic energy. Recall that the entry of $Z$
from $p$ to $p+2\pi hk$ is $Z_k(\xi)$ with $\xi=p+\pi hk$, and that the
kinetic energies of these two momenta differ by $4\pi h\,\xi\cdot k$.
By~\eqref{eq:resonant} the entry vanishes unless
$|\xi\cdot k|\le2h^a$. Thus $Z$ changes the kinetic energy by at most
$8\pi h^{1+a}$, that is,
\begin{equation}\label{eq:Z-local}
 \1_S(-h^2\Delta)\,Z\,\1_{S'}(-h^2\Delta)=0
\end{equation}
for all Borel sets $S,S'\subset\RR$ at a distance greater than
$8\pi h^{1+a}$.

We now bound the first term of the claim. Let $n\ge1$ and put
\[
 l_j=3-\frac j{2n},\qquad
 X_j=\1_{(l_jI)^c}(-h^2\Delta)\,\1_{2I}(H),\qquad0\le j\le n .
\]
Thus $l_0=3$ and $l_n=5/2$, and $X_0$ is the operator in the first
term. Since $lI$ extends by $8lC_Jh^\theta$ to either side of its
center, the sets $(l_jI)^c$ and $2I$ are at a distance
$8(l_j-2)C_Jh^\theta\ge4C_Jh^\theta$. We apply~\eqref{eq:gap} with
$A=-h^2\Delta$, $B=H$ and $b=4C_Jh^\theta$. Here $A-B=-Z$, so
\[
 \|X_j\|\le\frac1{2C_Jh^\theta}\,
 \big\|\1_{(l_jI)^c}(-h^2\Delta)\,Z\,\1_{2I}(H)\big\| .
\]
The sets $(l_jI)^c$ and $l_{j+1}I$ are at a distance
$8(l_j-l_{j+1})C_Jh^\theta=4C_Jh^\theta/n$. Suppose that
\begin{equation}\label{eq:n-condition}
 8\pi h^{1+a}<\frac{4C_Jh^\theta}n .
\end{equation}
Then $\1_{(l_jI)^c}(-h^2\Delta)\,Z\,\1_{l_{j+1}I}(-h^2\Delta)=0$
by~\eqref{eq:Z-local}, so we may insert the projection
$\1_{(l_{j+1}I)^c}(-h^2\Delta)$ to the right of $Z$,
\[
 \1_{(l_jI)^c}(-h^2\Delta)\,Z\,\1_{2I}(H)
 =\1_{(l_jI)^c}(-h^2\Delta)\,Z\,X_{j+1} .
\]
Therefore
\[
 \|X_j\|\le\frac{\|Z\|}{2C_Jh^\theta}\,\|X_{j+1}\|\le\frac12\,\|X_{j+1}\|,
 \qquad0\le j<n ,
\]
and hence $\|X_0\|\le2^{-n}\|X_n\|\le2^{-n}$.

The second term is similar, with the roles of the two operators
exchanged. Put
\[
 l'_j=1+\frac j{2n},\qquad
 X'_j=\1_{(2I)^c}(H)\,\1_{l'_jI}(-h^2\Delta),\qquad0\le j\le n .
\]
Thus $l'_0=1$ and $l'_n=3/2$, and $X'_0$ is the operator in the second
term. The sets $(2I)^c$ and $l'_jI$ are at a distance
$8(2-l'_j)C_Jh^\theta\ge4C_Jh^\theta$. By~\eqref{eq:gap} with $A=H$ and
$B=-h^2\Delta$, where $A-B=Z$,
\[
 \|X'_j\|\le\frac1{2C_Jh^\theta}\,
 \big\|\1_{(2I)^c}(H)\,Z\,\1_{l'_jI}(-h^2\Delta)\big\| .
\]
The sets $l'_jI$ and $(l'_{j+1}I)^c$ are at a distance
$4C_Jh^\theta/n$. Under~\eqref{eq:n-condition} we may therefore insert
$\1_{l'_{j+1}I}(-h^2\Delta)$ to the left of $Z$, which gives
\[
 \1_{(2I)^c}(H)\,Z\,\1_{l'_jI}(-h^2\Delta)
 =X'_{j+1}\,Z\,\1_{l'_jI}(-h^2\Delta) .
\]
As before, $\|X'_j\|\le\frac12\|X'_{j+1}\|$ and
$\|X'_0\|\le2^{-n}$.

To prove the claim, we choose $n$ as the smallest integer with
$2^{-n}\le h^N$. This $n$ is at most $C|\log h|$, so
\eqref{eq:n-condition} holds for small $h$, because $1+a>\theta$.

Finally, we pass to the evolution. The projections $\1_{2I}(H)$ and
$\1_{(2I)^c}(H)$ add up to the identity and commute with
$e^{-itH/h}$. Hence
\begin{multline*}
 \1_{(3I)^c}(-h^2\Delta)\,e^{-itH/h}\,\1_I(-h^2\Delta)
 =\1_{(3I)^c}(-h^2\Delta)\,\1_{2I}(H)\,e^{-itH/h}\,\1_I(-h^2\Delta)\\
 +\1_{(3I)^c}(-h^2\Delta)\,e^{-itH/h}\,\1_{(2I)^c}(H)\,\1_I(-h^2\Delta) .
\end{multline*}
The first term on the right contains the operator of the first term
of the claim, and the second contains that of the second term. The
other factors have norm at most one. Therefore
\begin{equation}\label{eq:shell-persistence}
 \|\1_{(3I)^c}(-h^2\Delta)\,e^{-itH/h}\,\1_I(-h^2\Delta)\|=O(h^N)
\end{equation}
for all $t\in\RR$.

\smallskip\noindent\textbf{Step 5. Separating planes.}
In this step we reduce~\eqref{eq:sets} to the case in which $S_1$ and
$S_2$ lie on opposite sides of a plane through the origin.

Suppose first that the kinetic energies in $S_1$ and $S_2$ are a fixed
distance apart, that is, for some $\beta>0$,
\[
 \big||p_1|^2-|p_2|^2\big|\ge\beta,\qquad p_1\in S_1,\ p_2\in S_2 .
\]
Then~\eqref{eq:sets} follows from~\eqref{eq:shell-persistence}, for all
$t\in\RR$. Indeed, since $S_1$ is compact, its kinetic energies lie in
a bounded interval. We cover this interval by $O(h^{-\theta})$
disjoint intervals $I_i$ of length $16C_Jh^\theta$ and keep those that
contain the kinetic energy of a point of $S_1$. Then
$\1_{S_1}=\sum_i\1_{I_i}(-h^2\Delta)\,\1_{S_1}$. The interval $3I_i$
extends by $16C_Jh^\theta$ beyond $I_i$ on either side, so each of its
points is within $32C_Jh^\theta$ of the kinetic energy of a point of
$S_1$. For $32C_Jh^\theta<\beta$ it therefore contains no kinetic
energy of $S_2$, that is,
$\1_{S_2}=\1_{S_2}\,\1_{(3I_i)^c}(-h^2\Delta)$. Hence
\[
 \1_{S_2}\,e^{-itH/h}\,\1_{S_1}
 =\sum_i\1_{S_2}\,\1_{(3I_i)^c}(-h^2\Delta)\,e^{-itH/h}\,
 \1_{I_i}(-h^2\Delta)\,\1_{S_1} .
\]
By~\eqref{eq:shell-persistence} each of the $O(h^{-\theta})$ terms is
$O(h^N)$ in norm, uniformly in $i$ and $t$. Since $N$ is arbitrary,
this gives~\eqref{eq:sets}.

In particular we may take $S_2$ bounded. Indeed, let
$S_1\subset\{|p|\le c_0\}$. The part of $S_2$ in $\{|p|\ge c_0+1\}$ has
kinetic energies at least $(c_0+1)^2$, which are separated from those
of $S_1$, so the first case applies to it. The remaining part of $S_2$
is compact. From now on $S_1$ and $S_2$ are both compact.

Let $p_1\in S_1$ and $p_2\in S_2$. Then $p_1\ne p_2$. If
$|p_1|\ne|p_2|$, the two kinetic energies differ. If $|p_1|=|p_2|$, put
$v=p_1-p_2$. Then $p_1\cdot v-p_2\cdot v=|v|^2$ and
$p_1\cdot v+p_2\cdot v=|p_1|^2-|p_2|^2=0$, so
\[
 p_1\cdot v=\tfrac12|v|^2>0,\qquad p_2\cdot v=-\tfrac12|v|^2<0 .
\]
Thus $p_1$ and $p_2$ lie strictly on opposite sides of the plane
through the origin with normal $v$. The two inequalities persist under
a small change of the direction of $v$, and the directions of the
integer vectors are dense. Hence there is $0\ne k_0\in\ZZ^3$ with
\[
 p_1\cdot k_0>0>p_2\cdot k_0 .
\]
Moreover $p_1\ne0$ in this case.

Both alternatives are stable under small changes of $p_1$ and $p_2$.
Hence there is $r>0$, depending on the pair $(p_1,p_2)$, such that the
closed balls $\mathcal B_1$ and $\mathcal B_2$ of radius $2r$ about
$p_1$ and $p_2$ have one of the following two properties.
\begin{enumerate}
\item[(a)] The kinetic energies in $\mathcal B_1$ and $\mathcal B_2$ are
a positive distance apart.
\item[(b)] There are $0\ne k_0\in\ZZ^3$ and constants $\eta_0>0$ and
$0<c_1<c_2$ such that
\[
 \mathcal B_1\subset\{p\cdot k_0\ge\eta_0\}\cap\{2c_1\le|p|\le c_2/2\},
 \qquad\mathcal B_2\subset\{p\cdot k_0<0\} .
\]
\end{enumerate}
The products of the open balls of radius $r$ about $p_1$ and $p_2$
cover the compact set $S_1\times S_2$, so finitely many of them
suffice. Let $r_*$ be the smallest of their radii. We cover $S_1$ by
finitely many closed balls of radius $r_*$ with centers in $S_1$, and
$S_2$ in the same way. Take a ball $\mathcal B$ of the first cover and
a ball $\mathcal B'$ of the second. The pair of their centers lies in
one of the finitely many products, and therefore
$\mathcal B\times\mathcal B'$ lies in the corresponding product
$\mathcal B_1\times\mathcal B_2$. Thus the sets
$S_1\cap\mathcal B$ and $S_2\cap\mathcal B'$ have property~(a)
or~(b).

Since $S_1$ is the union of the sets $S_1\cap\mathcal B$, the function
$\1_{S_1}$ is a sum of indicator functions of disjoint subsets of
these sets, and similarly for $\1_{S_2}$. Hence
\[
 \|\1_{S_2}\,e^{-itH/h}\,\1_{S_1}\|
 \le\sum_{\mathcal B,\mathcal B'}
 \|\1_{S_2\cap\mathcal B'}\,e^{-itH/h}\,\1_{S_1\cap\mathcal B}\| .
\]
The number of terms does not depend on $h$. The terms with
property~(a) were treated in the first case. It therefore suffices to
prove~\eqref{eq:sets} when, for some $k_0$ and constants $\eta_0>0$
and $0<c_1<c_2$,
\[
 S_1\subset\{p\cdot k_0\ge\eta_0\},\qquad
 S_2\subset\{p\cdot k_0<0\},\qquad
 S_1\subset\{2c_1\le|p|\le c_2/2\}.
\]

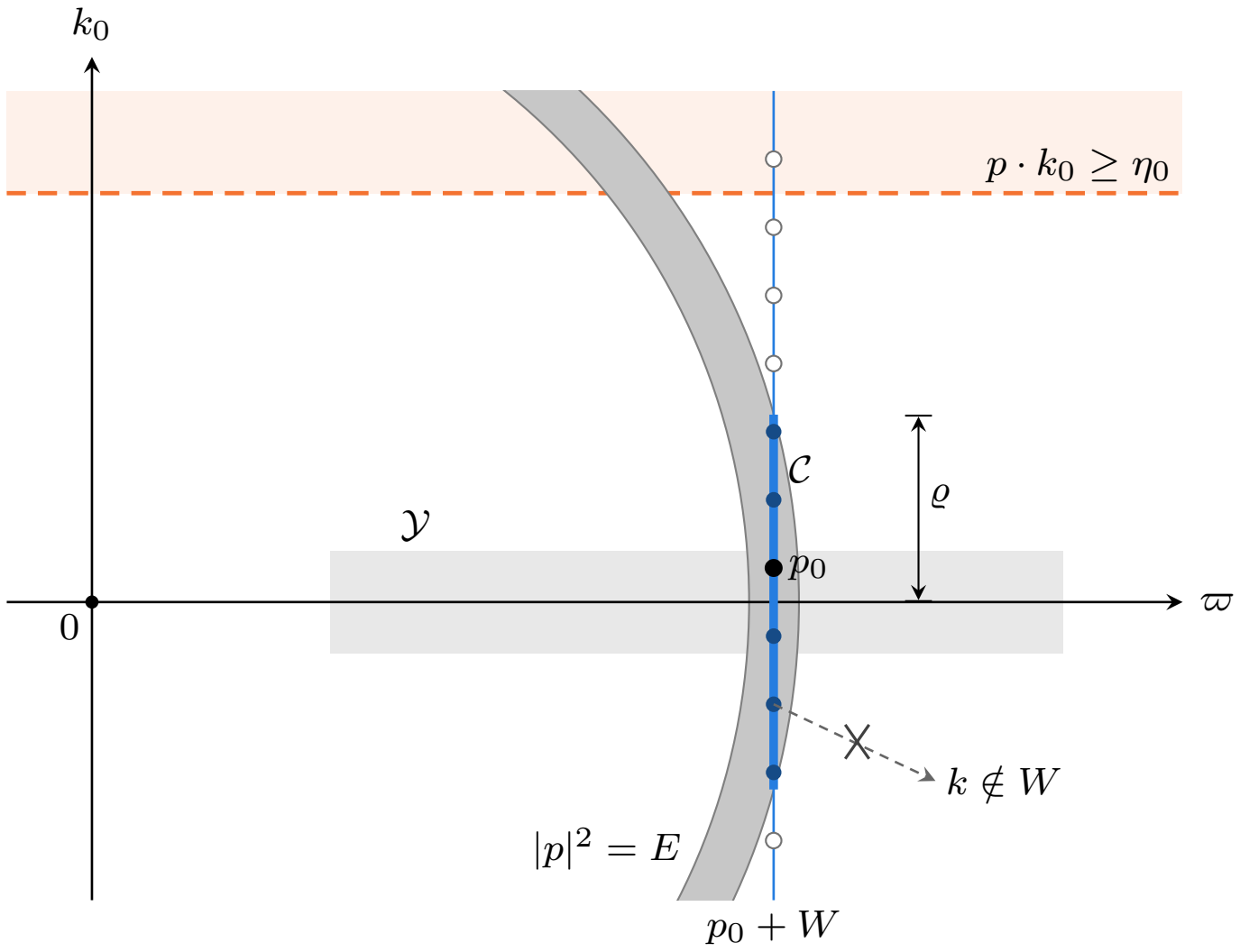
\begin{figure}[t]
\centering
\definecolor{lindblue}{HTML}{257DE0}
\definecolor{lindorange}{HTML}{F47230}
\begin{tikzpicture}[>=stealth,font=\footnotesize,scale=1.25]
\fill[lindorange!10] (-0.5,2.4) rectangle (6.4,3.0);
\draw[lindorange,line width=0.9pt,dash pattern=on 4pt off 2.5pt] (-0.5,2.4)--(6.4,2.4);
\node[anchor=south east,inner sep=2pt] at (6.4,2.4) {$p\cdot k_0\ge\eta_0$};
\fill[black!9] (1.4,-0.3) rectangle (5.7,0.3);
\node[anchor=south,inner sep=2pt] at (1.9,0.3) {$\mathcal Y$};
\begin{scope}
\clip (-0.5,-1.75) rectangle (6.4,3.0);
\fill[black!22,even odd rule] (0,0) circle (4.1485) (0,0) circle (3.856);
\draw[black!50,line width=0.4pt] (0,0) circle (4.1485) (0,0) circle (3.856);
\end{scope}
\node[anchor=east,inner sep=2pt] at (3.52,-1.45) {$|p|^2=E$};
\draw[->,line width=0.5pt] (-0.5,0)--(6.4,0) node[right] {$\varpi$};
\draw[->,line width=0.5pt] (0,-1.75)--(0,3.2) node[above] {$k_0$};
\fill (0,0) circle (1.1pt) node[below left=-1pt] {$0$};
\draw[lindblue,line width=0.5pt] (4,-1.75)--(4,3.0);
\node[anchor=north,inner sep=2pt] at (4,-1.75) {$p_0+W$};
\draw[lindblue,line width=1.8pt] (4,-1.1)--(4,1.1);
\foreach \y in {-1.4,1.4,1.8,2.2,2.6}
  \draw[black!55,fill=white,line width=0.4pt] (4,\y) circle (1.3pt);
\foreach \y in {-1.0,-0.6,-0.2,0.6,1.0}
  \fill[lindblue!60!black] (4,\y) circle (1.3pt);
\fill (4,0.2) circle (1.5pt);
\node[anchor=west,inner sep=3pt] at (4,0.2) {$p_0$};
\node[anchor=west,inner sep=3pt] at (4,0.78) {$\mathcal C$};
\draw[|<->|,line width=0.4pt] (4.85,0)--(4.85,1.1);
\node[anchor=west,inner sep=2pt] at (4.85,0.62) {$\varrho$};
\draw[black!60,->,line width=0.5pt,dash pattern=on 2pt off 1.5pt] (4,-0.6)--(4.95,-1.05);
\draw[black!75,line width=0.6pt] (4.42,-0.72)--(4.56,-0.92) (4.56,-0.72)--(4.42,-0.92);
\node[anchor=west,inner sep=2pt] at (4.95,-1.05) {$k\notin W$};
\end{tikzpicture}
\caption{The geometry of Step~6 in the plane spanned by $\varpi$ and
$k_0$. The corridor $\mathcal Y$ (light gray) is a strip about the plane
$k_0^\perp$. The plane $p_0+W$ is nearly tangent to the kinetic energy
shell (dark gray), and its lattice momenta in the shell form
$\mathcal C$ (thick). Shifts with $k\notin W$ do not occur in $Z$
(crossed arrow), so the state stays in $\mathcal C$, far below the
level $\eta_0$ (dashed).}
\label{fig:corridor}
\end{figure}

\smallskip\noindent\textbf{Step 6. Evolution from the corridor.}
Let $\mathcal Y$ be the corridor of lattice momenta with
\[
 |p\cdot k_0|\le2\pi Dh^{1-\delta}|k_0|,\qquad c_1\le|p|\le c_2 .
\]
Its width includes every shift of $Z$ that can cross the plane. Fix
$p_0\in\mathcal Y$ and put $E=|p_0|^2$. We show that, uniformly in
$p_0$,
\begin{equation}\label{eq:corridor}
 \|\1_{\{p\cdot k_0\ge\eta_0\}}e^{-itH/h}\delta_{p_0}\|=O(h^N),
 \qquad|t|\le h^{-m}.
\end{equation}
We approximate the direction of $p_0$ by a rational one. A related use
of rational resonances for classical trajectories is given
in~\cite[Sec.~3]{bounemoura2011}. Let $e$ be the unit vector along the projection of $p_0$ to the plane
$k_0^\perp$, and let $e'\perp e$ be a unit vector in that plane. The
lattice $\ZZ^3\cap k_0^\perp$ has rank two, with a covolume $v_0$
depending only on $k_0$. By Minkowski's theorem, for any $C_1>0$ and
small $h$ it contains a vector $\varpi$ with
\[
 0<\varpi\cdot e\le C_1h^{-\delta},\qquad
 |\varpi\cdot e'|\le\frac{v_0h^\delta}{C_1}\le\frac12 .
\]
Let $W=\varpi^\perp$, a plane containing $k_0$, and let $P_W$ be the
orthogonal projection onto it. Then $|\varpi|\le2C_1h^{-\delta}$.
Since $p_0$ lies within $2\pi Dh^{1-\delta}$ of $k_0^\perp$, for small $h$
\[
 p_0\cdot\frac{\varpi}{|\varpi|}\ge\frac{c_1}2,\qquad
 |P_Wp_0|\le2\pi Dh^{1-\delta}+\frac{c_2v_0h^\delta}{C_1|\varpi|} .
\]
Let $\mathcal C$ consist of the lattice momenta $p$ with
\[
 p-p_0\in W,\qquad\big||p|^2-E\big|\le24C_Jh^\theta .
\]
On $\mathcal C$ the component $p\cdot\varpi$ is constant. Hence
$|P_Wp|^2=|P_Wp_0|^2+|p|^2-E$ and
\[
 |P_Wp|\le\varrho:=|P_Wp_0|+\sqrt{32C_J}\,h^{\theta/2} .
\]
See Figure~\ref{fig:corridor}.

We claim that every shift of $Z$ from $\mathcal C$ belongs to $W$ if
$C_1=4c_2v_0D/c_1$. Let $p\in\mathcal C$ and $k\notin W$ with
$|k|\le Dh^{-\delta}$. Then $|k\cdot\varpi|\ge1$, and the midpoint $\xi=p+\pi hk$
satisfies
\[
 |\xi\cdot k|\ge\frac{c_1}{2|\varpi|}-\varrho Dh^{-\delta}-\pi D^2h^{1-2\delta}
 \ge\frac{c_1}{4|\varpi|}-3\pi D^2h^{1-2\delta}
 -D\sqrt{32C_J}\,h^{\theta/2-\delta} .
\]
The first term on the right is at least $c\,h^\delta$. The other two
are $O(h^{1-2\delta}+h^{\theta/2-\delta})=o(h^\delta)$, because
$\delta<\theta/4$. Since $a>\delta$, this
contradicts~\eqref{eq:resonant} for small $h$.

Thus $Z\1_{\mathcal C}$ has range in the momenta of $p_0+W$, and those
not in $\mathcal C$ lie outside the shell. Put
$u_t=e^{-itH/h}\delta_{p_0}$ and let $I$ be the interval of length
$16C_Jh^\theta$ centered at $E$. Since $-h^2\Delta$ is diagonal,
\[
 \Big|\frac{\dd}{\dd t}\|\1_{\mathcal C^c}u_t\|^2\Big|
 =\frac2h\big|\Im\langle\1_{\mathcal C^c}u_t,Z\1_{\mathcal C}u_t\rangle\big|
 \le\frac2h\,\|Z\|\,\|\1_{(3I)^c}(-h^2\Delta)u_t\| .
\]
By~\eqref{eq:shell-persistence} the right side is $O(h^N)$ for every
$N$. Hence $\|\1_{\mathcal C^c}u_t\|=O(h^N)$ for $|t|\le h^{-m}$.
Finally $|p\cdot k_0|\le|k_0|\varrho=o(1)$ on $\mathcal C$, because
$k_0\in W$. This proves~\eqref{eq:corridor}.

\smallskip\noindent\textbf{Step 7. Crossing a plane.}
Let $u_t=e^{-itH/h}f$ with a unit vector $f$ supported in $S_1$,
and let $D_-$ project onto $p\cdot k_0<0$. Since $-h^2\Delta$ commutes with $D_-$
and all shifts are at most $2\pi Dh^{1-\delta}$, only momenta with
$|p\cdot k_0|\le2\pi Dh^{1-\delta}|k_0|$ enter $[H,D_-]$. Outside the annulus
$c_1\le|p|\le c_2$ they are negligible
by~\eqref{eq:shell-persistence}. Hence
\[
 \Big|\frac{\dd}{\dd t}\|D_-u_t\|^2\Big|
 \le\frac2h\,\|Z\|\,\|\1_{\mathcal Y}u_t\|^2+O(h^N) .
\]
The corridor contains $O(h^{-3})$ lattice momenta.
Taking the adjoint in~\eqref{eq:corridor} and summing over them gives
$\|\1_{\mathcal Y}e^{-itH/h}\1_{S_1}\|=O(h^N)$ for $|t|\le h^{-m}$.
Therefore $\|D_-u_t\|=O(h^N)$, which is~\eqref{eq:sets}. The
numbers of balls, energy intervals and lattice momenta grow at most
polynomially in $h^{-1}$, and all bounds are uniform in the fiber.
\end{proof}

\end{document}